%% file: main.tex
\documentclass[a4paper,11pt]{article}
\usepackage[margin=25mm]{geometry}
\usepackage[T1]{fontenc}
\usepackage{lmodern,mathtools,amssymb,amsthm,microtype}
\usepackage{xcolor}
\usepackage{graphicx}
\usepackage{tikz}
\usetikzlibrary{calc,arrows.meta,decorations.markings}
\input{orgpad}
\usepackage[colorlinks,linkcolor=opBlue,citecolor=opTeal,urlcolor=opPurple]{hyperref}
\usepackage[capitalise,noabbrev]{cleveref}
\newtheorem{theorem}{Theorem}[section]
\newtheorem{lemma}[theorem]{Lemma}
\newtheorem{proposition}[theorem]{Proposition}
\newtheorem{corollary}[theorem]{Corollary}
\theoremstyle{definition}
\newtheorem{definition}[theorem]{Definition}
\newcommand{\Cover}[1]{#1\text{-\textnormal{\textsc{Cover}}}}
\newcommand{\PartialCover}[1]{#1\text{-\textnormal{\textsc{PartialCover}}}}
\newcommand{\covers}{\xrightarrow{\mathrm{cov}}}
\newcommand{\pcovers}{\xrightharpoonup{\mathrm{cov}}}
\newcommand{\CSP}{\operatorname{CSP}}
\newcommand{\ms}[1]{\lbrack#1\rbrack}
\newcommand{\calP}{\mathcal{P}}
\newcommand{\splitat}[2]{#1{\equiv}#2}
\newcommand{\starof}[2]{\operatorname{St}_{#1}(#2)}
\newcommand{\NP}{\mathsf{NP}}
\newcommand{\PP}{\mathsf{P}}
\title{\color{opBlue}\bfseries Dichotomy for Complexity of\\Graph Covering Testing}
\hypersetup{pdftitle={Dichotomy for Complexity of Graph Covering Testing},
  pdfauthor={Pavel Klavík, Kamila Klavíková, Jan Kratochvíl}}
\newcommand{\email}[1]{\href{mailto:#1}{\texttt{#1}}}
\author{Pavel Klavík$^{1}$ \and Kamila Klavíková$^{1}$ \and Jan Kratochvíl$^{2}$}
\date{\small
  $^{1}$OrgPad\\
  \email{klavik@orgpad.info}\qquad \email{klavikova@orgpad.info}\\[.6em]
  $^{2}$Department of Applied Mathematics, Faculty of Mathematics and Physics,\\
  Charles University, Prague, Czech Republic\\
  \email{honza@kam.mff.cuni.cz}}
\begin{document}
\maketitle
\begin{abstract}
We resolve the 35-year-old problem of classifying the complexity of
$\Cover{H}$ posed by Abello, Fellows, and Stillwell in 1991. For a
fixed connected graph $H$, the problem asks whether an input graph $G$
admits a locally bijective homomorphism to $H$. We prove that
$\Cover{H}$ is either polynomial-time solvable for arbitrary inputs
or $\NP$-complete even for simple inputs.

The proof reduces the classification to the finite CSP dichotomy.
For each $H$, we construct an equivalent constraint satisfaction
problem with only unary and binary relations. Both reductions run in
linear time for fixed $H$. We also give two combinatorial conditions
on $H$ that imply $\NP$-completeness. For the remaining targets, we
characterize the resulting constraint problems up to primitive-positive
equivalence using bijections, two-to-one maps and the involutions that
exchange the two elements of each fiber.
\end{abstract}

\noindent\textbf{Disclosure of AI use.}
We developed the proofs in this paper through discussions with GPT~6~Pro.
We then worked through the complete proof in
\href{https://orgpad.info/s/h-cover}{OrgPad}, where we simplified many
of the arguments. With the help of GPT~6.3~Astra, we combined the
AI-generated material with our OrgPad write-up to prepare this manuscript.
We reviewed and verified every part of the paper, made all final decisions,
and take full responsibility for its contents.

\begin{figure}[!b]
\centering
\href{https://orgpad.info/s/h-cover}{\includegraphics[height=63mm]{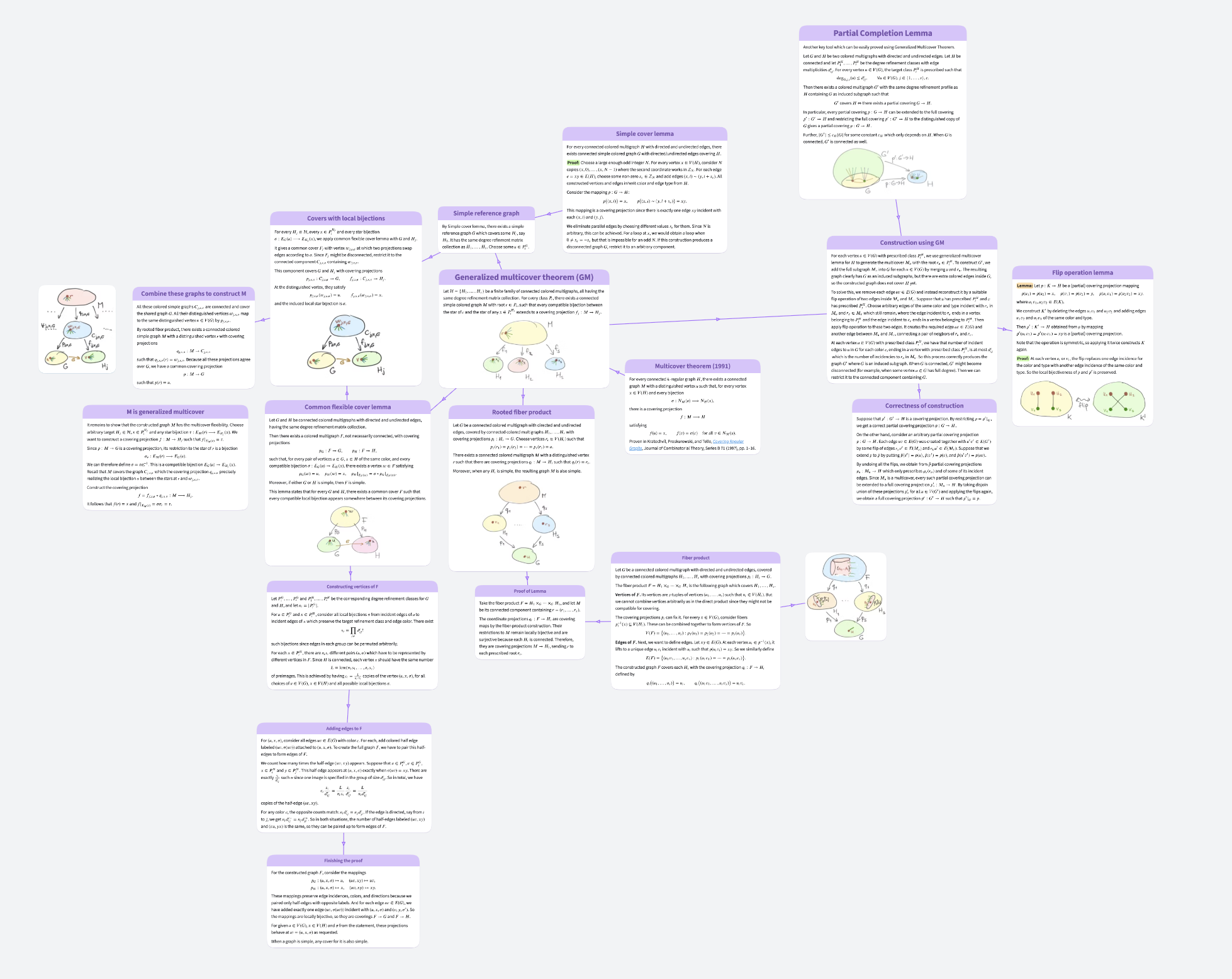}}\hfill
\href{https://orgpad.info/s/h-cover}{\includegraphics[height=63mm]{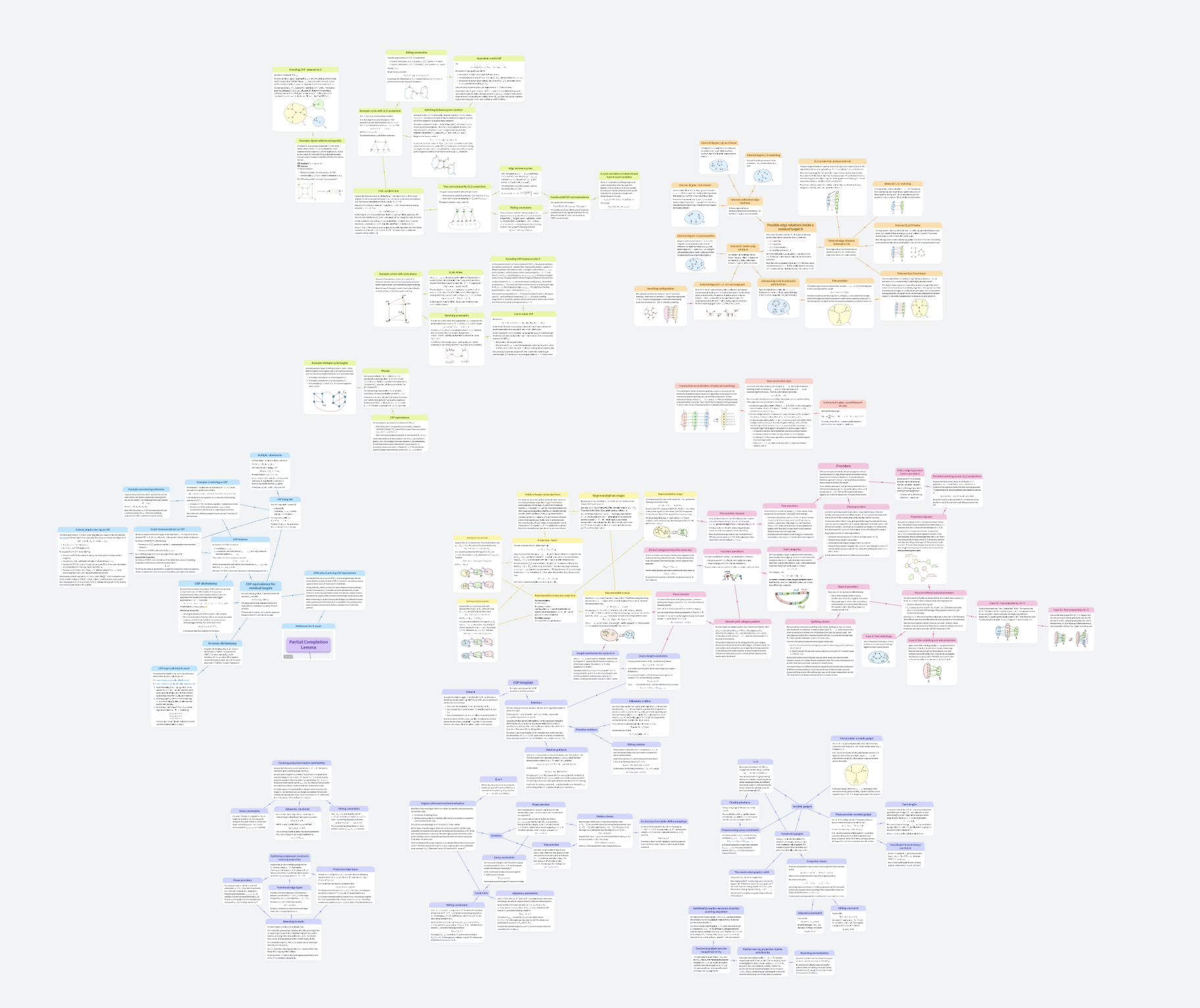}}
\par\smallskip
\small Two images of our \href{https://orgpad.info/s/h-cover}{OrgPad write-up}.
The left shows the proofs of the Generalized Multicover Lemma and the
Partial Completion Lemma. The right shows the equivalence of graph
covering and CSP.
\end{figure}

\clearpage
\begingroup
  \value{tocdepth}=2\relax
  \small
  \tableofcontents
\endgroup
\clearpage
\input{introduction}
\input{preliminaries}
\input{k33}
\input{multicovers}
\input{splits}
\input{cherry}
\input{amplifier}

\input{biregular-splits}
\input{opposite-split}
\input{all-splits}
\input{star-hardness}
\input{equivalence}
\input{compact}
\small
\bibliographystyle{plain}
\phantomsection
\addcontentsline{toc}{section}{\refname}
\bibliography{references}
\end{document}

%% file: orgpad.tex
\definecolor{opBlue}{HTML}{2C5B7B}
\definecolor{opBlueBG}{HTML}{B6E5FF}
\definecolor{opBlueLink}{HTML}{399AD3}
\definecolor{opTeal}{HTML}{1D6051}
\definecolor{opGreen}{HTML}{336720}
\definecolor{opGreenTitle}{HTML}{3B8B0A}
\definecolor{opGreenBG}{HTML}{CBFBAD}
\definecolor{opPinkTitle}{HTML}{B55086}
\definecolor{opPinkBG}{HTML}{FCC4E2}
\definecolor{opPurple}{HTML}{58437F}
\definecolor{opPurpleTitle}{HTML}{7654AD}
\definecolor{opPurpleBG}{HTML}{DAC4FD}
\definecolor{opOrange}{HTML}{7B5322}
\definecolor{opOrangeBG}{HTML}{FFDDA9}
\definecolor{opOrangeLink}{HTML}{E99619}
\definecolor{opRed}{HTML}{824C46}
\definecolor{opRedTitle}{HTML}{B36257}
\definecolor{opRedBG}{HTML}{FFCFC9}
\definecolor{opGray}{HTML}{4A5666}
\definecolor{opGrayBG}{HTML}{DFE2E4}
\usepackage{titlesec,needspace}
\titleformat{\section}{\normalfont\Large\bfseries\color{opBlue}}{\thesection}{1em}{}
\titleformat{\subsection}{\normalfont\large\bfseries\color{opTeal}}{\thesubsection}{1em}{}

\tikzset{edge arrow/.style={
  draw=#1,postaction={decorate},
  decoration={markings,mark=at position .5 with {
    \pgftransformxshift{1mm}\arrow{Stealth[length=2mm,width=1.45mm]}
  }}}}

\newcommand{\wireBox}[4]{%
  \draw[#1] ({#2-#4},#3)
    \foreach \angle/\sx/\sy in {0/1/1,-90/1/-1,-180/-1/-1,-270/-1/1}{
      {[shift={({\sx*#2},{\sy*#3})},rotate=\angle,scale=#4]
        -- (-1,0)
        .. controls (-.7,0) and (-.527,0) .. (-.381,-.039)
        .. controls (-.196,-.088) and (-.088,-.196) .. (-.039,-.381)
        .. controls (0,-.527) and (0,-.7) .. (0,-1)}
    } -- cycle;
}

%% file: introduction.tex
\section{Introduction}

How much of a graph can we recognize by looking at one vertex and its
incident edges at a time?
Two cycles of different lengths look locally the same. When can we
map one onto the other so that this correspondence holds everywhere?

Graph covering is a topological notion of similarity between graphs.
A \emph{covering projection} from a graph $G$ to a connected graph $H$
is a locally bijective homomorphism. We say that $G$ \emph{covers} $H$
and write $G\covers H$. At each vertex, the incident edge ends
correspond bijectively to those at its image, counting both ends of a
loop. \Cref{fig:intro-k4,fig:intro-octahedron} show two examples.
We give the formal definitions in \cref{sec:preliminaries}.

\input{intro-covers}

We study the computational complexity of deciding whether $G\covers H$.
In 1989, Bodlaender~\cite{bodlaender-coverings} showed that when both
graphs are given as input, this problem is at least as hard as graph
isomorphism, even for a fixed ratio $|V(G)|/|V(H)|$. He also asked
what happens when the target $H$ is fixed and only $G$ is given as
input.

In 1991, Abello, Fellows, and Stillwell~\cite{abello-coverings}
studied this fixed-target problem under the name $\Cover{H}$. They
observed that it is polynomial-time solvable when $H$ is a single
vertex with two loops or a dipole with three parallel edges.
By a reduction from \textsc{Not-All-Equal 3-Sat}, they proved that
$\Cover{H}$ is $\NP$-complete for the target on the right of
\cref{fig:intro-octahedron} after we forget all colors and directions.
It consists of two vertices joined by two parallel edges, with one
loop at each vertex. With the colors and directions shown in the
figure, however, $\Cover{H}$ is solvable in linear time.
They asked for a classification of the graphs $H$ for which $\Cover{H}$
is polynomial-time solvable.

For trees and cycles, the answer is straightforward. Every connected
cover of a tree is isomorphic to the tree itself. A cycle of length
$m$ covers a cycle of length $n$ precisely when $n$ divides $m$.
Once we choose a starting image and a direction, the rest of the map
is forced. The same test works for a unicyclic target if we also
check that the trees attached to corresponding cycle vertices are
isomorphic as rooted trees.

Already $\Cover{K_4}$ is $\NP$-complete. The four color
classes in \cref{fig:intro-k4} partition the cubic graph into perfect
codes, and Kratochv\'il~\cite{regular-codes} proved in 1994 that
deciding whether such a partition exists is $\NP$-complete.

In their seminal 1997 paper \emph{Covering Regular Graphs},
Kratochv\'il, Proskurowski, and Telle~\cite{regular} proved
$\NP$-completeness for broad classes of regular targets, including
all connected simple $k$-regular bipartite graphs with $k\ge 3$.
They introduced \emph{multicovers} and used vertex splitting to
construct what we call \emph{split gadgets}. We illustrate their
approach on $K_{3,3}$ in \cref{sec:k33} and generalize both
constructions in \cref{sec:multicovers,sec:splits}.
Fiala~\cite{fiala} settled the remaining cases in 2000. Together,
these results establish that $\Cover{H}$ is $\NP$-complete for every
connected simple $k$-regular graph $H$ with $k\ge 3$.

Other results for simple graphs go beyond regular targets.
Kratochv\'il, Proskurowski, and Telle~\cite{small-targets} classified
$\Cover{H}$ for all connected simple graphs $H$ on at most six vertices.
They also gave a polynomial-time algorithm for simple graphs of
arbitrary order in which each degree refinement class has at most
two vertices~\cite{graph-covering-wg}. Starting with one class, degree
refinement repeatedly separates vertices that have different numbers
of neighbors in some current class (\cref{sec:refinement}).
B\'ilka et al.~\cite{planar-cover} proved that $\Cover{H}$ remains
$\NP$-complete even for planar input graphs when $H$ is $K_4$, $K_5$,
$K_6$, $K_4$ with one attached leaf, or $K_5$ with one edge removed.

Kratochv\'il, Proskurowski, and Telle~\cite{colored} showed how to
encode attached trees by vertex colors and replace subdivided paths
by colored directed or undirected edges. Thus even for simple uncolored
targets, once we have handled trees and unicyclic graphs, it suffices
to study colored multigraphs of minimum degree at least three
(\cref{prop:kernel}).

Even a bound on the number of vertices leaves infinitely many targets
when parallel edges are allowed. Kratochv\'il, Proskurowski, and
Telle~\cite{colored} classified colored multigraphs with directed and
undirected edges on at most two vertices. Kratochv\'il, Telle, and
Tesa\v{r}~\cite{three-vertex} classified undirected multigraphs on
three vertices. Bok et al.~\cite{bok-semi} settled the one- and
two-vertex cases even when semi-edges are allowed. More recently,
Bok et al.~\cite{bok} obtained a dichotomy for colored mixed
multigraphs with at most two vertices in each degree refinement
class. For multigraphs, even this bound allows $\NP$-complete cases.

These results made it natural to conjecture a dichotomy for
$\Cover{H}$: for every fixed target $H$, the problem should be either
polynomial-time solvable or $\NP$-complete. For ordinary graph
homomorphisms, Hell and Ne\v{s}et\v{r}il~\cite{hell-nesetril} proved
in 1990 that deciding whether $G$ admits a homomorphism to a fixed
simple graph $H$ is polynomial-time solvable if $H$ is bipartite
and $\NP$-complete otherwise. The classification was easy to conjecture.
The challenge was to prove $\NP$-completeness for every nonbipartite
target.

\input{intro-contrasts}
\input{intro-tesar}

\Needspace{8\baselineskip}
For covering projections, even small changes to $H$ can change the
complexity (\cref{fig:intro-contrasts}). This can happen even when
each monochromatic subgraph stays the same up to isomorphism.
In his 2007 master's thesis, Tesa\v{r}~\cite{tesar-thesis} classified
the five connected targets formed by two disjoint blue $4$-cycles
and a red perfect matching (\cref{fig:tesar}). Four admit polynomial-time
algorithms based on linear equations over $\mathbb Z_2$, while
$\Cover{H_{2b}}$ is $\NP$-complete. Despite the growing list of
families for which $\Cover{H}$ had been classified, it remained
unclear what a general characterization of the tractable targets
could look like, let alone how to prove it.

\subsection{The dichotomy and the CSP equivalence}

We approach the 35-year-old question of Abello, Fellows, and Stillwell
through constraint satisfaction. In this paper, we prove a dichotomy
for $\Cover{H}$ by constructing an equivalent constraint satisfaction
problem for each target $H$. This shifts the classification question
to the algebra of the resulting constraints. In a companion paper,
we identify the algebraic property that distinguishes the two cases
and show how to test it in polynomial time given $H$.

We allow both
directed and undirected edges, vertex and edge colors,
parallel edges and loops, but no semi-edges. The target $H$ is connected.
The input $G$ may have several components. We call $G$ \emph{simple}
if it has no loops and at most one edge between any two vertices,
regardless of colors and directions.

\begin{theorem}[Strong dichotomy]\label{thm:main}
For every fixed finite connected colored multigraph $H$ without
semi-edges, $\Cover{H}$ is either polynomial-time solvable for
arbitrary inputs or $\NP$-complete even for simple inputs.
\end{theorem}

This proves the Strong Dichotomy Conjecture of Bok et
al.~\cite{bok-list,bok} for connected targets without semi-edges.
In fact, for every such $H$ we can transform any input $G$ in linear
time into a simple graph that covers $H$ if and only if $G$ does
(\cref{cor:simple-input}). The target stays unchanged.

A second result explains how the dichotomy arises. A finite
\emph{constraint satisfaction problem} $\CSP(\Gamma)$ asks whether
each variable can be assigned a value from its prescribed finite
domain so that all given constraints hold. We use the multisorted
formulation of \cref{sec:csp-basics}, in which the template $\Gamma$
specifies the domains and the available relations. Throughout the
paper, we implicitly include the empty unary predicate $U_\emptyset$
on one fixed sort of every CSP template to express rejection.

\begin{theorem}[Structural CSP equivalence]\label{thm:csp}
For each fixed connected colored multigraph $H$ one can construct
a finite template $\Gamma_H$ of unary and binary relations such that
\[
  \Cover{H}\ \equiv_{\mathrm m}^{\mathrm p}\ \CSP(\Gamma_H).
\]
The template and both reductions can be constructed from $H$ without
knowing the complexity of either problem. For fixed $H$, both reductions
run in linear time.
\end{theorem}

The reverse reduction must handle arbitrarily many occurrences of a
variable, yet every graph covering $H$ has maximum degree $\Delta(H)$.
Trees and cycles repeat vertex images, while equality wires repeat
ordered pairs of endpoint images. The finite CSP
dichotomy~\cite{bulatov,zhuk} applied to $\Gamma_H$ gives the
dichotomy for arbitrary inputs. \Cref{cor:simple-input} transfers
hardness to simple inputs.

\input{hardness}
\subsection{An algebraic description of residual covering problems}\label{sec:algebraic-description}

The Hell--Ne\v{s}et\v{r}il dichotomy~\cite{hell-nesetril} has an
equivalent formulation in the language of CSP. It classifies all
finite templates with a single symmetric, irreflexive binary relation.
Indeed, the adjacency relation of a simple graph has these properties,
and conversely, every such relation defines a simple graph.

Which CSP templates arise from $\Cover{H}$? Since \cref{thm:ub}
already settles the non-residual cases, we focus on residual targets.
Our goal is to characterize their templates in purely algebraic terms
so that we can study them directly using the methods of algebraic CSP.
As in the homomorphism case, both directions matter. We show that
every residual target gives rise to a template of the form described
below and that every such template with connected state graph arises
from a residual target, in both cases up to pp-equivalence.

In the CSP literature, a binary relation $R\subseteq A\times B$ is
\emph{functional} from $A$ to $B$ if each $x\in A$ has at most one
$y\in B$ with $(x,y)\in R$~\cite[Definition~2.2]{david-functional}.
This allows partial functions and places no bound on the number of
preimages of $y$. We use a more restrictive class of templates.

\begin{definition}[$\{1,2\}$-functional template]\label{def:diagram}
A \emph{$\{1,2\}$-functional template} is a finite multisorted CSP template
specified by bijections $f\colon A\to B$ and uniformly two-to-one
maps $p\colon A\to B$ between sorts. For each such $p$, every $y\in B$
has exactly two preimages. We also include the \emph{sibling involution}
$\tau_p$ of each $p$, the fixed-point-free involution
on $A$ that exchanges the two elements of each fiber.
\end{definition}

The sibling involution captures a constraint imposed by local bijectivity.
To realize a two-to-one map $p\colon A\to B$ in a graph, we join each
$a\in A$ to $p(a)$. In a cover, the two neighbors of a vertex mapped
to $b\in B$ along this edge type must map to the two distinct elements
of $p^{-1}(b)$. Thus if one neighbor maps to $a$, the other must map
to $\tau_p(a)$. The projection constraint alone need not express this
requirement. For example, the unique map from $\{0,1\}$ to a singleton
places no restriction on the Boolean values, while its sibling
involution requires them to differ.

Each variable ranges over one sort and the constraints have the form
$f(x)=y$ or $p(x)=y$. The \emph{state graph}
joins each element to its image under every applicable map,
keeping the sorts disjoint. \Cref{fig:functional-template} shows
an example with two sorts and a connected state graph.

\input{functional-template}

We call two templates \emph{pp-equivalent} if each is
primitive-positive constructible from the other (\cref{sec:compact}).

\begin{theorem}[Functional representation]\label{thm:compact}
For every connected residual target $H$, one can construct in polynomial
time a $\{1,2\}$-functional template $\mathcal F_H$ with connected state graph
pp-equivalent to $\Gamma_H$. The pp-equivalence still holds after
adding all singleton predicates to $\mathcal F_H$.
\end{theorem}

An interesting special case arises when all maps of $\mathcal F_H$
are bijections. By \cref{cor:bijective-template}, this happens precisely
when every edge type of $H$ is functional. In this case, all degree
refinement classes have the same size and $\Cover{H}$ is solvable in
linear time by propagating vertex images.

Thus, for residual targets, the only ambiguity in propagating a value
arises when we follow a $(2,1)$ projection backwards and must choose
between two siblings. Such projections may occur explicitly between
degree refinement classes or implicitly in the representation of
cycles, as illustrated by the triangular prism in \cref{fig:tests}.

Conversely, every $\{1,2\}$-functional template with connected state
graph can be realized by a graph.

\begin{theorem}[Graph realization]\label{thm:realization}
For every $\{1,2\}$-functional template $\mathcal F$ with connected state
graph, one can construct a connected simple uncolored graph $H$ whose
reduced target is residual and whose template $\Gamma_H$ is
pp-equivalent to $\mathcal F$.
\end{theorem}

In the companion paper, we show how the interaction of sibling choices
determines the complexity of $\Cover{H}$. For a residual target $H$,
the problem is polynomial-time solvable if $\mathcal F_H$ admits a
\emph{$3$-edge polymorphism} (\cref{sec:compact}) and $\NP$-complete
otherwise. We also solve the \emph{meta-problem} in polynomial time.
Given $H$, we determine which branch of the dichotomy applies and,
for a residual target on the tractable branch, construct such a
polymorphism.

\paragraph{Organization of the paper.}
\Cref{sec:preliminaries} introduces covering projections of colored
multigraphs, reduces the problem to targets of minimum degree three
and describes how degree refinement determines the edge types.
In \cref{sec:k33}, we illustrate the hardness reduction on $K_{3,3}$
by encoding a proper edge $3$-coloring with split gadgets and equality
wires. \Cref{sec:multicovers} establishes the Generalized Multicover
Lemma and uses it to show how to complete a graph so that every partial
covering projection extends to a covering projection.
\Cref{sec:splits} contains the main construction of the hardness proof.
Starting from a single dart type of multiplicity at least three, we
construct split gadgets for every degree refinement class.
In \cref{sec:star-hardness}, we combine these gadgets into equality
wires and prove $\NP$-completeness under either (U) or (B).
\Cref{sec:csp} constructs the template $\Gamma_H$ and proves both
directions of the CSP equivalence for every target $H$, yielding the
dichotomy. Finally, \cref{sec:compact} gives the algebraic description
of residual covering problems and shows how to realize every
$\{1,2\}$-functional template with connected state graph by a simple
uncolored graph.

%% file: hardness.tex
\subsection{The hardness conditions (U) and (B)}\label{sec:intro-ub}

By two standard reductions described in Section~\ref{sec:preliminaries},
we may assume that $H$ is a colored multigraph of minimum degree at
least three. We compute its degree refinement. An \emph{edge type}
specifies the color of an edge, the degree refinement classes of its
endpoints, and whether and in which direction the edge is oriented.
For each edge type, let $p\ge q$ be its two endpoint multiplicities.
Consider the following two conditions on an edge type:
\begin{description}
\item[\textcolor{opBlue}{(U) Unbalanced.}]
$p>q$ and $p\ge3$.
\item[\textcolor{opGreen}{(B) Balanced.}]
$p=q\ge3$ and some vertex has at least two distinct neighbors of this
edge type in the same direction.
\end{description}

\begin{theorem}\label{thm:ub}
If some edge type of $H$ satisfies (U) or (B), then $\Cover{H}$
is $\NP$-complete.
\end{theorem}

We call $H$ \emph{residual} if it satisfies neither (U) nor (B).
The two residual targets in \cref{fig:tests} illustrate why the
classification cannot stop here. For the dipole, $\Cover{H}$ is in
$\PP$, since its covers are precisely the cubic bipartite graphs.
For the colored triangular prism, $\Cover{H}$ is $\NP$-complete by
\cref{thm:csp}, since its template encodes $3$-coloring
(\cref{sec:csp-examples}).

\input{examples}

%% file: preliminaries.tex
\section{Colored multigraphs and covering projections}\label{sec:preliminaries}

Unless stated otherwise, every graph in this paper is a colored multigraph.
At a vertex $v$, a covering projection must account for each incident
edge end separately. Two parallel edges to the same neighbor contribute
two ends at $v$, and so does a single loop at $v$. To distinguish these
ends we use \emph{darts}, following Fiala, Klav\'ik, Kratochv\'il and
Nedela~\cite[Section~2.1]{fkkn}.

Imagine cutting each edge at its midpoint, as in \cref{fig:darts}.
Each of the two pieces is a dart. To reconstruct the graph we record
which vertex each piece touches and which two pieces belong together.

\input{darts}

\paragraph{Colored multigraphs.}
A \emph{colored multigraph} $G$ has a finite vertex set $V(G)$ and
a finite dart set $D(G)$ with the following two maps:
\begin{itemize}
\item The \emph{incidence map} $\iota\colon D(G)\to V(G)$ assigns to
each dart $d$ the vertex $\iota(d)$ to which it is attached.
\item Pairing the two darts of each edge defines a
\emph{fixed-point-free involution} $d\mapsto\bar d$ on $D(G)$.
\end{itemize}
The edge set is $E(G)=\{\{d,\bar d\}:d\in D(G)\}$. The endpoints
of $\{d,\bar d\}$ are $\iota(d)$ and $\iota(\bar d)$. The edge is
a loop precisely when these two vertices coincide.

A vertex coloring $c$ and a dart labeling $\lambda$ complete the
description. For an undirected edge of color $b$, both darts have
label $b$. For a directed edge of color $b$, the dart at the tail
has label $b^+$ and the dart at the head has label $b^-$.
For a dart label $\ell=\lambda(d)$, we write $\bar\ell=\lambda(\bar d)$
for the reverse label.

The \emph{star} $\starof Gv=\iota^{-1}(v)$ is the set of darts
incident with $v$. Its size is the degree of $v$. In particular,
both darts of a loop at $v$ belong to $\starof Gv$.

We also use $d$ to specify a traversal of its edge, starting at
$\iota(d)$ and ending at $t(d)=\iota(\bar d)$. The paired dart
$\bar d$ specifies the reverse traversal. Even a directed edge can
be traversed either way, with its labels recording which way it points.
Connectivity, paths, and degrees ignore orientation.
An uncolored graph has one vertex color and one edge color.

\paragraph{Covering projections.}
A \emph{homomorphism} $f\colon G\to H$ consists of a vertex map and a
dart map, both denoted by $f$. They must preserve vertex colors and
dart labels and satisfy the incidence and pairing conditions
\[
 \iota_H(f(d))=f(\iota_G(d)),\qquad f(\bar d)=\overline{f(d)},
 \qquad \forall d \in D(G).
\]
We also write $f$ for the induced edge map
$f(\{d,\bar d\})=\{f(d),\overline{f(d)}\}$.

A \emph{covering projection} is a \emph{locally bijective homomorphism},
that is, a homomorphism $f$ for which the restriction
\[
 f|_v\colon\starof Gv\longrightarrow\starof H{f(v)}
\]
is bijective at each vertex. We write $G\covers H$ if such a
map exists, and we say that $G$ \emph{covers} $H$.

\input{cover-example}

We take $G$ nonempty and $H$ connected. For a covering projection
$f\colon G\to H$, the \emph{fiber} over a vertex, dart or edge $x$
of $H$ is the set $f^{-1}(x)$ of its preimages in $G$.
Every walk in $H$ lifts uniquely
once we choose a preimage of its starting vertex, so each component
of $G$ maps onto $H$. Lifting a dart and its reverse gives mutually
inverse bijections between the fibers over its endpoints. Since $H$
is connected, all vertex fibers have the same size $k$.

For each dart $d$ of $H$, every vertex over $\iota_H(d)$ is incident
with exactly one dart over $d$. Thus $d$ has $k$ preimages. Each edge
over $\{d,\bar d\}$ contains exactly one of these darts, even if the
target edge is a loop. Hence every vertex, dart and edge of $H$ has
exactly $k$ preimages. We call $k$ the \emph{fold number} of $f$.
In \cref{fig:cover}, for example, $f^{-1}(u)=\{u_1,u_2\}$ and
$f^{-1}(e)=\{e_1,e_2\}$, so the cover is two-fold.

For simple undirected graphs the dart map is determined by the vertex map,
and local bijectivity is just a bijection on neighborhoods.

A \emph{partial covering projection} is a \emph{locally injective
homomorphism}. It is defined on all vertices and darts of $G$, but
the restriction to each star need only be injective. We write
$G\pcovers H$ if such a map exists, and we say that $G$ \emph{partially
covers} $H$.

\subsection{Two reductions to minimum degree three}

We follow the approach of Kratochv\'il, Proskurowski, and
Telle~\cite{colored}. The first reduction records attached trees in
vertex colors and the second records paths in edge colors.

\paragraph{1. Replace attached trees by vertex colors.}
The \emph{$2$-core} of $G$ is the largest induced subgraph in which
every vertex has degree at least two. It may be empty. For each vertex
$v$ of the $2$-core, let $T_v$ be the component containing $v$ after
deleting all edges of the $2$-core from $G$. Then $T_v$ is a tree
rooted at $v$ and contains no other core vertex. Indeed, every cycle
of $G$ and every path between distinct core vertices lies in the
$2$-core by maximality.

Keep the dart labels of the $2$-core and give each vertex $v$ the
color $c'(v)=[T_v,v]$, the rooted isomorphism type of $T_v$.
Even a trivial tree records the color of its root, as illustrated
in \cref{fig:tree-reduction}. For connected graphs $G$ and $H$ with
nonempty $2$-cores, $G\covers H$ if and only if the resulting colored
$2$-core of $G$ covers that of $H$~\cite{colored}.

\input{tree-reduction}

To compute the $2$-core, repeatedly delete all vertices of current
degree at most one. No core vertex can be deleted, and the remaining
graph has minimum degree at least two unless it is empty. Maintaining
a queue of vertices eligible for deletion takes linear time, since
each vertex enters the queue at most once and each edge is removed
at most once.

\paragraph{The two stopping cases.}
If the $2$-core of $H$ is empty, $H$ is a tree. A connected $q$-fold cover then has
$q|V(H)|$ vertices and $q(|V(H)|-1)$ edges, so connectedness forces $q=1$.
Test each source component for isomorphism to $H$.
If $H$ is \emph{unicyclic}, that is, it contains exactly one cycle,
then its $2$-core is that cycle. Each source component must also be
unicyclic. A cycle may consist of a single loop or a pair of parallel edges. Try
each possible image of one dart and continue without backtracking,
checking colors, labels, and closure. The second dart at each vertex
is forced. Both cases take linear time for fixed $H$.

\paragraph{2. Replace paths by edge colors.}
Call a core vertex of degree at least three a \emph{branch vertex}.
Outside the two stopping cases, the $2$-core of $H$ is nonempty and is not a cycle,
so it contains a branch vertex. If any component of $G$ has no branch
vertex in its $2$-core, we set $G'$ to be a single isolated vertex
of a fixed color. Otherwise, we construct $G'$ as follows.

Starting with any dart at a branch vertex, follow the unique
nonbacktracking continuation through vertices of degree two until
reaching a branch vertex, possibly the starting one. These walks,
taken up to reversal, partition the edges of the core. Indeed, each
internal vertex pairs its two incidences, and a closed chain containing
only degree-two vertices would be a separate component.

For such a walk $P=v_0d_1v_1\cdots d_kv_k$, write down its word
\[
 w(P)=\bigl(c'(v_0),\lambda(d_1),c'(v_1),\ldots,
              \lambda(d_k),c'(v_k)\bigr),
\]
where $c'$ denotes the core coloring. Reading backwards reverses the order
and replaces each label by its reverse. Replace $P$ by one edge of color
$\{w(P),w(P^{-1})\}$. If $w(P)=w(P^{-1})$, leave the edge undirected.
Otherwise orient it in the direction of the smaller word under a common
fixed ordering. This rule also applies to a single edge and to a walk
returning to its starting vertex. Denote the resulting colored multigraph
by $G'$, retaining the core colors of its branch vertices. Write $H'$
for the result of the same two reductions on the target.
\Cref{fig:reductions} illustrates the second reduction.

\input{reductions}

\Needspace{12\baselineskip}
\begin{proposition}\label{prop:kernel}
Let $H$ be a connected graph that is neither a tree nor a unicyclic
graph. For every graph $G$,
\[
 G\covers H \quad\Longleftrightarrow\quad G'\covers H'.
\]
The graph $H'$ has minimum degree at least three. Moreover, for
fixed $H$, the problems $\Cover{H}$ and $\Cover{H'}$ reduce to each
other in linear time.
\end{proposition}
\begin{proof}
The covering equivalence follows componentwise from the two
reductions of Kratochv\'il, Proskurowski, and Telle~\cite{colored}.
Suppression preserves branch degrees. A tree or unicyclic component
cannot cover $H$ since $|E(H)|>|V(H)|$ and a cover multiplies both
counts by the same factor. This justifies the isolated vertex case.

For fixed $H$, we scan the attached trees and paths of $G$ in linear
time, matching them against the finitely many rooted trees and words
in $H$. An unmatched type gives a fixed no-instance.

Conversely, given an input $F$ to $\Cover{H'}$, check that every
vertex has degree at least three, that all colors and dart labels
occur in $H'$, and that each edge word agrees with its orientation
and endpoint colors. A failed check rules out a cover, so we return
a fixed no-instance. Otherwise expand each edge into its prescribed
walk with fresh internal vertices. At every vertex of the expanded
graph, attach one copy of the tree encoded by its color, identifying
the root with that vertex and restoring its original color. Since
the vertices of $F$ are precisely the branch vertices, applying the
two reductions recovers $F$. The equivalence above therefore gives
the reverse reduction, which takes linear time since every expansion
has bounded size for fixed $H$.
\end{proof}

We can also start with a colored multigraph and realize it by a simple
uncolored graph. The key is to encode each dart label separately.

\begin{lemma}\label{lem:simple-realization}
Given a connected colored multigraph $H'$ of minimum degree
at least three, one can construct in polynomial time a connected
simple uncolored graph $H$ such that $H$ and $H'$ have the same
reduction up to renaming colors and dart labels. For fixed $H'$,
$\Cover{H'}$ reduces in linear time to $\Cover{H}$ on simple
uncolored inputs.
\end{lemma}
\begin{proof}
Assign distinct positive integers to the vertex colors and dart labels
of $H'$, using consecutive integers starting at one. Replace each edge
$\{d,\bar d\}$ by the walk
\[
 \iota(d),\ u_d,\ u_{\bar d},\ \iota(\bar d),
\]
with one fresh vertex $u_d$ per dart $d$. Thus a loop becomes a
triangle and parallel edges have disjoint sets of internal vertices.
Attach to each original vertex the number of leaves assigned to its
color and to each $u_d$ the number assigned to $\lambda(d)$.
Forgetting all colors and directions gives the desired graph $H$.

Since $H'$ has minimum degree at least three, its vertices are exactly
the branch vertices of the $2$-core of $H$. Pruning recovers the assigned
integers as the numbers of leaves in the rooted stars. Thus the word
of the expanded walk records, in order,
\[
 c(\iota(d)),\quad \lambda(d),\quad \lambda(\bar d),\quad c(\iota(\bar d)).
\]
Reducing $H'$ directly gives a one-edge word with the same information,
since $\lambda(d)$ determines $\lambda(\bar d)$. The correspondence
commutes with reversal, so the two reductions agree up to renaming.

For fixed $H'$, first reduce the input as in \cref{prop:kernel}.
Then apply the reverse reduction for $H$. Every edge expands into
three edges with fresh internal vertices, so the output is simple
and uncolored. Both steps take linear time.
\end{proof}

For the rest of the paper, unless stated otherwise, we drop the primes
and write $G$ and $H$ for the reduced graphs of minimum degree at least
three. We can reject the isolated vertex immediately.

\input{refinement-example}

\subsection{Degree refinement}\label{sec:refinement}

In \cref{fig:refinement}, three vertices have degree four, but only two
of them have neighbors of degree three. \emph{Degree refinement} separates
these vertices by repeatedly splitting classes of a vertex partition.
On simple graphs, this procedure is also known as \emph{color refinement}
or the \emph{one-dimensional Weisfeiler--Leman algorithm}
(1-WL)~\cite{arvindRefinement,krebsVerbitsky,weisfeilerLeman}.

\paragraph{Simple uncolored graphs.}
Initially all vertices of $G$ belong to a single class, so
$\calP_0=\{V(G)\}$. In the first round we group the vertices by degree.
In the second round we count separately how many neighbors a vertex
has of each degree. Two vertices of the same degree stay together
only if all these counts agree.

In general, let $\calP_i$ be the partition after $i$ rounds.
To obtain $\calP_{i+1}$, split each class of $\calP_i$ according
to the numbers of neighbors in the current classes. More precisely,
two vertices $u,v$ in the same class of $\calP_i$ remain together
in $\calP_{i+1}$ if and only if
\[
 |N_G(u)\cap X|=|N_G(v)\cap X|,\qquad \forall X\in\calP_i.
\]
All classes are split simultaneously using $\calP_i$. Each round
that changes the partition increases the number of classes, so
eventually $\calP_{i+1}=\calP_i$. We call the resulting partition
$\calP$ the \emph{degree partition} of $G$ and its classes the
\emph{degree refinement classes}.

In \cref{fig:refinement}, using the letters in the final drawing,
the successive partitions are
\[
 \calP_0=\{V(G)\},\qquad
 \calP_1=\{A\cup C,B,D\},\qquad
 \calP_2=\{A,B,C,D\}.
\]
The side vertices have neighbor degrees $3,3,5,5$ and the central
vertex has $5,5,5,5$. Thus $A\cup C$ splits into $A$ and $C$.
No further split occurs.

\paragraph{Degree refinement matrix.}
For $A,B\in\calP$, stability implies that every vertex of $A$ has
the same number $d_{AB}$ of neighbors in $B$. These numbers form the
\emph{degree refinement matrix} $D=(d_{AB})_{A,B\in\calP}$.
Each class $A$ induces a $d_{AA}$-regular graph. For $A\ne B$, the
edges between $A$ and $B$ form a $(d_{AB},d_{BA})$-biregular bipartite
graph with parts $A$ and $B$. The row sum $\delta_A=\sum_{B\in\calP} d_{AB}$
is the degree of every vertex in $A$.

In \cref{fig:refinement}, each vertex of $A$ has two neighbors in $B$
and two in $D$, giving the row $(0,2,0,2)$.
Each vertex of $D$ has one neighbor in $A$, so the bipartite graph
between $A$ and $D$ is $(2,1)$-biregular. In particular, $|D|=2|A|$.

In general, counting the edges between distinct classes $A$ and $B$ from both sides gives
\[
 |A|d_{AB}=|B|d_{BA}.
\]
Thus whenever $d_{AB}>0$, the matrix determines the ratio
$|B|/|A|=d_{AB}/d_{BA}$. If $G$ is connected, we can follow
a path from a fixed class to any other class and multiply these ratios
along the way. Hence the degree refinement matrix determines all
class sizes up to a common factor.

We say that two graphs have the \emph{same profile} if their degree
refinement matrices are identical up to a simultaneous permutation
of rows and columns.

\paragraph{Colored multigraphs.}
We make two changes. First, $\calP_0$ consists of the given vertex
color classes. Second, for each class $X\in\calP_i$ we count
incident darts separately for each label $\ell$. Thus the count
used for a vertex $v$ is
\[
 n_\ell(v,X)=
 \bigl|\{d\in\starof Gv:\lambda(d)=\ell,\ t(d)\in X\}\bigr|.
\]
Two vertices in the same class stay together if and only if these counts agree
for every $X$ and $\ell$. Parallel edges contribute separately,
a loop contributes two darts, and the labels $b^+$ and $b^-$
distinguish outgoing and incoming edges of color $b$.

The degree refinement matrix now has vector entries $D_{AB}=(d_{AB}^{\ell})_{\ell}$,
where $d_{AB}^{\ell}=n_\ell(v,B)$ for any $v\in A$. Reversing
darts gives the balance equations
\[
 |A|d_{AB}^{\ell}=|B|d_{BA}^{\bar\ell}.
\]
The same argument determines the class sizes up to a common factor
for connected colored multigraphs.

Two colored multigraphs have the \emph{same profile} if their degree
refinement matrices are identical up to a simultaneous permutation of
rows and columns preserving vertex colors. The dart labels are fixed
and cannot be permuted. Once the degree refinement classes themselves
become vertex colors, their correspondence is canonical.

\paragraph{Degree refinement and covers.}
To compare the classes of $G$ and $H$, run degree refinement on their
disjoint union, starting with the same color names in both graphs.

\begin{lemma}[Refinement preservation {\cite{colored,bok}}]\label{lem:refine}
If $f\colon G\to H$ is a covering projection, then $v$ and $f(v)$
belong to the same class of $\calP_i$ for every $v\in V(G)$ and
every $i\ge0$.
\end{lemma}
\begin{proof}
This holds for $\calP_0$ because $f$ preserves vertex colors.
Suppose it holds for $\calP_i$. The star bijection at $v$ pairs
each dart $d$ with a dart of the same label whose terminal vertex
is $f(t(d))$. By induction, $t(d)$ and $f(t(d))$ lie in the same
class of $\calP_i$. Thus all counts at $v$ and $f(v)$ agree, so
they remain together in $\calP_{i+1}$.
\end{proof}

Consequently, if $G\covers H$, then $G$ and $H$ have the same profile.
More precisely, for a $k$-fold cover, each stable class $A$ of the
disjoint union satisfies $|A\cap V(G)|=k|A\cap V(H)|$.

For fixed $H$, run only as many rounds as are needed to stabilize
the partition of $H$. Reject if any class of the disjoint union
misses $H$. Otherwise assign each source vertex its corresponding
target class and check all counts $d_{AB}^{\ell}$. These tests take
linear time for fixed $H$, since a degree exceeding the maximum degree
of $H$ permits immediate rejection.

Conversely, suppose the source comes with proposed target classes
that respect the initial colors and satisfy these counts. Induction
on the rounds recovers the proposed classes from the initial colors
alone. The count into any intermediate class is the sum of the
counts into its constituent stable classes. Thus we may forget the
class names when we reconstruct an instance of the original problem.

From now on, we use the degree refinement classes of $G$ and $H$
as vertex colors, as justified by \cref{lem:refine}.
We use the same name $A$ for corresponding classes in $G$ and $H$.
Write $V_A$ for the vertices of class $A$ in $H$ and $V_A^G$ for
those in $G$. We write $\delta_A$ for the degree of a vertex in
class $A$, counting all incident darts of all types.
Every covering projection $f$ restricts to a surjection
$f\colon V_A^G\to V_A$ for each class $A$.

\subsection{Edge types and relations}\label{sec:edge-types}

A dart with label $\ell$ starting in class $A$ and ending in class
$B$ has \emph{dart type} $\alpha=(A,\ell,B)$. Its paired dart has type
$\bar\alpha=(B,\bar\ell,A)$. Together they specify an \emph{edge type}
$\rho=\{\alpha,\bar\alpha\}$. We consider only types present in $H$.
Write $D_\alpha(H)$ for the darts of type $\alpha$, $E_\rho(H)$ for
the edges of type $\rho$ and $H_\rho$ for the subgraph they form.

For $x\in V_A$ and $y\in V_B$, let $m_\alpha(x,y)$ count the darts
in $D_\alpha(H)$ from $x$ to $y$. Let $N_\alpha(x)$ denote the
multiset of neighbors reached from $x$ by darts of type $\alpha$,
in which each $y\in V_B$ occurs $m_\alpha(x,y)$ times.
For a graph $Q$ using the dart types of $H$, we write $N_\alpha^Q(v)$
for the analogous multiset at $v$. We denote multisets by
$\ms{y_1,\dots,y_p}$ and count multiplicities in cardinalities
and sums. For integers $c\ge0$, $cM$ scales all multiplicities by $c$.
We write $M'\subseteq M$ if each element occurs at most as often
in $M'$ as in $M$. Then $M-M'$ subtracts these multiplicities.
For a mapping $g$ and a multiset $M=\ms{y_1,\dots,y_p}$, we write
\[
 g(M)=\ms{g(y_1),\dots,g(y_p)}.
\]

The two \emph{multiplicities} of $\rho$
are those of its dart types $\alpha$ and $\bar\alpha$, respectively,
\[
 p=|N_\alpha(x)|=d_{AB}^{\ell},\qquad
 q=|N_{\bar\alpha}(y)|=d_{BA}^{\bar\ell}.
\]
Stability makes these counts independent of $x$ and $y$, and
$|V_A|p=|V_B|q$. When $A\ne B$, the edge type $\rho$ and the
starting class determine the dart type uniquely. We therefore also
write $d_{AB}^{\rho}=p$ and $d_{BA}^{\rho}=q$.

Choose $\alpha$ so that $p\ge q$. If $A=B$, then
$p=q$. A directed edge type within one class has separate incoming and
outgoing dart types. An undirected edge type within one class has a single
\emph{self-reverse} dart type, to which each loop contributes two darts.

The \emph{edge relation} of a dart type $\alpha=(A,\ell,B)$ is
\begin{equation}\label{eq:edge-relation}
 R_\alpha=\bigl\{(x,y)\in V_A\times V_B:m_\alpha(x,y)>0\bigr\}.
\end{equation}
It records adjacency without multiplicity. Reversing darts gives
$R_{\bar\alpha}=R_\alpha^{-1}$. In particular, the edge relation
of a self-reverse dart type is symmetric. We call $R_\alpha$ and
its edge type $\rho$ \emph{external} if $A\ne B$ and \emph{internal}
if $A=B$.

\paragraph{Functional edge types and the hardness conditions.}
An edge type $\rho$ is \emph{balanced} if $p=q$ and \emph{unbalanced}
if $p>q$. A balanced type of multiplicity $k=p=q$ is \emph{functional}
if each $x\in V_A$ has exactly one neighbor reached by darts of type $\alpha$.
Indeed, all $k$ darts of type $\alpha$ lead to the same vertex $y\in V_B$
and exhaust its $k$ darts of type $\bar\alpha$. Thus $R_\alpha$ is the graph
of a bijection from $V_A$ to $V_B$, an involution if $\alpha=\bar\alpha$.
In particular, functionality is unchanged when we exchange $\alpha$ and $\bar\alpha$.
A balanced type is \emph{nonfunctional} if two darts of the same type
start at the same vertex and end at distinct vertices.

\Needspace{5\baselineskip}
For an edge type $\rho$ of the reduced target $H$, the conditions of
\cref{sec:intro-ub} read as follows:
\begin{description}
\item[\textcolor{opBlue}{(U) Unbalanced.}]
$p>q$ and $p\ge3$.
\item[\textcolor{opGreen}{(B) Balanced.}]
$p=q\ge3$ and $\rho$ is nonfunctional.
\end{description}
Under (U), $A\ne B$. At each $x\in V_A$, the $p$ darts of type
$\alpha$ lead to at least two distinct neighbors, since at most $q$
can lead to any one vertex. Thus $H$ is residual precisely when every
edge type with $p\ge3$ is balanced and functional.

\Cref{fig:tests} illustrates why the degree refinement matrix alone
determines (U) but not (B). Both $K_4$ and the dipole have the
$1\times 1$ matrix $(3)$, yet only the dipole has a functional edge type.
A graph covers
the dipole exactly when it is cubic and bipartite. The two parts
specify the vertex images and three perfect matchings specify the
edge images.

%% file: k33.tex
\section{Illustrating hardness on \texorpdfstring{$K_{3,3}$}{K3,3}}\label{sec:k33}

We use $K_{3,3}$ to illustrate the hardness reduction of
Kratochv\'il, Proskurowski, and Telle~\cite{regular} for regular
bipartite targets. We describe their approach in terms of
\emph{split gadgets} and \emph{equality wires}.

The uncolored graph $K_{3,3}$ has a single degree refinement class.
We color its two parts red and green to model two distinct classes
$A$ and $B$ of a general target. Thus $V_A=\{a_1,a_2,a_3\}$ and
$V_B=\{b_1,b_2,b_3\}$. In the graph $G$ we construct, $V_A^G$ and
$V_B^G$ are the red and green vertices, respectively.

\input{k33-split}

\paragraph{Split gadgets.}
To obtain the \emph{$A$-split gadget}, replace one red vertex of
$K_{3,3}$ by three red leaves, one at each of its neighbors
(\cref{fig:k33-split}). Interchanging the colors gives the
\emph{$B$-split gadget}.

\begin{lemma}[Split gadget]\label{lem:k33-split}
In every partial covering projection from the $A$-split gadget to
$K_{3,3}$, the three leaves have a common image $x\in V_A$ and their
neighbors map bijectively onto $V_B$. Conversely, every choice of $x$
and every such bijection extend to a partial covering projection.
\end{lemma}
\begin{proof}
The two unsplit red vertices have distinct images, and each is
adjacent to all three green vertices. Thus the green vertices map
bijectively onto $V_B$. At each green vertex, the leaf must map to
the unique vertex of $V_A$ missed by the two unsplit vertices.
Conversely, map the unsplit vertices to the two elements of
$V_A\setminus\{x\}$ in either order. This completes the prescribed
map and makes it locally bijective at every nonleaf.
\end{proof}

\paragraph{Equality wire.}
The middle panel of \cref{fig:k33-split} shows the \emph{equality wire} $W_2$.

\begin{lemma}[Equality wire]\label{lem:k33-wire}
In every partial covering projection from $W_2$ to $K_{3,3}$, both
red leaves and both red junctions map to a single vertex $x\in V_A$,
and both green leaves and both green junctions map to a single
vertex $y\in V_B$. Thus all four leaf edges and both reserved edges
map to $xy$. Conversely, every choice of $x\in V_A$ and $y\in V_B$
is realized by a partial covering projection.
\end{lemma}
\begin{proof}
By \cref{lem:k33-split}, the two $A$-splits have the same leaf image
$x\in V_A$ because they share the red junctions. Similarly the two
$B$-splits agree on $y\in V_B$. Both reserved
edges therefore map to $xy$. At each red junction the two neighbors
inside the splits have distinct images in $V_B\setminus\{y\}$, forcing
the green leaf to map to $y$. Symmetrically the red leaves map to
$x$.

Conversely, fix $x\in V_A$ and $y\in V_B$ and map both reserved edges
to $xy$. In the upper left split, assign the two images in
$V_B\setminus\{y\}$ to the neighbors of the two red junctions in either
order. Reverse this assignment at the junctions in the lower left
split. Do the same on the right with $V_A\setminus\{x\}$. By
\cref{lem:k33-split}, these choices extend within each split, and mapping the
leaves as stated completes the star bijections at the junctions.
\end{proof}

\paragraph{Synchronizing two edges.}
Let $xy$ and $x'y'$ be vertex-disjoint edges of $G$, with $x,x'\in V_A^G$
and $y,y'\in V_B^G$. To force both edges to map to the same edge of
$K_{3,3}$, delete them and identify the two red-green leaf pairs of
a fresh $W_2$ with $(x,y)$ and $(x',y')$, respectively.
By \cref{lem:k33-wire}, every covering projection $f$ from the
resulting graph to $K_{3,3}$ satisfies
\[
 f(x)=f(x') \qquad\text{and}\qquad f(y)=f(y').
\]
Restoring the two edges gives a cover of the original graph, since
each endpoint sees the same neighbor image as before. Conversely,
every cover of $G$ satisfying these equalities extends across the wire.

\Needspace{10\baselineskip}
\begin{proposition}\label{prop:k33}
The problem $\Cover{K_{3,3}}$ is $\NP$-complete even for connected
simple cubic bipartite inputs, both with and without the bipartition
colors.
\end{proposition}

\begin{proof}
We reduce from the problem of deciding whether a connected simple cubic graph
$X$ admits a proper edge $3$-coloring, which is $\NP$-complete~\cite{holyer,kochol}.

\input{k33-edge}

For each $u\in V(X)$ take a copy of $K_{3,3}$ with a red root $r_u$
as the \emph{vertex gadget} for $u$. Label its three green vertices
$s_{u,e}$ by the edges $e$ incident with $u$.
The image of $s_{u,e}$ encodes the color of the dart of
$e$ at $u$. If $f(s_{u,e})=b_j$, we give this dart color $j$.
Each of the two other red vertices is adjacent to all three green
vertices, so local bijectivity forces the three dart colors to be distinct.

It remains to make the two darts of each edge $e=uv$ agree.
Synchronize $r_us_{u,e}$
and $r_vs_{v,e}$ with a fresh $W_2$ as in \cref{fig:k33-edge}.
This gives a simple cubic bipartite
graph $G$ of linear size. Each wire reconnects the endpoints of both
deleted edges and joins their two vertex gadgets. Hence $G$ is connected
because $X$ is connected.

The wires replace only edges incident with the roots, so each vertex
gadget still forces three distinct colors. In any covering projection
$f$ from $G$ to $K_{3,3}$, \cref{lem:k33-wire} gives
$f(s_{u,e})=f(s_{v,e})$ for each
$e=uv$, so the dart colors define a proper edge $3$-coloring of $X$.

Conversely, given a proper edge $3$-coloring, map every root to $a_1$
and each $s_{u,e}$ to $b_j$ for the color $j$ of $e$. This extends to
an isomorphism on each original copy of $K_{3,3}$. Both edges for $e$
map to $a_1b_j$, so these isomorphisms extend across all wires.

Finally, forgetting the colors on both graphs preserves the answer.
Since $G$ is connected, any cover respects the bipartition up to a
single exchange of the two parts, which is an automorphism of $K_{3,3}$.
Membership in $\NP$ follows by checking the projection.
\end{proof}

%% file: multicovers.tex
\section{Multicovers and completion of partial covers}\label{sec:multicovers}

In \cref{sec:k33} we could map a red vertex of $K_{3,3}$ to any red
vertex and its three green neighbors to the three green vertices in
any order. Every such choice extends to an automorphism of $K_{3,3}$.
For a general target $H$, no such automorphism need exist.

The Generalized Multicover Lemma gives us the same freedom at one
vertex of a larger cover of $H$. We can choose any vertex of the
prescribed class as the image of the root and any type-preserving
bijection between their stars. Every such choice extends to a covering
projection onto $H$.

This local flexibility lets us construct split gadgets for other
targets. It also gives us the Partial Completion Lemma. We can
complete a graph $Q$ to a single graph $Q^+$ so that every partial
covering projection from $Q$ to $H$ extends to a covering projection
from $Q^+$ to $H$.

\subsection{Multicovers and local flexibility}

Kratochv\'il, Proskurowski, and Telle~\cite{regular} introduced
multicovers for regular graphs. We extend their idea to arbitrary
colored multigraphs and require a single rooted graph to work for
an entire finite family of targets with the same profile.

Let $M_A$ be a connected graph with the same profile as $H$ and a
distinguished vertex $r$ of class $A$. We say that $M_A$ is
\emph{locally flexible at $r$} with respect to $H$ if, for every
$x\in V_A$, every type-preserving bijection
\[
  \sigma\colon \starof{M_A}{r}\longrightarrow \starof Hx
\]
extends to a covering projection $f\colon M_A\to H$ with $f(r)=x$.
Thus we can prescribe the images of individual darts, even when
several of them lead to the same neighbor. We call such a rooted
graph $(M_A,r)$ a \emph{multicover} of $H$ rooted in class $A$.

\begin{lemma}[Generalized Multicover]\label{lem:multicover}
Let $\mathcal H$ be a finite nonempty family of connected graphs
with the same profile. For every class $A$ there is a finite simple
graph $M_A$ with a root $r$ of class $A$ such that $(M_A,r)$ is a
multicover of every $H\in\mathcal H$.
\end{lemma}

We first choose a simple reference graph $G$ with the common profile.
The constructions in \cref{fig:gm-tools,fig:rooted-product} then do the main work.
The first realizes every prescribed bijection at \emph{some} vertex
of a common cover. The second brings all these choices together at
\emph{one} root.

\input{multicover-tools}

\begin{lemma}\label{lem:simple-cover}
Every connected graph $H$ has a connected simple cover.
\end{lemma}
\begin{proof}
Let $m=|E(H)|$ and $N=2m+1$. Assign the edges of $H$ distinct
shifts $s_e\in\{1,\ldots,m\}$. Replace each vertex $x$ by $N$ copies
$(x,i)$ of the same color, indexed by $i\in\mathbb Z_N$.
For each edge $e=xy$, choose a dart $d$ of $e$ such that
$\iota(d)=x$ and $\iota(\bar d)=y$. For a loop, either dart will do.
For every $i\in\mathbb Z_N$,
join $(x,i)$ to $(y,i+s_e)$ by an edge whose darts project to
$d$ and $\bar d$, respectively, and inherit their labels.

The projection $(x,i)\mapsto x$ is locally bijective. Indeed, at
each copy of $x$ the dart $d$ lifts exactly once, and likewise for
$\bar d$ at each copy of $y$. Even when $x=y$, the two lifts at
$(x,i)$ lead to distinct vertices $(x,i+s_e)$ and $(x,i-s_e)$,
since $2s_e\ne 0$ in $\mathbb Z_N$.

No lift is a loop, since all shifts are nonzero. Lifts of distinct
edges cannot be parallel, since the shifts are distinct even up to
sign. Thus the resulting graph is simple. Retain any connected
component.
\end{proof}

\begin{lemma}[Common Flexible Cover]\label{lem:common-flexible}
Let $G$ and $H$ be connected graphs with the same profile.
There is a common cover $F$, possibly disconnected, with covering
projections $f_G\colon F\to G$ and $f_H\colon F\to H$ satisfying
the following property. For every class $A$, every pair of vertices
$u\in V_A^G$ and $x\in V_A^H$, and every type-preserving bijection
$\sigma\colon\starof Gu\to\starof Hx$, some $w\in V_A^F$ satisfies
\[
 f_G(w)=u,\qquad f_H(w)=x,\qquad f_H|_w=\sigma\circ f_G|_w.
\]
If either $G$ or $H$ is simple, then $F$ is simple.
\end{lemma}

\begin{proof}
We first construct the stars of $F$ and then pair their darts.
A vertex $w$ over $u$ and $x$ must specify how the two projections
match the darts at $u$ with those at $x$. We record this choice in
a triple $(u,x,\sigma)$ and include every possible triple.

\input{dart-pairing}

\paragraph{Constructing the stars.}
At a vertex representing $(u,x,\sigma)$, add one dart for each
$d\in\starof Gu$. Give it the label $\lambda(d)$ and the
\emph{auxiliary label} $(d,\sigma(d))$ recording its intended images
in $G$ and $H$. Since $\sigma$ preserves dart types,
$\lambda(d)=\lambda(\sigma(d))$. A dart with auxiliary label $(d,d')$
must be paired with one labeled $(\bar d,\bar d')$ if both projections
are to preserve the pairing.

\paragraph{Why we need copies.}
Consider $G=H=K_{2,3}$ with the degree-three vertices in $A$ and
the degree-two vertices in $B$ (\cref{fig:dart-pairing}). Fix darts
$d$ and $d'$ from $A$ to $B$ in the two graphs. Of the $3!$ bijections
at their starting vertices, two send $d$ to $d'$, since we can match
the other two darts in either order. At the opposite ends, only one
of the $2!$ bijections sends $\bar d$ to $\bar d'$. Taking one copy
of every triple in $A$ and two copies of every triple in $B$ makes
the counts agree.

\paragraph{Choosing the number of copies.}
In general, let $p_\alpha$ be the number of darts of type $\alpha$
at each vertex of its starting class. For each class $A$, put
\[
 n_A=|V_A^G|,\qquad S_A=\prod_{\alpha=(A,\ell,B)}p_\alpha!.
\]
For fixed $u\in V_A^G$ and $x\in V_A^H$ there are $S_A$ possible
bijections, since we can permute the darts of each type independently.
Thus for each fixed $x$ there are $n_AS_A$ triples over $x$.
To give every vertex of $H$ the same number $L$ of preimages, choose
$L$ to be a positive common multiple of the numbers $n_AS_A$ and
make $c_A=L/(n_AS_A)$ copies of every triple in class $A$.
In \cref{fig:dart-pairing}, $L=12$ gives $c_A=12/(2\cdot 6)=1$
and $c_B=12/(3\cdot 2)=2$.

\paragraph{Pairing the darts.}
Fix darts $d$ of $G$ and $d'$ of $H$ of type $\alpha=(A,\ell,B)$.
Their starting vertices determine $u$ and $x$. Requiring
$\sigma(d)=d'$ replaces the factor $p_\alpha!$ in $S_A$ by
$(p_\alpha-1)!$. Hence the number of darts with auxiliary label
$(d,d')$ is
\[
 \underbrace{c_A}_{\text{copies per triple}}\cdot
 \underbrace{\frac{S_A}{p_\alpha}}_{\text{bijections sending }d\text{ to }d'}
 =\frac{L}{n_Ap_\alpha}
 =\frac{L}{n_Bp_{\bar\alpha}}
 =c_B\cdot\frac{S_B}{p_{\bar\alpha}}.
\]
The middle equality follows from balance in $G$. The last expression
counts the darts with auxiliary label $(\bar d,\bar d')$.
For each pair of opposite auxiliary labels, pair the two sets of
darts bijectively. They are disjoint even for a self-reverse dart
type, since no dart is its own reverse.

At each copy $w$ of $(u,x,\sigma)$, set $f_G(w)=u$ and $f_H(w)=x$.
For each dart $d_F$ with auxiliary label $(d,d')$, set
$f_G(d_F)=d$ and $f_H(d_F)=d'$. These maps preserve incidence,
pairing and dart labels. At $w$, there is exactly one dart with
auxiliary label $(d,\sigma(d))$ for each $d\in\starof Gu$.
Thus both projections are locally bijective and induce the required
bijection $\sigma$.

Finally, any graph covering a simple graph is itself simple, since
a loop would project to a loop and parallel edges would have to
project to distinct parallel edges.
\end{proof}

\paragraph{Fiber products.}
Let $C_1,\ldots,C_s$ be covers of $G$ with covering projections
$f_i\colon C_i\to G$, $1\le i\le s$. Their \emph{fiber product}
$F=C_1\times_G\cdots\times_G C_s$, also called the
\emph{pullback}~\cite[Section~1.3]{stallings},
is obtained by taking the Cartesian product of the fibers over each
vertex of $G$ and likewise over each dart of $G$. Explicitly,
\begin{align*}
 V(F)&=\bigl\{(v_1,\ldots,v_s)\in\textstyle\prod_i V(C_i)
              :f_1(v_1)=\cdots=f_s(v_s)\bigr\},\\
 D(F)&=\bigl\{(d_1,\ldots,d_s)\in\textstyle\prod_i D(C_i)
              :f_1(d_1)=\cdots=f_s(d_s)\bigr\}.
\end{align*}
Incidence and pairing act coordinatewise. Colors and labels are
inherited from the common image in $G$.

Let $f\colon F\to G$ send each tuple to its common image, and let
$g_i\colon F\to C_i$ select its $i$th coordinate, both on vertices
and on darts. Then $f_i\circ g_i=f$ for every $i$.

All these maps are covering projections. Indeed, fix a vertex
$(v_1,\ldots,v_s)$ of $F$ over $v\in V(G)$. Each dart $d$ at $v$
has a unique lift $d_i$ at each $v_i$. These lifts form the unique
dart $(d_1,\ldots,d_s)$ over $d$ at the chosen tuple. As $d$ ranges
over $\starof Gv$, its lift $d_i$ runs through $\starof{C_i}{v_i}$
exactly once. Thus both $f$ and each $g_i$ are locally bijective.

The factors $C_i$ need not be connected. Choose $w_i\in V(C_i)$
with $f_1(w_1)=\cdots=f_s(w_s)=u$. The \emph{rooted fiber product}
is the component $M$ of $F$ containing $r=(w_1,\ldots,w_s)$.
On restricting the maps to $M$, we still have $g_i(r)=w_i$ and
$f_i\circ g_i=f$. Each $g_i$ remains locally bijective and maps $M$
onto the component of $C_i$ containing $w_i$. If any $C_i$ is simple,
then so is $M$.

\input{rooted-product}

\paragraph{Example.}
The fiber product of two connected covers can be disconnected.
In \cref{fig:rooted-product}, let $h\colon Q_3\to K_4$ identify each
vertex $v$ of the cube with its opposite vertex $\bar v$. This is a
two-fold cover since the three neighbors of $v$ belong to the three
other pairs of opposite vertices.

Take two copies of $h$. If $h^{-1}(u)=\{a,b\}$, precisely four
vertices of the fiber product map to $u$, namely $(a,a)$, $(b,b)$,
$(a,b)$ and $(b,a)$. The first two pairs have equal coordinates
and the other two have opposite coordinates.

This distinction is preserved along every edge. Indeed, for each
edge $vv'$ of the cube, the lift of its image starting at $\bar v$
ends at $\bar v'$. Thus the fiber product is the disjoint union of
two cubes, one on the vertices $(v,v)$ and the other on the vertices
$(v,\bar v)$. Choosing $(a,a)$ as the root selects the first cube,
while choosing $(a,b)$ selects the second.

\Needspace{6\baselineskip}
\begin{proof}[Proof of \cref{lem:multicover}]
Write $\mathcal H=\{H_1,\ldots,H_s\}$. By \cref{lem:simple-cover},
choose a connected simple cover $G$ of $H_1$ and fix $u\in V_A^G$.
For each $H_j$, \cref{lem:common-flexible} gives a common cover $F_j$
with projections $f_{j,G}\colon F_j\to G$ and
$f_{j,H_j}\colon F_j\to H_j$.

For each triple $i=(j,x,\sigma)$ with $x\in V_A^{H_j}$ and
$\sigma\colon\starof Gu\to\starof{H_j}x$ a type-preserving bijection,
choose $w_i\in V_A^{F_j}$ such that
\[
 f_{j,G}(w_i)=u,\qquad f_{j,H_j}(w_i)=x,\qquad
 f_{j,H_j}|_{w_i}=\sigma\circ f_{j,G}|_{w_i}.
\]
Take the rooted fiber product $(M_A,r)$ over $G$, using $F_j$ with
root $w_i$ once for each triple $i=(j,x,\sigma)$
(\cref{fig:gm-construction}). Each coordinate projection
$g_i\colon M_A\to F_j$ sends $r$ to $w_i$. All compositions
$f_{j,G}\circ g_i$ give the same covering projection $f_G$ onto $G$,
so $M_A$ is simple.

\input{multicover-construction}

To verify local flexibility, choose $H_j$, $x\in V_A^{H_j}$ and a
type-preserving bijection $\tau\colon\starof{M_A}r\to\starof{H_j}x$.
Since $f_G|_r$ is a bijection, we can transfer this prescription to $u$
by setting $\sigma=\tau\circ (f_G|_r)^{-1}$. For $i=(j,x,\sigma)$,
the composition $f=f_{j,H_j}\circ g_i$ is locally bijective and
therefore covers the connected graph $H_j$. It sends $r$ to $x$ and satisfies
\[
 f|_r=f_{j,H_j}|_{w_i}\circ g_i|_r
     =\sigma\circ f_{j,G}|_{w_i}\circ g_i|_r
     =\sigma\circ f_G|_r=\tau.\qedhere
\]
\end{proof}

\Needspace{12\baselineskip}
\subsection{Completing a partial cover}\label{sec:completion}

The basic operation in the construction is a \emph{flip}. It changes
only the pairing of four darts, leaving their incidences and labels
unchanged (\cref{fig:flip}).

\input{flip}

\begin{lemma}[Flip]\label{lem:flip}
Let $f$ be a partial covering projection from $G$ to $H$ and let
$d_1,d_2$ be distinct darts of $G$ with $f(d_1)=f(d_2)$.
Form $G'$ by replacing the pairs
\[
 \{d_1,\bar d_1\},\quad \{d_2,\bar d_2\}
 \qquad\text{by}\qquad
 \{d_1,\bar d_2\},\quad \{d_2,\bar d_1\}.
\]
Then $f$ is a partial covering projection from $G'$ to $H$.
If $f$ was a covering projection, it remains one.
\end{lemma}
\begin{proof}
Both $\bar d_1$ and $\bar d_2$ map to the dart paired with $f(d_1)$
in $H$. Thus the four darts are distinct and $f$ preserves the new
pairing. Its restriction to each star is unchanged.
\end{proof}

When we seek a partial covering projection from $Q$ to $H$, vertices
of $Q$ may have degree less than three. Their colors specify their
intended degree refinement classes in $H$, so we do not recompute
degree refinement on $Q$.

Fiala~\cite[Lemma~2.2]{fiala-thesis} extends a given partial covering
projection $f$ from $Q$ to $H$ by completing matchings between its
fibers. Our construction is independent of $f$. From $Q$ with its
prescribed classes and $H$ alone, we construct a single $Q^+$ to which
\emph{every} such projection extends (\cref{fig:partial-completion}).

\input{partial-completion}
\input{completion-construction}

\begin{lemma}[Partial Completion]\label{lem:completion}
Let $H$ be connected. Let $Q$ be a nonempty graph using only
dart types of $H$. For each dart type $\alpha$, suppose that each
vertex of $Q$ has at most $p_\alpha$ darts of type $\alpha$.
Then there exists a graph $Q^+$ with the same profile as $H$
containing $Q$ as an induced subgraph, such that every partial
covering projection from $Q$ to $H$ extends to a covering projection
from $Q^+$ to $H$. In particular,
\[
 Q\pcovers H\quad\Longleftrightarrow\quad Q^+\covers H.
\]
If $Q$ is simple, we can keep $Q^+$ simple. If $Q$ is connected,
we can keep $Q^+$ connected.
For fixed $H$, we can construct $Q^+$ in linear time.
\end{lemma}
\begin{proof}
Apply the Generalized Multicover Lemma~\ref{lem:multicover} to
$\{H\}$. For each $v\in V_A^Q$, take a fresh copy of $M_A$ rooted
at $v$. Assign the darts of $Q$
at $v$ injectively to root darts of the same type.
\Cref{fig:completion-construction} illustrates the construction for a path.

For each edge $vw$ of $Q$, let $va$ and $wb$ be the edges selected
by its two darts. Flip them to obtain $vw$ and $ab$ as in
\cref{fig:flip}. The selected root darts have reverse types, so
the flip preserves all dart types. Since the multicovers are simple,
the selected edges are distinct even for a loop $v=w$, and no two
selected edges share a nonroot endpoint. Thus $Q^+$ has the same
profile as $H$ and the roots induce $Q$. If $Q$ is simple, each
edge $ab$ joins distinct copies, so $Q^+$ is simple as well.

Let $f$ be any partial covering projection from $Q$ to $H$.
We first read \cref{fig:completion-construction} from right to left.
For each edge $vw$ of $Q$, extend $f$ to the edge $ab$ created by
the same flip. Set $f(a)=f(w)$ and $f(b)=f(v)$, and map the darts
at $a$ and $b$ to the images of the darts of $vw$ at $w$ and $v$,
respectively. This gives a partial covering projection on $Q$
together with the disjoint edges $ab$.

Undo all flips. By the Flip Lemma~\ref{lem:flip}, we now have a
partial covering projection on the subgraph of each multicover
consisting of its root and the selected incident edges. At each
root $v$, the selected darts map injectively into $\starof H{f(v)}$.
Since the two stars have the same number of darts of each type,
we can match the remaining darts type by type to extend this
injection to a type-preserving bijection
$\starof{M_A}v\to\starof H{f(v)}$. By local flexibility, this
bijection extends to a covering projection of the entire copy of
$M_A$ onto $H$.

Finally, perform all flips again. The selected darts retain their
prescribed images, so the Flip Lemma~\ref{lem:flip} gives a covering
projection from $Q^+$ to $H$ extending $f$.

Conversely, restriction to $Q$ gives a partial covering projection.
For connected $Q$, keep only the component containing the roots.
For fixed $H$, each copy and each flip take constant time.
\end{proof}

\paragraph{Remark.}
For a finite family $\mathcal H$ of connected graphs with the same
profile, we can use the common multicovers from the Generalized
Multicover Lemma~\ref{lem:multicover}. The flips are independent of
the choice of $H\in\mathcal H$, so the same completion $Q^+$ works
for every $H\in\mathcal H$.

\input{completion-consequences}

\subsection{Assigning images to darts}\label{sec:assign-darts}

In a gadget proof we often know where the vertices should map.
When several parallel edges of $H$ have the same type, choosing their
preimages independently at each vertex may send the two darts of an
edge to different edges of $H$. A local count suffices to avoid this.

Bok et al.~\cite[Definition~6 and Propositions~7--8]{bok-semi}
showed that, for graphs without semi-edges, a vertex map extends
to a covering projection if and only if it is \emph{degree-obedient}.
In colored mixed multigraphs we count each color and direction
separately~\cite{bok}. Partial covering projections may
leave target darts unused.

Suppose $Q$ uses only dart types of $H$ and $g\colon V(Q)\to V(H)$
maps each vertex to its prescribed class. We call $g$
\emph{weakly degree-obedient} if, for every dart type
$\alpha=(A,\ell,B)$ and every $v\in V_A^Q$,
\[
 g\bigl(N_\alpha^Q(v)\bigr)\subseteq N_\alpha\bigl(g(v)\bigr).
\]
If equality holds throughout, $g$ is \emph{degree-obedient}.

\begin{lemma}\label{lem:darts}
Suppose $Q$ uses only dart types of $H$.
A class-preserving vertex map $g\colon V(Q)\to V(H)$ extends to a
partial covering projection if and only if it is weakly degree-obedient.
If $Q$ and $H$ have the same profile, every such extension is a
covering projection.
\end{lemma}

\input{dart-assignment}

\begin{proof}
The inclusion is necessary since a partial covering projection maps
the darts of type $\alpha$ at $v$ injectively to darts of the same
type at $g(v)$, preserving the images of their endpoints.

Conversely, suppose $g$ is weakly degree-obedient. Add isolated
vertices and extend $g$ so that every fiber has the same positive
size $n$. We construct $Q'$ by adding the missing darts at each vertex
to attain equality in every multiset inclusion (\cref{fig:dart-assignment}).

For each dart type $\alpha$ and pair $x,y$ of target vertices,
we need $n m_\alpha(x,y)$ darts of type $\alpha$ from the fiber
of $x$ to that of $y$. We need equally many reverse darts, since
$m_\alpha(x,y)=m_{\bar\alpha}(y,x)$. Unless $x=y$ and $\alpha=\bar\alpha$, each edge in this group
contributes one dart to each count. Thus we can pair the missing
darts bijectively with the missing reverse darts, even for directed loops.

It remains to consider $x=y$ and $\alpha=\bar\alpha$. Here each undirected
loop at $x$ contributes two darts to $m_\alpha(x,x)$, and each
existing edge of this type within the fiber contributes two darts.
Thus the total deficit is even, and we can again pair the missing
darts arbitrarily.

By the characterization of Bok et al.~\cite{bok-semi,bok}, the
resulting degree-obedient map extends to a covering projection
$f\colon Q'\covers H$. Restricting it to $Q$ gives the desired partial covering
projection. If $Q$ and $H$ have the same profile, corresponding
stars have equal size, so local injectivity implies local bijectivity.
\end{proof}

%% file: multicover-tools.tex
\tikzset{gm map/.style={opGray,semithick,-{Stealth[length=2.2mm]}},
 gm local/.style={gm map,opOrange, dashed},
 gm diagram/.style={font=\small, line cap=round}}
\newcommand{\gmGraph}[6]{%
 \begin{scope}[shift={(#1,#2)}]
 \draw[draw=#3,fill=#3BG!62,semithick] (0,0) ellipse (1.13 and .56);
 \node[text=#3] at (-.58,0) {$#4$};
 \begin{scope}[shift={(.30,.06)},rotate=#6]
 \foreach \a/\c in {-150/opPurpleTitle,-110/opOrangeLink,-70/opPurpleTitle,-30/opOrangeLink}{
   \draw[\c,line width=1.25pt] (0,0)--(\a:.39);
 }
 \end{scope}
 \filldraw[fill=opRedBG,draw=opRed,thick] (.30,.06) circle (.073);
 \node[anchor=west,inner sep=0pt] at (.42,.17) {$#5$};
 \end{scope}}
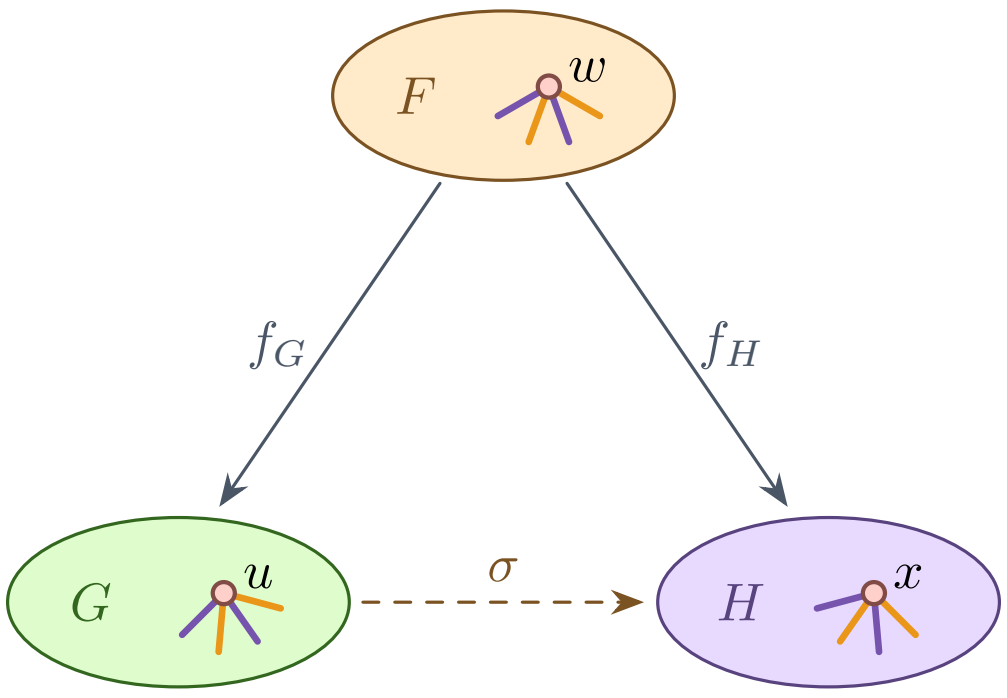
\begin{figure}[!b]
\centering
\begin{tikzpicture}[gm diagram]
 \gmGraph{0}{3.35}{opOrange}{F}{w}{0}
 \gmGraph{-2.15}{0}{opGreen}{G}{u}{15}
 \gmGraph{2.15}{0}{opPurple}{H}{x}{-15}
 \draw[gm map] (-.42,2.77)--node[left] {$f_G$} (-1.88,.63);
 \draw[gm map] (.42,2.77)--node[right] {$f_H$} (1.88,.63);
 \draw[gm local] (-.93,0)--node[above] {$\sigma$} (.93,0);
\end{tikzpicture}
\caption{A common flexible cover. The projections $f_G$ and $f_H$
realize the prescribed bijection $\sigma$ at $w$. Each dart at $w$
projects to a dart $d$ at $u$ and to the corresponding dart
$\sigma(d)$ at $x$.}
\label{fig:gm-tools}
\end{figure}

%% file: completion-consequences.tex
\subsection{Complexity consequences of partial completion}\label{sec:completion-consequences}

For a fixed target $F$, the problem $\PartialCover F$ asks whether
$Q\pcovers F$ for a given graph $Q$. The choice of vertex colors
matters here. A covering projection preserves degree refinement
classes by \cref{lem:refine}, but a partial covering projection need
not do so. For example, an isolated vertex can map to any vertex of
its color, regardless of degree.

\paragraph{Prescribed classes.}
Write $H^\ast$ for $H$ with its degree refinement classes as vertex
colors. Thus an instance of $\PartialCover{H^\ast}$ prescribes for
each vertex of $Q$ the class of its image in $H$. These prescriptions
are part of the input, even when $H$ was originally uncolored.

\begin{corollary}\label{cor:partial-equivalence}
For every fixed connected $H$, the problems $\Cover H$ and
$\PartialCover{H^\ast}$ reduce to each other in linear time.
\end{corollary}
\begin{proof}
Given an instance of $\Cover H$, check its profile and assign the
corresponding classes as in \cref{lem:refine}. Once the counts agree,
local injectivity implies local bijectivity at every vertex.

Conversely, given an instance of $\PartialCover{H^\ast}$, check that
all dart types occur in $H^\ast$ and that their multiplicities do not
exceed the prescribed bounds. Apply the Partial Completion
Lemma~\ref{lem:completion} to $H^\ast$ and restore the original colors
on $Q^+$. Since $Q^+$ has the same profile as $H^\ast$, every cover
of $H$ respects the prescribed classes by \cref{lem:refine}. In either
direction a failed check gives a fixed no-instance.
\end{proof}

Fiala and Kratochv\'il~\cite[Corollary~2.4]{fkpartial} proved the
reduction from full to partial covering for simple graphs even without
prescribed classes. In the reverse direction, \cref{cor:partial-equivalence}
applies directly whenever the original colors already distinguish
the classes. More generally, a hardness reduction for $\PartialCover H$
suffices if it can also prescribe the classes in polynomial time
while preserving at least one solution on every yes-instance.

An uncolored regular graph has only one class. For connected simple regular targets of degree at least three,
the known $\NP$-completeness of partial covering
\cite[Corollary~2.7]{fkpartial} thus transfers to full covering.
That result was itself deduced from hardness of full covering.

The distinction is essential even for simple graphs. Consider the
unreduced graph $\Theta(1,3,5)$ consisting of two vertices joined
by three internally disjoint paths of lengths $1$, $3$ and $5$.
Without prescribed classes, partial covering is $\NP$-complete by
the result of Fiala, Kratochv\'il, and P\'or~\cite{fkp-theta} for
three distinct odd lengths. Full covering is easy. Suppressing the
degree-two vertices as in \cref{prop:kernel} gives a dipole with
three differently colored edges. It suffices to check bipartiteness
and that each vertex sees each of the three colors exactly once.

\paragraph{Color-induced subgraphs.}
Choose a nonempty set $\mathcal A$ of classes of $H$ and a set
$\mathcal R$ of edge types with both ends in these classes.
The \emph{color-induced subgraph} $F$ of $H^\ast$ has
\[
 V(F)=\bigcup_{A\in\mathcal A}V_A,\qquad
 E(F)=\bigcup_{\rho\in\mathcal R}E_\rho(H).
\]
If $F$ is disconnected, each input component in $\Cover F$ may cover
any one component of $F$.

\begin{corollary}\label{cor:color-induced}
Let $H$ be fixed and connected and let $F$ be a color-induced subgraph
of $H$. Both $\Cover F$ and $\PartialCover F$ reduce to $\Cover H$
in linear time. If either problem is $\NP$-complete, so is $\Cover H$.
\end{corollary}
\begin{proof}
On inputs using only the selected vertex colors and edge types,
\[
 Q\pcovers F \quad\Longleftrightarrow\quad Q\pcovers H^\ast.
\]
Indeed, the colors force all vertex images into $F$, and every edge
of $H^\ast$ of a selected type belongs to $F$. For $\Cover F$ we
additionally check that each vertex has exactly the prescribed number
of darts of each selected type. Then any partial covering projection
to $F$ is locally bijective. Reject failed checks as before and apply
\cref{cor:partial-equivalence}.
\end{proof}

For an undirected type $\rho$ within one class, $H_\rho$ is a
color-induced subgraph with one vertex color and one edge color.
If it is simple, connected and $k$-regular with $k\ge3$, then
$\Cover{H_\rho}$ is $\NP$-complete by Fiala's theorem~\cite{fiala},
and so is $\Cover H$.

For any type $\rho$ witnessing (U) or (B), we can take $F=H_\rho$.
If $H_\rho$ is disconnected, hardness for one component alone
does not suffice since the input may cover another component.

%% file: splits.tex
\section{Split gadgets}\label{sec:splits}

The main step in extending the hardness reduction for $K_{3,3}$ to
a general target $H$ is to construct \emph{split gadgets}. We prove
that if even one dart type has multiplicity at least three, then
\emph{every} degree refinement class admits a connected simple split
gadget (\cref{thm:all-splits}). In \cref{sec:star-hardness} we combine
these gadgets into equality wires and use them to prove
$\NP$-completeness in cases (U) and (B).

In \cref{lem:k33-split}, we split one vertex of $K_{3,3}$ into
three leaves. In every partial covering projection the leaves still
behave as a single vertex. They have a common image and their darts
map bijectively onto its star. Conversely, we can prescribe the image
and the bijection. For general $H$, the Generalized Multicover
Lemma~\ref{lem:multicover} gives us this freedom by providing a cover
with a locally flexible vertex. The difficulty is to prevent new
mappings from appearing when we split that vertex.

We count the original vertices in each fiber. For regular bipartite
targets, these counts suffice to prove that every cover has the split
property. This fails already for biregular bipartite targets
(\cref{sec:regular-splits}). However, after splitting a vertex of
degree $k$, any two fiber sizes still differ by at most $k$
(\cref{sec:split-property}). If we can force the fiber sizes over
one class to be congruent modulo some $t>k$, they must be equal.

For a dart type joining distinct classes, we link \emph{cherry gadgets} (\cref{sec:cherry}) to force groups
of $t$ vertices to have a common image. This \emph{amplification}
gives the desired congruence. By passing to a further cover, we
control the remaining fibers and obtain our first split gadget
(\cref{sec:biregular-splits,sec:cherry-amplifiers}).

Using split gadgets in place of cherries, we propagate the construction
from one class to all others (\cref{sec:opposite-split}). Finally,
we ensure connectivity and use the bipartite double cover to handle
dart types within a single class (\cref{sec:all-splits}).

\input{split-root}

\subsection{The split property}\label{sec:split-property}

Let $K$ be a cover of $H$ and let $u\in V_A^K$ have incident darts
$d_1,\dots,d_k$. We \emph{split} $u$ by replacing it with $k$ leaves
$u_1,\dots,u_k$ of class $A$, making $u_i$ incident with $d_i$
(\cref{fig:split-root}). All other incidences, dart labels and
pairings remain unchanged. In particular, a loop at $u$ becomes
an edge between two leaves. We denote the resulting graph by $\splitat{K}{u}$.

\Needspace{7\baselineskip}
Every covering projection from $K$ to $H$ induces a partial covering
projection from $\splitat{K}{u}$ to $H$ by mapping each leaf to the image of $u$.
We say that $K$ has the \emph{split property at $u$} with respect to
$H$ if the converse holds. In other words, for every partial covering
projection $f\colon \splitat{K}{u}\to H$, there is an $x\in V_A$ such that
\[
 f(u_1)=\cdots=f(u_k)=x
 \qquad\text{and}\qquad
 d_i\longmapsto f(d_i)\ \text{is a bijection from }
 \starof Ku\ \text{onto }\starof Hx.
\]
Thus identifying the leaves recovers a covering projection without
changing any dart images. For simple $K$ and $H$, the bijection
means that the neighbors of $u$ map bijectively onto those of $x$.

We call $\splitat{K}{u}$ an \emph{$A$-split gadget} for $H$ if $K$ has the
split property at $u$ and is locally flexible there. The latter
condition guarantees that every choice of $x\in V_A$ and every
type-preserving bijection $\starof Ku\to\starof Hx$ can be realized.

For a partial covering projection $f\colon\splitat{K}{u}\to H$,
let $h_x$ count the original vertices mapped to $x$ and let $p(d)$
count the split leaves whose dart maps to $d$. Thus
\[
 h_x=\bigl|f^{-1}(x)\cap V(K)\bigr|,\qquad
 p(d)=\bigl|\{i\in\{1,\dots,k\}:f(d_i)=d\}\bigr|.
\]
The graph $K$ has the split property at $u$ if and only if
for every such $f$ there exists $z\in V_A$ such that
\[
 p(d)=
 \begin{cases}
 1 & \text{if }\iota(d)=z,\\
 0 & \text{otherwise},
 \end{cases}
 \qquad \forall d\in D(H).
\]
Indeed, the split leaves then use every dart at $z$ exactly once,
and preservation of incidence forces all of them to map to $z$.

\begin{lemma}[Fiber variation]\label{lem:fiber-variation}
If $H$ is connected and $u$ has degree $k$, then every partial
covering projection $f\colon\splitat{K}{u}\to H$ satisfies
\[
 \sum_{e=xy\in E(H)}\!\!\!|h_x-h_y|\le k.
\]
In particular, $|h_x-h_y|\le k$ for all $x,y\in V(H)$.
\end{lemma}
\begin{proof}
Fix an edge $e=xy$ of $H$ with darts $d$
at $x$ and $\bar d$ at $y$. At every original vertex, $f$ is locally
bijective since it preserves classes and hence star sizes. Thus each
of the $h_x$ original vertices over $x$ contributes exactly one
preimage of $d$, and the split leaves contribute $p(d)$ more.
The same count applies to $\bar d$. Pairing gives a bijection
between the two sets of preimages, so
\[
 h_x+p(d)=|f^{-1}(d)|=|f^{-1}(\bar d)|=h_y+p(\bar d).
\]
Rearranging and taking absolute values gives
\[
 |h_x-h_y|=|p(\bar d)-p(d)|\le p(d)+p(\bar d).
\]

Summing over the edges of $H$ counts each dart exactly once on the right. Hence
\[
 \sum_{e=xy\in E(H)}\!\!\!|h_x-h_y|
 \le \sum_{d\in D(H)}p(d)=k.
\]
The last equality counts the unique dart of each of the $k$ split leaves.

Finally, for arbitrary $x,y\in V(H)$, choose a simple path $P$ from
$x$ to $y$ in $H$. By the triangle inequality and since $P$ uses
each edge at most once,
\[
 |h_x-h_y|\le \sum_{uv\in E(P)}|h_u-h_v|
 \le \sum_{uv\in E(H)}|h_u-h_v|\le k. \qedhere
\]
\end{proof}

\begin{corollary}\label{cor:missing-vertex}
Let $A,B$ be distinct adjacent classes of a connected graph $H$.
Let $K$ be an $m$-fold cover of $H$, let $u\in V_B^K$,
and let $f\colon\splitat{K}{u}\to H$ be a partial covering projection.
If the $A$-fiber sizes are congruent modulo an integer greater than $\delta_B$,
then every fiber over $V_A\cup V_B$ has size $m$ except
for one fiber over $y_*\in V_B$, which has size $m-1$.
\end{corollary}
\begin{proof}
By \cref{lem:fiber-variation}, the congruent $A$-fiber sizes differ
by at most $\delta_B$, so they all equal their average $m$.

For any edge $xy$ with $x\in V_A$ and $y\in V_B$, only the
$B$-end can be a split leaf. Hence $h_y\le h_x=m$. Every vertex
of class $B$ has such a neighbor by degree refinement. The $B$-fibers have total size
$m|V_B|-1$. Thus one $B$-fiber has size $m-1$ and the rest have size $m$.
\end{proof}

\paragraph{A criterion for the split property.}
These counts can also certify the split property. Indeed, if identifying the leaves
recovers an $m$-fold covering projection, omitting $u$ leaves exactly
one fiber of size $m-1$ and all others of size $m$. The following
lemma gives the converse when the deficient vertex has no loop.

\begin{lemma}\label{lem:split-fibers}
Let $K$ be an $m$-fold cover of $H$ and let $u\in V_A^K$.
Suppose that for every partial covering projection
$f\colon \splitat{K}{u}\to H$ there exists a loopless vertex
$z\in V_A$ such that
\[
 h_x=
 \begin{cases}
 m-1 & \text{if }x=z,\\
 m   & \text{otherwise}.
 \end{cases}
\]
Then $K$ has the split property at $u$.
\end{lemma}
\begin{proof}
Fix $f$ and $z$ as above. For every $d\in\starof Hz$, we have
$t(d)\ne z$ since $z$ is loopless. By the counting identity in
the proof of \cref{lem:fiber-variation},
\[
 p(d)-p(\bar d)=h_{t(d)}-h_z=m-(m-1)=1.
\]
Thus $p(d)\ge1$ for every dart at $z$. As $u$ and $z$ belong to the
same class, there are exactly $k$ such darts. Since
$\sum_{d\in D(H)}p(d)=k$, we have $p(d)=1$ on $\starof Hz$
and $p(d)=0$ elsewhere. This is precisely the split property.
\end{proof}

If no vertex of $V_A$ has a loop, the split property is therefore
equivalent to the fiber condition holding for every partial covering
projection, with $z$ possibly depending on the projection.

\input{split-loops}

\paragraph{Loops at the deficient vertex.}
For a loop at $z$, both darts have $m-1$ preimages at original
vertices, so the count forces neither dart to occur at a leaf.
Thus the fiber condition alone need not imply the split property,
even when $K$ is simple (\cref{fig:split-loops}). In \cref{lem:shifting}
we use a parity argument to force both darts of each such loop to
occur at split leaves.

\subsection{Regular bipartite graphs}\label{sec:regular-splits}

Like \cref{sec:k33}, this subsection serves as motivation.
We revisit the regular bipartite case of Kratochv\'il, Proskurowski,
and Telle~\cite{regular}. As in \cref{sec:k33}, vertex colors
distinguish the two parts, but each part may now contain several
degree refinement classes.

The next lemma is an immediate consequence of Bok et al.~\cite[Proposition~8]{bfjk}.
Indeed, forgetting colors and orientations preserves covers and partial
covering projections, and the underlying $k$-regular bipartite multigraph
is $k$-edge-colorable. We give an alternative proof to illustrate the
fiber-counting argument. A biregular counterexample then shows why
we construct special covers in \cref{sec:biregular-splits}.

\begin{lemma}\label{lem:regular-split}
Let $H$ be a connected $k$-regular bipartite colored multigraph
with parts distinguished by vertex colors.
Every cover $K$ of $H$ has the split property at every vertex.
\end{lemma}
\begin{proof}
Let $X,Y$ be the parts of $H$ and $X^K,Y^K$ the corresponding
parts of an $m$-fold cover $K$. Write $n=|X|=|Y|$.
Both parts of $K$ have size $mn$. By symmetry, split a vertex
$u\in X^K$. Fix a partial covering projection $f\colon \splitat{K}{u}\to H$.
We count the fibers of $f$ without the split leaves. Put
\[
 a_x=\bigl|f^{-1}(x)\cap X^K\bigr|,
 \qquad
 b_y=\bigl|f^{-1}(y)\cap Y^K\bigr|.
\]
Exactly one vertex is missing on the $X$-side, so
\[
 \sum_{x\in X}a_x=mn-1,\qquad \sum_{y\in Y}b_y=mn.
\]

\input{split-hall}

For any edge joining $x\in X$ and $y\in Y$, each original vertex
over $x$ is incident with exactly one preimage of this edge.
Their opposite endpoints are distinct vertices over $y$ by local
injectivity. Hence
\begin{equation}\label{eq:split-deficit}
 a_x\le b_y,\qquad \forall x\in X,\ \forall y\in N(x).
\end{equation}

For any subset $S$ of either part of $H$, counting edges gives
$k|S|\le k|N(S)|$ and hence Hall's inequality $|N(S)|\ge|S|$.
Equality forces all edges at $N(S)$ to lead back to $S$. Since $H$
is connected, the inequality is strict for every nonempty proper
subset of either part.

Order $X=\{x_1,\dots,x_n\}$ and $Y=\{y_1,\dots,y_n\}$ independently
by nondecreasing fiber size. Write $a_i=a_{x_i}$ and $b_i=b_{y_i}$.

\Needspace{6\baselineskip}
For $1\le i<n$, the set $S=\{y_1,\dots,y_i\}$ has at least $i+1$
neighbors by the strict Hall inequality. By~\eqref{eq:split-deficit},
each of these neighbors has fiber size at most $b_i$. Thus at least $i+1$ of the $a_j$ are at most $b_i$
(\cref{fig:split-hall}), so
\[
 a_{i+1}\le b_i,\qquad \forall\,1\le i<n.
\]

Summing gives
\[
 mn-1-a_1=\sum_{i=2}^n a_i\le\sum_{i=1}^{n-1}b_i=mn-b_n,
\]
so $b_n-a_1\le1$. The fiber sums imply $a_1\le m-1$ and $b_n\ge m$,
forcing $a_1=m-1$ and $b_n=m$. Since the $b_i$ have average $m$ and maximum $m$, they all equal $m$.
By~\eqref{eq:split-deficit}, each $a_i\le m$, so the remaining
$a_2,\dots,a_n$ also equal $m$. Since $f$ preserves classes, $x_1$ belongs to the
class of $u$. The split property follows from \cref{lem:split-fibers}.
\end{proof}

\input{biregular-example}

\paragraph{Why regularity matters.}
Suppose instead that the degrees on $X$ and $Y$ are $k$ and $\ell$,
respectively, with $k>\ell$. For a nonempty proper subset $S$ of $Y$,
the same count gives only $k|N(S)|>\ell|S|$. Thus the first $i$
vertices of $Y$ need not have $i+1$ neighbors.

\Cref{fig:biregular-example} shows that \cref{lem:regular-split}
fails even for the identity cover of a simple $(4,3)$-biregular graph.
Two flips between two copies of $H$ yield a two-fold cover $K$ in
which the split property still fails at a vertex $u$ over $x_1$
even though $\splitat{K}{u}$ is connected.

%% file: cherry.tex
\Needspace{10\baselineskip}
\subsection{Cherry gadgets}\label{sec:cherry}

For unequal degrees we need a way to control two incidences at a time.
We keep their common endpoint and cut the two edges in half. The
key observation will be that the two halves on one side must use
the same two target edges as the halves on the other side, possibly
in the opposite order.

\paragraph{The cherry split.}
Let $\rho$ be an edge type between distinct classes $A,B$ of a
connected colored multigraph $H$ such that
\[
 k=d_{AB}^{\rho}\ge3,\qquad \ell=d_{BA}^{\rho}\ge1.
\]
Let $S$ be a cover of $H$.
A \emph{cherry} consists of two edges $cu_1,cu_2$ of type $\rho$
with center $c\in V_A^S$ and distinct $u_1,u_2\in V_B^S$.
For $i=1,2$, replace $cu_i$ by two edges $cp_i$ and $s_i u_i$
of the same type, where $p_i$ is a new leaf of class $B$ and $s_i$
a new leaf of class $A$. We call the resulting graph $O$ the
\emph{cherry split} of $S$ at $cu_1,cu_2$ (\cref{fig:cherry}).

\input{cherry-split}

\paragraph{The cherry property.}
We say that $S$ has the \emph{cherry property} with respect to
$\rho$ and $A$ if, for every cherry split $O$ centered in $V_A^S$,
every partial covering projection $f\colon O\to H$ satisfies
\[
 \bigl\{f(cp_1),f(cp_2)\bigr\}=\bigl\{f(u_1s_1),f(u_2s_2)\bigr\}.
\]
The two edges at $c$ have distinct images by local injectivity.
The equality requires the same two individual edges on the other
side, in either order, even if they are parallel.

In particular, this equality forces $f(s_1)=f(s_2)=f(c)$, since
$f(c)$ is the $A$-endpoint of both target edges.

\paragraph{Fiber and edge excesses.}
Let $S$ be an $r$-fold cover of $H$ and fix a partial covering
projection $f\colon O\to H$ of a cherry split of $S$.
Define the \emph{fiber excess} by
\[
 \Delta_z=\bigl|f^{-1}(z)\cap V(S)\bigr|-r,\qquad \forall z\in V(H).
\]
Group the four pendant edges by the class of their original endpoint:
\[
 P_A=\bigl\{cp_1,cp_2\bigr\},\qquad
 P_B=\bigl\{u_1s_1,u_2s_2\bigr\}.
\]
For each $e\in E_\rho(H)$, let
\[
 \pi_A(e)=\bigl|f^{-1}(e)\cap P_A\bigr|,\qquad
 \pi_B(e)=\bigl|f^{-1}(e)\cap P_B\bigr|.
\]

\Needspace{16\baselineskip}
\begin{lemma}[Cherry excesses]\label{lem:cherry-excesses}
For every partial covering projection $f\colon O\to H$ the following hold:
\begin{enumerate}
\item The fiber excesses sum to zero on each class.
\item For every $e=xy\in E_\rho(H)$ with $x\in V_A$ and $y\in V_B$,
the \emph{edge excess} satisfies
\begin{equation}\label{eq:cherry-excess}
 \Delta_e\coloneqq\Delta_x-\Delta_y=\pi_A(e)-\pi_B(e).
\end{equation}
On edges of other types, the endpoint excesses agree.
\item Either all edge excesses vanish or the nonzero edge excesses
are, up to order,
\[
 (1,-1),\qquad (1,1,-2),\qquad (1,1,-1,-1).
\]
Every edge of positive excess is incident with $f(c)$.
\item The following conditions are equivalent:
\begin{enumerate}
\item $\bigl\{f(cp_1),f(cp_2)\bigr\}=\bigl\{f(u_1s_1),f(u_2s_2)\bigr\}$.
\item All edge excesses vanish.
\item All fiber excesses vanish.
\end{enumerate}
\end{enumerate}
\end{lemma}
\begin{proof}
Since $f$ preserves classes, each class $X$ receives exactly
$|V_X^S|=r|V_X|$ original vertices. Thus the fiber excesses sum
to zero on $X$. In particular,
\[
 \sum_{x\in V_A}\Delta_x=0,\qquad
 \sum_{y\in V_B}\Delta_y=0.
\]

For $e=xy\in E_\rho(H)$, count the preimages of $e$ with two original
endpoints. By local bijectivity at every original vertex, counting
from $x$ gives $r+\Delta_x-\pi_A(e)$ and counting from $y$ gives
$r+\Delta_y-\pi_B(e)$. Equating these counts gives
\eqref{eq:cherry-excess}. For every other edge, no preimage is
pendant, so the same count gives $\Delta_x=\Delta_y$.

Local injectivity at $c$ gives $\pi_A(e)\in\{0,1\}$, while
$\pi_B(e)\in\{0,1,2\}$ since $|P_B|=2$. Thus at most two edges
have positive excess, each with excess one and incident with $f(c)$.
Summing \eqref{eq:cherry-excess} over all edges of type $\rho$ gives
\[
 \sum_{e\in E_\rho(H)}\!\!\!\!\Delta_e
 =|P_A|-|P_B|=2-2=0.
\]
Thus the negative excesses must balance one or two units of positive
excess whenever some edge excess is nonzero. This gives the three
listed patterns.

Finally, the two edges in $P_A$ have distinct images, so the two
sets of images agree exactly when $\pi_A(e)=\pi_B(e)$ for every
$e\in E_\rho(H)$. By \eqref{eq:cherry-excess}, this is equivalent
to all edge excesses vanishing. In that case the fiber excesses
agree across every edge of $H$. Since $H$ is connected and the
excesses sum to zero, they all vanish. The converse follows from
the definition of edge excess.
\end{proof}

\paragraph{The case $\ell\ge2$.}
Since $A\ne B$, the graph $S_\rho$ is bipartite with parts
$V_A^S$ and $V_B^S$. Give
$K_{\ell,k}$ the same edge type, with its $\ell$ vertices of class
$A$ and $k$ vertices of class $B$.

\begin{lemma}[Cherry property for $\ell\ge2$]\label{lem:cherry}
Let $S$ be a cover of $H$ such that $S_\rho\covers K_{\ell,k}$.
Then $S$ has the cherry property with respect to $\rho$ and $A$.
\end{lemma}

\begin{proof}
Fix a cherry split $O$ centered at $c\in V_A^S$, a partial covering
projection $f\colon O\to H$ and an $r$-fold covering projection
$g\colon S\covers H$. By \cref{lem:cherry-excesses}, it suffices to
rule out the three nonzero patterns of edge excesses.

\paragraph{A small cut.}
Suppose some edge has nonzero excess.
We claim that there exist $\varepsilon\in\{-1,1\}$ and a nonempty
proper set $C\subset V(H)$ such that $\Delta_z=\varepsilon$ for all
$z\in C$ and the edge boundary $\partial C$ consists of one or two
$\rho$-edges sharing an endpoint in $V_A$.

Let $a=\min_z\Delta_z$ and $b=\max_z\Delta_z$. Since the excesses
are integral and sum to zero, $a\le-1$ and $b\ge1$. For each integer
$a\le t<b$, consider the cut separating $\Delta_z\le t$ from
$\Delta_z>t$. By \cref{lem:cherry-excesses}, only edges of type
$\rho$ can cross these cuts.

Each $e\in E_\rho(H)$ crosses exactly $|\Delta_e|$ cuts.
Thus $(1,-1)$ gives two crossings, while $(1,1,-2)$ and
$(1,1,-1,-1)$ each give four. In the latter two cases, both edges
of positive excess share the endpoint $x_0=f(c)$ and cross the
same cut, at $t=\Delta_{x_0}-1$.
Since $H$ is connected, every cut is nonempty, so $2\le b-a\le3$.
For $(1,1,-2)$, the edge of excess $-2$ crosses two consecutive
cuts. If there are only two cuts, it contributes to both, forcing
their sizes to be $3$ and $1$. Thus the possible cut sizes, up to
permutation, are as follows.
\[
 \begin{array}{c@{\qquad}c@{\qquad}c}
   \text{Nonzero edge excesses} & \text{Two cuts} & \text{Three cuts}\\
   \hline
   (1,-1)       & (1,1) & \text{impossible}\\
   (1,1,-2)     & (3,1) & (2,1,1)\\
   (1,1,-1,-1)  & (3,1)\text{ or }(2,2) & (2,1,1)
 \end{array}
\]
We choose $C$ as illustrated in \cref{fig:cherry-levels}.

\input{cherry-levels}

If there are two cuts, the extreme values are $-1$ and $1$. If
either cut has size one, take its extreme level as $C$. Otherwise
both cuts have size two, and we take the extreme level bounded by
the two edges of positive excess.

If there are three cuts, their sizes are
$2,1,1$ in some order, and the two edges of positive excess form the unique
cut of size two. The extremes are $-1,2$ or $-2,1$. Take the
extreme level of absolute value one as $C$. This proves the claim.

\paragraph{Intact stars.}
The fibers of a covering projection from $S_\rho$ to $K_{\ell,k}$
partition the two classes into
\[
 V_A^S=X_1\cup\cdots\cup X_\ell,\qquad
 V_B^S=Y_1\cup\cdots\cup Y_k.
\]
Each vertex has exactly one $\rho$-edge to each part on the opposite
side. In particular, $u_1$ and $u_2$ lie in distinct fibers.
Choose the indices so that $c\in X_1$, $u_1\in Y_1$ and $u_2\in Y_2$.

\input{cherry-stars}

The $\rho$-stars centered in $X_2$ are intact and
their neighborhoods partition $V_B^S$. Likewise, the intact
$\rho$-stars centered in $Y_3$ partition $V_A^S$ by their
neighborhoods (\cref{fig:cherry-stars}). Here we use $\ell\ge2$
and $k\ge3$, respectively.

For each $y\in V_B$, let
\[
 B_y^f=f^{-1}(y)\cap Y_3,\qquad B_y^g=g^{-1}(y)\cap Y_3.
\]
These two families partition $Y_3$ according to the images of its
vertices under $f$ and $g$, respectively.

Let $\alpha\in\rho$ be the dart type from $A$ to $B$.
Fix $x\in V_A$. Each original vertex $v$ with $f(v)=x$ has exactly
one $\rho$-neighbor $u\in Y_3$. If $f(uv)=e=xy$, then $u\in B_y^f$.
Conversely, for each edge $e=xy\in E_\rho(H)$ and each $u\in B_y^f$,
local bijectivity at $u$ gives exactly one incident edge $uv$ mapped
to $e$. Since the star at $u$ is intact, $v$ is an original vertex
with $f(v)=x$. Thus we count each such $v$ exactly once, with parallel
edges of $H$ contributing separately. Applying the same count to $g$
gives the second equality below.
\[
 r+\Delta_x=\sum_{y\in N_\alpha(x)}|B_y^f|,
 \qquad
 r=\sum_{y\in N_\alpha(x)}|B_y^g|.
\]
Set $b_y=|B_y^f|-|B_y^g|$. Subtracting the second equality from
the first gives the identity for $\Delta_x$ below. By symmetry,
using the intact stars centered in $X_2$ and putting
$a_x=|f^{-1}(x)\cap X_2|-|g^{-1}(x)\cap X_2|$, we obtain the
identity for $\Delta_y$.
\begin{equation}\label{eq:cherry-stars}
 \Delta_x=\sum_{y\in N_\alpha(x)}b_y,\qquad
 \Delta_y=\sum_{x\in N_{\bar\alpha}(y)}a_x.
\end{equation}

\paragraph{Canceling the internal edges.}
For each $x\in C\cap V_A$, the $k$ values $b_y$ on its
$\rho$-neighbors, counted with multiplicity, sum to
$\Delta_x=\varepsilon$ by \eqref{eq:cherry-stars}. Their average
is therefore $\varepsilon/k$, independent of $x$. Similarly, for
each $y\in C\cap V_B$, the $\ell$ values $a_x$ on its
$\rho$-neighbors have average $\varepsilon/\ell$.
We center the values by subtracting these averages:
\[
 b'_y=b_y-\frac{\varepsilon}{k},\qquad
 a'_x=a_x-\frac{\varepsilon}{\ell}.
\]
The centered values now sum to zero around each vertex of $C$.
For instance, for $x\in C\cap V_A$,
\[
 \sum_{y\in N_\alpha(x)} b'_y
 =\sum_{y\in N_\alpha(x)}b_y-k\frac{\varepsilon}{k}
 =\Delta_x-\varepsilon=0.
\]

Give each $\rho$-edge $e=xy$ weight $w(e)=a'_x b'_y$.
At a fixed vertex of $C$, one factor is constant over all incident
$\rho$-edges and the other sums to zero. Thus
\[
\begin{aligned}
 \sum_{e=xy}w(e)&=a'_x\sum_{y\in N_\alpha(x)}b'_y=0,
   &&\forall x\in C\cap V_A,\\
 \sum_{e=xy}w(e)&=b'_y\sum_{x\in N_{\bar\alpha}(y)}a'_x=0,
   &&\forall y\in C\cap V_B.
\end{aligned}
\]

\input{cherry-cut}

Summing the first identity over $C\cap V_A$ and the second over
$C\cap V_B$ gives two sums, each equal to zero. Subtracting gives
\[
 0=\sum_{x\in C\cap V_A}\sum_{e=xy}w(e)
   -\sum_{y\in C\cap V_B}\sum_{e=xy}w(e).
\]
Each internal edge contributes once to each sum and cancels.
All boundary edges share $x_*\in V_A$, so they occur only in the
first sum if $x_*\in C$ and only in the second otherwise
(\cref{fig:cherry-cut}). In either case their weights sum to zero.
\[
 0=\!\!\!\!\!\sum_{e=x_*y\in\partial C}\!\!\!\!\!a'_{x_*}b'_y
 =\left(a_{x_*}-\frac{\varepsilon}{\ell}\right)
  \left(\sum_{e=x_*y\in\partial C}\!\!\!\!\!b_y-\frac{|\partial C|\varepsilon}{k}\right).
\]
Neither factor can vanish. The unshifted terms are integers, and
both fractions are nonintegral since $|\varepsilon|=1<\ell$
and $1\le|\partial C|\le2<k$.
This contradiction rules out every nonzero pattern, proving the
cherry property.
\end{proof}

\input{cherry-one}

\paragraph{The cherry gadget.}
Let $S$ be a connected simple cover of $H$ with the cherry property,
locally flexible at $c\in V_A^S$. We call the split of a cherry
$cu_1,cu_2$ of type $\rho$ at $c$ a \emph{cherry gadget} $O$.
Its \emph{interior} consists of the original vertices of $S$,
including $c,u_1,u_2$ (\cref{fig:cherry-gadget}).

\input{cherry-gadget}

Every cherry gadget has the following three properties:
\begin{enumerate}
\item \emph{Rigidity.} Every partial covering projection $f\colon O\to H$
satisfies
\[
 f(s_1)=f(c)=f(s_2),\qquad
 \bigl\{f(cp_1),f(cp_2)\bigr\}=\bigl\{f(u_1s_1),f(u_2s_2)\bigr\}.
\]
\item \emph{Uniform fibers.} If $S$ is an $r$-fold cover, then every
such $f$ maps exactly $r$ interior vertices to each vertex of $H$.
\item \emph{Flexibility.} For every $x\in V_A$ and every two distinct
edges $e_1,e_2$ of type $\rho$ incident with $x$, there is a partial
covering projection $f\colon O\to H$ with
\[
 f(c)=x,\qquad f(cp_i)=f(u_is_i)=e_i,\qquad i=1,2.
\]
\end{enumerate}

Rigidity follows from the cherry property and uniform fibers from
\cref{lem:cherry-excesses}. To recover a covering projection
$g\colon S\to H$ from $f$, pair the pendant edges with equal images.
For each pair $cp_i,u_js_j$, delete the two leaves and restore $cu_j$
with their common image. This preserves the dart images at all
original vertices and determines $g$ uniquely.

This correspondence is two-to-one. For a fixed $g$, the images
$f(u_is_i)=g(cu_i)$ are forced, while $f(cp_1)$ and $f(cp_2)$
can be assigned the same two edges in either order. Both orders
give valid partial covering projections and determine the images
of all four leaves. The two projections are distinct even if
$g(cu_1)$ and $g(cu_2)$ are parallel.

For flexibility, extend $cu_i\mapsto e_i$ for $i=1,2$ to a
type-preserving bijection from $\starof Sc$ to $\starof Hx$.
Local flexibility realizes it by a covering projection $g\colon S\to H$.
Choose the order with $f(cp_i)=g(cu_i)$ for $i=1,2$.

Every cherry gadget is also connected.
If $O$ were disconnected, some $u_i$, say $u_1$, would lie in a
component disjoint from $c$. Choose three distinct edges $e_1,e_2,e_3$
of type $\rho$ at one vertex of $V_A$. By local flexibility we can
map $cu_1,cu_2$ to $e_1,e_2$ or to $e_3,e_2$. Combine the induced
partial covering projections on $O$, using the second on the component
of $u_1$ and the first elsewhere. Then $u_1s_1$ maps to $e_3$ while
$cp_1,cp_2$ map to $e_1,e_2$, contradicting the cherry property.

\Needspace{8\baselineskip}
\begin{lemma}[Cherry gadget]\label{lem:cherry-cover}
Suppose that an edge type $\rho$ joins distinct classes $A,B$ with
$k=d_{AB}^\rho\ge3$ and $\ell=d_{BA}^\rho\ge1$.
Then there exists a connected simple cherry gadget.
\end{lemma}
\begin{proof}
We construct a connected graph $R$ with the same profile as $H$
such that every common cover of $H$ and $R$ has the cherry property.

\paragraph{The case $\ell\ge2$.}
Take $k\ell$ disjoint copies of $H$ and remove all
edges of type $\rho$. Partition the vertices of class $A$ into groups
of size $\ell$ and those of class $B$ into groups of size $k$. There
are equally many groups on both sides since $k|V_A|=\ell|V_B|$.
Pair the groups bijectively and join each pair by a copy of
$K_{\ell,k}$ of type $\rho$.

This preserves every dart count at every vertex. Since the classes
are vertex colors and $H$ is connected, each connected component
of the resulting graph contains all classes and has the same
profile as $H$. Choose one such component $R$. For every common
cover $S$ of $H$ and $R$, the projection onto $R$ restricts to
$S_\rho\covers R_\rho$. Since $R_\rho$ is a disjoint union of copies
of $K_{\ell,k}$, we have $S_\rho\covers K_{\ell,k}$. Thus $S$ has
the cherry property by \cref{lem:cherry}.

\paragraph{The case $\ell=1$.}
Take the connected cover $R$ of $H$ given by \cref{lem:cherry-one}.

\paragraph{Local flexibility.}
In both cases, apply the Generalized Multicover Lemma~\ref{lem:multicover}
to $\{H,R\}$ to obtain a connected simple common cover $S$ locally
flexible at $c\in V_A^S$. Splitting any two $\rho$-edges at $c$
gives the desired cherry gadget.
\end{proof}

%% file: cherry-one.tex
\paragraph{The case $\ell=1$.}
Now $H_\rho$ is a disjoint union of stars. Let $F=H-E_\rho(H)$.

The cherry split can change the fiber sizes by only a small amount.
We will use the edges in $F$ to force every fiber size over $B$
to be a multiple of five. Since the four pendant edges can account
for a difference of at most four, all these sizes must be equal.

\input{cherry-core}

\begin{lemma}\label{lem:cherry-cycles}
Every vertex of $V_B$ belongs to the $2$-core of $F$. In particular,
every component of $F$ containing a vertex of $V_B$ contains a cycle.
\end{lemma}
\begin{proof}
Let $C$ be a component of $F$ containing a vertex of $V_B$.
The argument also allows vertices of degree two outside $V_B$,
as in \cref{fig:cherry-core}. Each vertex of $V_B$ loses only one edge and retains degree at least two. Vertices outside
$V_A\cup V_B$ lose no edges, so all leaves of $C$ belong to $V_A$.

If $C$ has no leaves, it is its own $2$-core. Otherwise,
let $n_X=|V_X\cap V(C)|$ for each class $X$. Deleting an entire
edge type preserves equitability, so the balance equations of
\cref{sec:refinement} give $n_B=kn_A$.

Now repeatedly delete all vertices of degree at most one from $C$.
By equitability, each round removes exactly one class, starting with
$A$. Indeed, the neighbors of leaves of the same class belong to a
single class, and only these neighbors can be removed next. Each deleted
vertex has at most one remaining neighbor, so the next round removes
at most as many vertices. Since $n_B>n_A$, no round can
remove class $B$, so every vertex of $V_B$ in $C$ belongs to its $2$-core.

In either case, the $2$-core of $C$ is nonempty and has minimum
degree at least two, so it contains a cycle.
\end{proof}

\Needspace{10\baselineskip}
\begin{lemma}[Cherry property for $\ell=1$]\label{lem:cherry-one}
There exists a connected cover $R$ of $H$ such that every cover $S$
of $R$ has the cherry property with respect to $\rho$ and $A$.
\end{lemma}
\begin{proof}
Let $C_1,\dots,C_s$ be the connected components of $F$ containing
a vertex of $V_B$. Put $n_i=|V(C_i)|$ and
$N=5\operatorname{lcm}\{n_1,\dots,n_s\}$.

Take $N$ copies of $H$ indexed by $j\in\mathbb Z_N$. In each $C_i$,
choose an edge $xy$ on a cycle by \cref{lem:cherry-cycles}.
Replace all copies $x_jy_j$ by $x_jy_{j+1}$, preserving the dart labels.
If $xy$ is a loop, choose one of its darts as the first dart and
join $x_j$ to $x_{j+1}$ in the same way.
The resulting graph $R$ covers $H$. Since $C_i-xy$ is connected, the
shift joins all $N$ copies of $C_i$ into a single component $C'_i$ of $R-E_\rho(R)$
of order $Nn_i$ (\cref{fig:cherry-shift}). In particular, $R$ is
connected, since the component containing these copies contains the
entire fiber of $x$ and every component of $R$ covers $H$.

\input{cherry-shift}

\paragraph{Divisibility of the fibers.}
Let $S$ be any cover of $R$. Consider a cherry split $O$ of $S$
centered in class $A$ and any partial covering projection $f\colon O\to H$.
Let $r$ be the fold of $S$ over $H$.

Let $Q$ be a component of $S-E_\rho(S)$ containing a vertex of $V_B^S$
and put $q=|V(Q)|$.
Since the split leaves all edges outside $\rho$ intact, restricting
the projections $S\covers R\covers H$ and the partial covering
projection $f$ gives, respectively,
\[
 Q\covers C'_i\covers C_i,\qquad Q\covers C_j.
\]
The indices $i$ and $j$ may differ. Since $|V(C'_i)|=Nn_i$
and $|V(C_j)|=n_j$, the choice of $N$ ensures that the fold
$q/n_j$ of $f|_Q$ is divisible by five:
\[
 5n_j\mid N\mid Nn_i\mid q.
\]
For each $y\in V_B\cap V(C_j)$, summing these folds over all components
$Q$ mapped onto $C_j$ gives $5\mid(r+\Delta_y)$. Since $S$
covers $R$ and $R$ is an $N$-fold cover of $H$, we have $N\mid r$.
Hence $5\mid\Delta_y$ for every $y\in V_B$.

\paragraph{The cherry property.}
By \cref{lem:cherry-excesses}, only edges of type $\rho$ can
have endpoints with different excesses. In each of the three
nonzero patterns the absolute values sum to at most four. Thus
for any simple path $P$ in $H$ joining $y,y'\in V_B$,
\[
 |\Delta_y-\Delta_{y'}|
 \le\!\!\!\!\!\sum_{e\in E(P)\cap E_\rho(H)}\!\!\!\!\!\!\!\!\!\!|\Delta_e|\le 4.
\]
Since the excesses on $V_B$ are multiples of five, they are equal.
Their sum is zero, so they all vanish.

For each $x\in V_A$, at least one of its $k\ge3$ edges $e=xy$ of
type $\rho$ has $\pi_A(e)=0$. By \eqref{eq:cherry-excess},
$\Delta_x=\Delta_e=-\pi_B(e)\le0$.
Since the excesses on $V_A$ sum to zero, they too vanish.
Thus all edge excesses vanish, and \cref{lem:cherry-excesses}
gives the cherry property.
\end{proof}

%% file: cherry-gadget.tex
\newcommand{\drawCherryGadget}[1]{%
 \def\wired{#1}%
 \draw[opPinkTitle,fill=opPinkBG!55,thick] (0,0) ellipse (1.67 and 1.49);
 \node[chpoint=opRed] (c) at (0,.81) {$c$};
 \foreach \j/\sign/\upper/\lower in
    {1/-1/a_i^{y_h}/a_i^x,2/1/b_{i+h}^{y_{h+1}}/b_{i+h}^x}{
    \node[chpoint=opGreen] (u) at (.83*\sign,-.67) {$u_\j$};
    \ifnum\wired=0
      \node[chpoint=opGreen] (p) at (.83*\sign,2.38) {$p_\j$};
      \node[chpoint=opRed] (s) at (.83*\sign,-2.38) {$s_\j$};
    \else
      \node[chpoint=opGreen,minimum size=11.5mm] (p) at (.83*\sign,2.38) {$\upper$};
      \node[chpoint=opRed,minimum size=10mm] (s) at (.83*\sign,-2.38) {$\lower$};
    \fi
    \draw[chline] (p)--(c) (u)--(s);
 }
 \ifnum\wired=0
   \node[opPinkTitle,font=\normalsize] at (0,0) {$O$};
 \else
   \node[opPinkTitle,font=\normalsize] at (0,0) {$O_{i,h}^x$};
 \fi
}
\begin{figure}[!b]
\centering
\begin{tikzpicture}[font=\small]
\drawCherryGadget{0}
\end{tikzpicture}
\caption{The cherry gadget $O$ obtained by splitting $cu_1,cu_2$
in \cref{fig:cherry}. The shaded region represents the interior.
Only the four pendant edges are drawn. The leaves $s_1,s_2$ must
have the same image as $c$. The edges at $p_1,p_2$ can be mapped
to any two distinct $\rho$-edges at that image.}
\label{fig:cherry-gadget}
\end{figure}
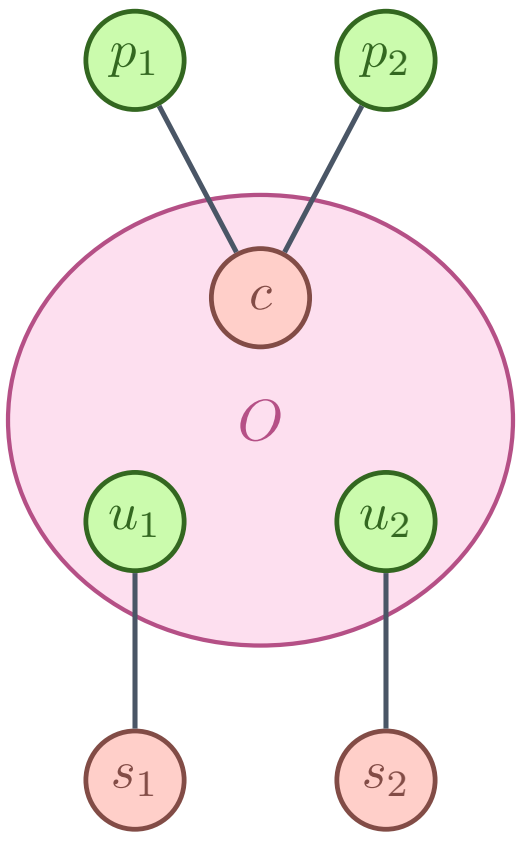

%% file: amplifier.tex
\subsection{The amplifier construction}\label{sec:biregular-splits}

Let $A$ and $B$ be distinct adjacent classes of $H$. Our goal
is to construct a $B$-split gadget by amplifying the fiber sizes
over $A$. We give the general construction first. We then build
amplifiers from cherries in \cref{sec:cherry-amplifiers} and from
split gadgets in \cref{sec:opposite-split}.

\paragraph{The amplifier idea.}
By \cref{lem:regular-split}, every cover of a regular bipartite target
has the split property. In general, splitting a vertex of class $B$
may allow the fibers over $A$ to have different sizes
(\cref{fig:biregular-example}). By \cref{lem:fiber-variation}, however,
any two fiber sizes differ by at most $\delta_B$.

By the uniform fiber property, the interior of a cherry gadget contributes
the same number of vertices to every fiber under any partial covering
projection. Suppose that, apart from such a common contribution,
we could force the remaining vertices of class $A$ to map in groups
of $t$ to individual fibers. Then the $A$-fiber sizes would be
congruent modulo $t$. For $t>\delta_B$, \cref{cor:missing-vertex}
would give the desired fiber sizes over both $A$ and $B$.

\paragraph{Vertex gadgets.}
Fix a positive integer $t$. The \emph{vertex gadget} $W_z$ consists
of $t$ independent copies of $z$, all of the same class as $z$.
Replacing each vertex $z$ of a reference cover $R$ by $W_z$ and
joining copies of equal index along each edge gives $t$ disjoint
copies of $R$. For vertices of class $A$, we instead use vertex
amplifiers. Each contributes to the fiber sizes as if all $t$ copies
had the same image, apart from a common contribution to every fiber.
The amplifier need not contain the $t$ copies explicitly.

\paragraph{Vertex amplifiers.}
Fix $x\in V_A$. A \emph{vertex amplifier of factor $t$ for class $A$},
or \emph{$A$-amplifier} for short, is a simple graph $A_x$ with
$t$ pendant edges
for each dart $d\in\starof Hx$. We call these edges the
\emph{attachments for $d$}. Each is a copy of the edge of $d$,
with the same endpoint classes and dart labels. The copy of $d$
is incident with an interior vertex of class $A$, and the copy of
$\bar d$ is incident with a new leaf. For fixed $d$ the $t$ interior
endpoints must be distinct. All vertices other than the attachment
leaves are \emph{interior vertices} and have the full star of dart
types prescribed by their class.

We require $A_x$ to satisfy two properties:
\begin{enumerate}
\item \emph{Flexibility.} For every $a\in V_A$ and every type-preserving
bijection $\sigma\colon\starof Hx\to\starof Ha$, there is a partial
covering projection $A_x\to H$ mapping all $t$ copies of $d$ to
$\sigma(d)$ for every $d\in\starof Hx$.
\item \emph{Amplification.} Under every partial covering projection
$A_x\to H$, the interior vertices contribute equally to all fibers
except for one fiber over some $\omega_x\in V_A$, which receives
$t$ additional vertices.
\end{enumerate}
The common contribution is fixed by the number of interior vertices.
The choice of $x$ is immaterial. Any two vertices in $V_A$ have
the same number of darts of each type, so a type-preserving bijection
between their stars simply reindexes the attachments.
The amplifier need not be connected.

\Needspace{12\baselineskip}
\begin{lemma}[Amplifier]\label{lem:amplifier}
If there is an $A$-amplifier of factor $t>\delta_B$, then there is a simple
cover $K$ of $H$ with a vertex $u\in V_B^K$ such that
\begin{enumerate}
\item for every $b\in V_B$, every type-preserving bijection
$\starof Ku\to\starof Hb$ extends to a covering projection $K\to H$
mapping $u$ to $b$, and
\item in every partial covering projection $\splitat{K}{u}\to H$,
the $A$-fiber sizes are congruent modulo $t$.
\end{enumerate}
\end{lemma}
\begin{proof}
By the Generalized Multicover Lemma~\ref{lem:multicover}, take a
connected simple $n$-fold cover $R$ of $H$ locally flexible at
$v_0\in V_B^R$. Let $x_0\in V_A$ index the given amplifier.
For each $x\in V_A^R$, take a copy $A_x$ and fix a type-preserving
bijection $\beta_x\colon\starof Rx\to\starof H{x_0}$.
We call the attachments for $\beta_x(d)$ in this copy the
attachments for $d$.
For each $z\in V(R)\setminus V_A^R$, use the vertex gadget $W_z$.
We call its vertices \emph{ordinary vertices}. Choose $u\in W_{v_0}$.

\paragraph{Assembling the cover.}
Index the ordinary copies of each vertex and the attachments for
each dart by the same set of $t$ indices. For each edge $xz$ of $R$,
name the endpoints so that $x$ belongs to $A$ if either endpoint
does. Let $d$ be the dart at $x$ (\cref{fig:amplifier-assembly}).
\begin{itemize}
\item If neither endpoint belongs to $A$, join copies of equal
index, preserving both dart labels.
\item If only $x$ belongs to $A$, identify each leaf of an attachment
for $d$ with the corresponding ordinary copy of $z$.
\item If both endpoints belong to $A$, glue the attachments for $d$
and $\bar d$ of equal index. Delete their leaves and pair the two
interior darts to form one edge.
\end{itemize}
The resulting graph $K$ is simple. Indeed, $R$ is simple and the
attachments for each dart have distinct interior endpoints.

\input{amplifier-assembly}

\paragraph{Local flexibility.}
Every covering projection $g\colon R\to H$ induces a covering
projection $g'\colon K\to H$. Map each ordinary copy of $z$ to
$g(z)$ and each copied edge as its reference edge. In every $A_x$
apply flexibility with $\sigma=g|_x\circ\beta_x^{-1}$, so each
attachment for $d$ realizes $g(d)$ at its interior endpoint.
The two darts paired in a
gluing map to $g(d)$ and $g(\bar d)$, which are paired in $H$.
Every interior star remains bijective, and the star at each ordinary
copy of $z$ maps according to $g|_z$. In particular, we can prescribe
any type-preserving star bijection at $u$ by prescribing it at $v_0$.

\paragraph{Amplification.}
Fix a partial covering projection $f\colon\splitat{K}{u}\to H$.
Each $A_x$ inherits a partial covering projection to $H$.
Indeed, undo the identifications at its leaves and cut each glued
edge back into two pendant edges. On each pendant edge keep the
images of both darts of the assembled edge, giving the restored
leaf the image of the opposite endpoint. This also works when that
endpoint is a split leaf. No interior star changes.

Each amplifier interior therefore contributes a fixed number to
every fiber and $t$ extra vertices to one $A$-fiber. Since every
vertex of class $A$ lies in an amplifier interior, the $A$-fiber
sizes are congruent modulo $t$.
\end{proof}

\input{outside-components}

%% file: outside-components.tex
\paragraph{Components of $H-V_B$.}
The congruence in \cref{lem:amplifier} lets us apply
\cref{cor:missing-vertex}. Under the assumptions of that corollary,
all fibers over $A$ and $B$ have size
$m$ except for one fiber over $y_*\in V_B$ of size $m-1$.
We first show how to force all remaining fibers to have size $m$.
If $y_*$ has a loop, we must also control the images of the split
leaves (\cref{fig:split-loops}).

Neither dart of an edge $xy$ in $H-V_B$
can receive a split leaf, so $h_x=h_y$ by \cref{lem:fiber-variation}.
Thus each component $C$ of $H-V_B$ has a common fiber size $h_C$.
If $C\cap V_A\ne\emptyset$, then $h_C=m$.
Otherwise, we call $C$ an \emph{$A$-free component}, and $h_C$
may differ from $m$ (\cref{fig:outside-example}).

\input{outside-example}

Every boundary edge of an $A$-free component $C$ leads to $V_B$.
For an edge from $y\in V_B$ to $C$ with dart $d$ at $y$, the count
in the proof of \cref{lem:fiber-variation} gives $h_C=h_y+p(d)$.
Consequently $h_C\ge m$ unless \emph{all} boundary edges of $C$
lead to $y_*$. In this case we only know that $h_C\ge m-1$.

\paragraph{Shifting one edge per component.}
To rule out this last possibility, we shift edges between copies
of $K$ without changing any amplifier. We also shift edges within
class $B$ to handle loops at $y_*$.

\begin{lemma}[Shifting]\label{lem:shifting}
Let $K$ and $u$ be as constructed in the proof of \cref{lem:amplifier}.
There is a finite cover $K'$ of $K$ with the split property at a
lift $u_0$ of $u$ with respect to $H$. Splitting $u_0$ in its
connected component yields a $B$-split gadget for $H$.
\end{lemma}
\begin{proof}
Choose an even integer $N\ge2$ divisible by $|\partial C|$ for every
$A$-free tree component $C$ of $H-V_B$.
Take $N$ copies of $K$, called sheets,
indexed by $j\in\mathbb Z_N$. For each $z\in V(K)$, denote its copies
by $z_0,\dots,z_{N-1}$, with $z_j$ in sheet $j$.

Each $A$-free component of $R-V_B^R$
occurs in $K$ in $t$ ordinary copies with their boundary edges,
since none of these edges meets $V_A^R$. In each such copy $D$, choose an edge
$xy$ as follows:
\begin{itemize}
\item If $D$ is a tree, choose a boundary edge with $x\in V(D)$
and $y\in V_B^K$.
\item Otherwise, choose an edge $xy$ of $D$ outside a spanning tree.
\end{itemize}
Replace the edges $x_jy_j$ by $x_jy_{j+1}$, preserving the dart
labels at both ends (\cref{fig:component-shift}).

Apply the same shift to every edge $xy$ of $K$ joining two ordinary
vertices of class $B$, choosing the order of its endpoints arbitrarily.
Since $N$ is even, every lift of such an edge joins an even sheet
to an odd sheet.

Each edge still lifts to a matching, so the
resulting graph $K'$ is an $N$-fold cover of $K$, possibly disconnected.
Composing with the projection $K'\to K$ preserves the freedom
to prescribe the star bijection at $u_0$.

\input{component-shift}

\paragraph{Counting fibers.}
Fix a partial covering projection $f\colon\splitat{K'}{u_0}\to H$.
All shifted edges join ordinary vertices, so the amplification
argument of \cref{lem:amplifier} applies to every gadget in every
sheet. Hence the $A$-fiber sizes are still congruent modulo $t$.

Ignore the common
contributions in both the counts $h_z$ and the fold $m$ before
splitting. This preserves all fiber differences. Outside $A$ we now
count only ordinary vertices. Since each sheet contains $t$ copies
of every vertex of $V_B^R$ and $|V_B^R|=n|V_B|$, we have $m=tnN$.
Since $t>\delta_B$, \cref{cor:missing-vertex} gives $h_z=m$ for all
$z\in V_A\cup V_B$ except for $h_{y_*}=m-1$.

\input{boundary-count}

\paragraph{Counting boundary edges.}
By the boundary inequality above, it suffices to exclude $h_C=m-1$
for an $A$-free component $C$ whose $r=|\partial C|$ boundary edges
all lead to $y_*$.
Since $C$ is $A$-free and every attachment enters class $A$, no
lift of an edge of $C$ or $\partial C$ at an ordinary vertex enters
an amplifier. Thus the ordinary components of $f^{-1}(C)$ are
components over the copies $D$ considered above. Each covers $C$
by local bijectivity. Their folds sum to $h_C$, so together they
have $rh_C$ boundary edges.

Each ordinary vertex over $y_*$ contributes one edge over each edge
of $\partial C$. The remaining boundary edges end at split leaves
of sheet index zero (\cref{fig:boundary-count}).

\emph{If $C$ is a tree}, every connected cover of $C$ has fold one,
so there are exactly $h_C$ ordinary copies of $C$.
A copy in sheet $j$ has $r-1$ boundary edges ending in sheet $j$
and one in sheet $j+1$. Since $r\mid N$, the sum of the sheet
indices at their $B$-ends is
\[
 (r-1)j+\bigl((j+1)\bmod N\bigr)\equiv 1\pmod r.
\]
Summing over these copies gives $h_C$ modulo $r$.
Counting at the $B$-ends gives zero modulo $r$, since every ordinary vertex over
$y_*$ contributes its index $r$ times. Thus $r\mid h_C$.
The minimum degree of $H$ gives
$2|V(C)|\le 2(|V(C)|-1)+r$, so $r\ge2$. As $r\mid m$,
we have $h_C\ne m-1$.

\emph{If $C$ contains a cycle}, each component covering it also
contains a cycle. The shifted edge connects all $N$ sheets of the
corresponding $D$, since its spanning tree stays intact in each sheet.
Each boundary edge of $D$ occurs once per sheet, so exactly
$rh_C/N$ boundary edges end in sheet one. Since no split leaf lies
there, this number is divisible by $r$. Thus $N\mid h_C$, again
excluding $m-1$.

Now $h_z\ge m$ for all $z\notin V_B$, and their unchanged total forces
equality. As in the proof of \cref{lem:split-fibers}, every dart $d$
at $y_*$ belonging to a non-loop edge satisfies
$p(d)-p(\bar d)=1$. Thus $p(d)\ge1$.

\paragraph{Loops at the deficient vertex.}
Let $e$ be a loop at $y_*$ with darts $d,\bar d$. Consider the lifts
of $e$ incident with ordinary vertices. None enters an amplifier,
since every attachment has an endpoint of class $A$. By local
bijectivity, these lifts form cycles and paths ending at split
leaves (\cref{fig:loop-parity}). Every lift joins an even sheet to
an odd sheet, so every cycle has even length. Since $m=tnN$ is even,
the $m-1$ ordinary vertices over $y_*$ cannot all lie on cycles.
Each path uses $d$ at one split leaf and $\bar d$ at the other,
so $p(d)=p(\bar d)\ge1$.

\input{loop-parity}

Every dart at $y_*$ therefore occurs at least once at a split leaf.
There are exactly $\delta_B$ leaves and $\delta_B$ darts at $y_*$,
so each occurs exactly once. This proves the split property at $u_0$.
The component containing $u_0$ inherits local flexibility by restriction
and the split property since any partial covering projection of its split
extends over the other components by genuine covers.
\end{proof}

%% file: biregular-splits.tex
\subsection{Amplifiers from cherries}\label{sec:cherry-amplifiers}

We use the two $s$-leaves of each cherry to force two copies
of a vertex to have the same image. Its two $p$-leaves then serve
as attachment leaves of the amplifier.

\begin{lemma}\label{lem:full-B-split}
Suppose an edge type $\rho$ between $A$ and $B$ satisfies
\[
 k=d_{AB}^{\rho}\ge3,\qquad \ell=d_{BA}^{\rho}\ge1.
\]
For every integer $t\ge2$ there is an $A$-amplifier of factor $2t$.
Consequently, some connected simple cover of $H$ yields a $B$-split
gadget.
\end{lemma}
\begin{proof}
Take a cherry gadget $O$ from the Cherry Gadget Lemma~\ref{lem:cherry-cover}.
Fix $x\in V_A$ and start with the vertex gadget $W_x$ of $2t$ copies of $x$,
\[
 W_x=\bigl\{a_i^x,b_i^x:i\in\mathbb Z_t\bigr\}.
\]
We construct $A_x$ by attaching $kt$ cherry gadgets to $W_x$. For each
$i\in\mathbb Z_t$ and $h\in\mathbb Z_k$, take a fresh copy $O_{i,h}^x$
of $O$ and identify its two $s$-leaves with vertices of $W_x$ as follows:
\[
 s_1=a_i^x,\qquad s_2=b_{i+h}^x,
\]
where the addition is modulo $t$. The two $p$-leaves of each copy
give $2kt$ attachment leaves in total (\cref{fig:cherry-wiring}).
For each dart at $x$ of any other edge type, add one corresponding
pendant edge at each vertex of $W_x$.

\input{cherry-wiring}

Each $O_{i,h}^x$ connects $a_i^x$ to $b_{i+h}^x$. By the cherry
property, these two vertices have the same image
under every partial covering projection $A_x\to H$. The shifts
$h=0,1$ alone link the vertices of $W_x$ in a cycle
\[
 b_0^x,\ a_0^x,\ b_1^x,\ a_1^x,\ \dots,\ b_{t-1}^x,\ a_{t-1}^x,\ b_0^x.
\]
Thus $A_x$ is connected, and every partial covering projection
$A_x\to H$ maps all vertices of $W_x$ to a single vertex $\omega_x\in V_A$.

\paragraph{Indexing the attachments.}
Index the darts at $x$ of edges of type $\rho$ as
$(d_j)_{j\in\mathbb Z_k}$. Parallel edges give distinct darts.
Each copy of $x$ must use each $d_j$ once. Within a cherry the two
copies must use distinct darts, since the two pendant edges at $c$
must receive distinct images.

We therefore list these darts twice, shifting the second row
cyclically by one position. Each row uses every dart once,
and the two entries in each column differ.
\[
\begin{array}{c|cccc}
 h & 0 & 1 & \cdots & k-1 \\ \hline
 a & d_0 & d_1 & \cdots & d_{k-1} \\
 b & d_1 & d_2 & \cdots & d_0
\end{array}
\]
The shift $i\mapsto i+h$ connects the copies of $x$ in $A_x$,
while $h\mapsto h+1$ selects a different dart for the second
edge. In $O_{i,h}^x$, assign $cp_1$ to $d_h$ and $cp_2$ to $d_{h+1}$.
Write $a_i^d,b_i^d$ for the attachment leaves for dart $d$.
Within each cherry, the two leaves in each pair share a copy index:
\[
 \begin{aligned}
 s_1&=a_i^x,     &\qquad p_1&=a_i^{d_h},\\
 s_2&=b_{i+h}^x, &\qquad p_2&=b_{i+h}^{d_{h+1}}.
 \end{aligned}
\]
For each $d_j$ the first row uses $h=j$ and the second uses $h=j-1$.
We obtain exactly $2t$ attachments, one for each index $a_i,b_i$,
since the shift $i\mapsto i+h$ permutes $\mathbb Z_t$.
Their interior endpoints are distinct, since a cherry uses $d_j$
at most once. At each vertex of $W_x$ the cherry edges supply
exactly $k$ incidences of type $\rho$, completing its star.
The gadget is simple since the copies of $O$ have disjoint interiors.

\paragraph{Flexibility.}
Given a type-preserving bijection $\sigma\colon\starof Hx\to\starof Ha$
for $a\in V_A$, map every vertex of $W_x$ to $a$.
In $O_{i,h}^x$, use flexibility to prescribe the distinct
edges containing $\sigma(d_h)$ and $\sigma(d_{h+1})$ in this order.
The darts at $s_1,s_2$ and the corresponding darts at $c$ have
the prescribed images since they are at the $A$-ends of these edges.
Map the remaining pendant edges according to $\sigma$.
Each vertex of $W_x$ now uses every dart at $a$ exactly once, so
these maps together give a partial covering projection.

\paragraph{Amplification.}
Under every partial covering projection, the cherry interiors
contribute equally to every fiber by the uniform fiber property.
All $2t$ vertices of $W_x$ map to $\omega_x$, giving the required
surplus. Choosing $2t>\delta_B$ and applying
\cref{lem:amplifier,lem:shifting} gives the $B$-split gadget.
\end{proof}

%% file: opposite-split.tex
\subsection{Split gadget propagation}\label{sec:opposite-split}

A $B$-split gadget forces all its leaves to have the same image.
We use this property to build a $B$-amplifier and then apply
\cref{lem:amplifier,lem:shifting} with the classes exchanged.
This works for every adjacent class $A$, even if each vertex of $B$
has only one incidence toward $A$.

\begin{lemma}[Split gadget propagation]\label{lem:opposite-split}
Suppose splitting a vertex of a
simple cover of $H$ yields a $B$-split gadget. Then for every class
$A\ne B$ adjacent to $B$, there is a connected simple cover of $H$
whose split at a vertex of class $A$ is an $A$-split gadget.
\end{lemma}
\begin{proof}
Put $d=\delta_B\ge3$ and choose an integer $t>\delta_A$.
Fix $y\in V_B$ and number
its darts $0,\dots,d-1$, including all types. We build $A_y$
from $dt$ vertices of class $B$, called \emph{junctions}, and
$(d-1)t$ copies of the $B$-split gadget. Each junction will use
$d-1$ incidences to synchronize its image with the other junctions.
The remaining incidence supplies one attachment.

\paragraph{One free incidence per junction.}
Start with the \emph{incidence graph} $K_{d-1,d}$ between $d-1$
gadget vertices and $d$ junctions. Number both parts from zero and
label the edge between gadget vertex $i$ and junction $j$ by $i+j\bmod d$.
Each gadget vertex sees every label once. Junction $j$
misses precisely label $j-1\bmod d$ (\cref{fig:split-junctions}).

\input{split-junctions}

Take $t$ copies of this graph and choose an arbitrary edge.
Reroute its copies cyclically between consecutive sheets, retaining
their labels. Since $d\ge3$, deleting the chosen edge leaves each
sheet connected, so the resulting incidence graph is connected.
Exactly $t$ junctions miss each label.

Replace each gadget vertex by a fresh copy of the $B$-split gadget.
Label its leaves by the darts at $y$ using a type-preserving bijection.
Identify each leaf with the junction indicated by the edge of its
label in the incidence graph. Finally, add a pendant edge at each
junction for its missing dart. This completes every interior star
and gives $t$ attachments for each dart with distinct interior
endpoints. The graph is simple because each split gadget comes
from a simple cover and its leaves go to distinct junctions.

\paragraph{Flexibility.}
Fix $b\in V_B$ and a type-preserving bijection
$\sigma\colon\starof Hy\to\starof Hb$. Map all junctions to $b$.
In each split gadget, local flexibility lets us send the dart at
each leaf labeled $i$ to the image under $\sigma$ of dart $i$.
At each junction, map the dart of the new pendant edge to the one
remaining dart at $b$. This realizes $\sigma$ on every group of
attachments.

\paragraph{Amplification.}
In any partial covering projection of $A_y$ to $H$, each split
gadget forces its incident junctions to have the same image.
Connectivity of the incidence graph gives one common image
$\theta\in V_B$ for all junctions. Identifying the leaves of a
single split gadget restores a cover, so its interior contributes
equally to all fibers except for one missing vertex over $\theta$.
The $dt$ junctions compensate for these missing vertices and leave
a surplus of
\[
 dt-(d-1)t=t
\]
over $\theta$. Thus $A_y$ is a $B$-amplifier of factor $t$.
By \cref{lem:amplifier,lem:shifting}, we obtain the desired $A$-split gadget.
\end{proof}

\begin{corollary}\label{cor:all-class-splits}
If one degree refinement class has a split gadget obtained from a simple cover of $H$, then every class has such a gadget.
\end{corollary}
\begin{proof}
Since $H$ is connected, any two classes are joined by a sequence
of adjacent classes. Starting from the given class, apply
\cref{lem:opposite-split} along this sequence. At each step the
current class has degree at least three, and the resulting gadget
again comes from a simple cover.
\end{proof}

\paragraph{Connectivity after splitting.}
In a split gadget obtained from a connected cover, every component
contains a split leaf. If the root class has two possible images,
the split must be connected. Otherwise we could use local flexibility
to choose two different root images and combine the induced partial
covering projections on different components, contradicting the
common image of the leaves.

Even for a singleton root class, all leaves of any one dart type
belong to one component. If two such leaves were in different
components, prescribe two root bijections differing only by a swap
of their dart images. Use the second projection only on the component
of the first leaf. The two leaves now repeat a dart image, contradicting
the split property.

\begin{corollary}\label{cor:full-splits}
Let $\rho$ join distinct classes $A,B$ with $k=d_{AB}^\rho\ge3$.
There are simple split gadgets for both classes.
If $\ell=d_{BA}^\rho\le2$, the $B$-split is connected and all $\rho$-leaves of the
$A$-split lie in one component.
\end{corollary}
\begin{proof}
Apply \cref{lem:full-B-split,lem:opposite-split}. When $\ell\le2$,
we have $\ell|V_B|=k|V_A|$, so $|V_B|\ge2$. The connectivity assertions
follow from the preceding observations.
\end{proof}

%% file: all-splits.tex
\subsection{Connected split gadgets for dart multiplicity at least three}\label{sec:all-splits}

Our goal is to construct a connected split gadget for every class
whenever some dart type has multiplicity at least three. By
\cref{cor:all-class-splits}, we can propagate split gadgets from
a single class. If the dart type joins distinct classes, the amplifier
construction of \cref{sec:cherry-amplifiers} gives us the first gadget.
It remains to handle dart types within one class and to ensure that
the gadgets stay connected after splitting.

We construct a single connected split gadget that works simultaneously
for several targets with the same profile. This will allow us to
separate the ends of an edge type within one class by taking the
bipartite double cover, even when the double cover is disconnected.

\begin{lemma}[Simultaneous split gadgets]\label{lem:simultaneous-splits}
Let $\mathcal H=\{H_1,\dots,H_s\}$ be a finite nonempty family of connected graphs
with the same profile. Suppose that an edge type $\rho$ joins
distinct classes $A,B$ with $k=d_{AB}^\rho\ge3$ and $\ell=d_{BA}^\rho\ge1$.
There is a connected simple common cover $K$ with a vertex
$u\in V_B^K$ such that $\splitat{K}{u}$ is a connected $B$-split gadget
for every $H\in\mathcal H$.
\end{lemma}
\begin{proof}
Even if the common cover $K$ is connected, splitting its root $u$
may disconnect it. By \cref{sec:opposite-split}, it suffices that
the root have two possible images in just one target. To guarantee
this for every class, we add one auxiliary target $H^*$ to the family.

Choose an edge $xy$ on a cycle of $H_1$, which exists since $H_1$
has minimum degree at least three. Take two disjoint copies of $H_1$
and flip the two copies of $xy$, replacing $x_0y_0$ and $x_1y_1$
by $x_0y_1$ and $x_1y_0$. Thus $H^*$ is a connected two-fold
cover of $H_1$ with the same profile.

Put $\mathcal H^*=\mathcal H\cup\{H^*\}$. We construct a simultaneous
split gadget for this enlarged family, postponing the verification
of connectivity until the end of the proof.

For each $H\in\mathcal H^*$, take the auxiliary graph $R_H$ from
the proof of the Cherry Gadget Lemma~\ref{lem:cherry-cover}.
In both cases, $\ell\ge2$ and $\ell=1$, the graph $R_H$ is connected,
has the common profile, and ensures that every common cover of $H$
and $R_H$ has the cherry property with respect to $H$.
Apply the Generalized Multicover Lemma~\ref{lem:multicover} to
\[
  \mathcal H^*\cup\{R_H:H\in\mathcal H^*\}
\]
with the root in class $A$. Splitting the same two $\rho$-edges
at the root gives a cherry gadget for every $H\in\mathcal H^*$.

Choose $t\ge2$ with $2t>\delta_B$. The wiring in
\cref{lem:full-B-split} uses only the dart types and their
multiplicities. Indeed, we can number the darts at a vertex of
class $A$ in each target so that corresponding darts have the same
type. Thus the same gadget is an $A$-amplifier of factor $2t$ for
every target.

To turn this common amplifier into a split gadget, choose the
reference cover in the Amplifier Lemma~\ref{lem:amplifier} by
applying the Generalized Multicover Lemma to $\mathcal H^*$ with the
root in class $B$. The common numbering lets us attach the amplifiers
in the same way for all targets. In the Shifting Lemma~\ref{lem:shifting},
choose one even $N$ divisible by $|\partial C|$ for every $A$-free
tree component $C$ of $H-V_B$ over all $H\in\mathcal H^*$.
The edges to shift are chosen in the common construction.
The counting argument applies to each target separately, with
its own fold and common fiber contribution. Taking the component
containing the lifted root gives a connected common cover $K$ with root $u$.

Every class of $H^*$ contains at least two vertices, so local
flexibility gives $u$ two possible images in $H^*$. Hence
$\splitat{K}{u}$ is connected. We can now discard $H^*$ and keep
the same connected gadget for $H_1,\dots,H_s$.
\end{proof}

\paragraph{Propagation in a family.}
Suppose that splitting a vertex of class $B$ in a connected simple
common cover gives a split gadget for every $H\in\mathcal H$.
For any adjacent class $A\ne B$, use the same numbering by dart
type at $B$ and the same incidence graph in \cref{lem:opposite-split}
for all targets. With $t>\delta_A$, the resulting $B$-amplifier
has factor $t$ for each target, since each copy of the split gadget
forces equality at its junctions and contributes one missing vertex
over their common image. The assembly and shifting above with $A,B$
exchanged give a simultaneous $A$-split gadget. As in
\cref{cor:all-class-splits}, we can propagate to every class.

\paragraph{The bipartite double cover.}
The \emph{bipartite double cover} $H'=H\times K_2$, also called the
\emph{Kronecker double cover}~\cite{fkpartial,bfjk}, has two copies
$x_L,x_R$ of every vertex $x$. Each edge $xy$ lifts to $x_Ly_R$
and $x_Ry_L$, preserving the dart labels at both ends. In particular,
a loop lifts to two parallel edges (\cref{fig:double-cover}).
We distinguish the sides by vertex colors, replacing each class $C$
by $C_L,C_R$. Forgetting the side colors gives the natural covering
projection $H'\covers H$.

\input{double-cover}

\begin{theorem}\label{thm:all-splits}
Let $\mathcal H$ be a finite nonempty family of connected graphs
with the same profile. If some dart type has multiplicity at least
three, then every class admits a connected simple split gadget
that works simultaneously for every $H\in\mathcal H$.
\end{theorem}
\begin{proof}
As in the proof of \cref{lem:simultaneous-splits}, enlarge $\mathcal H$
by a connected two-fold cover of one member. Keep this auxiliary
target throughout the construction so that
every split obtained by propagation is connected. It suffices to
construct a simultaneous split gadget for one class.
Let $\alpha$ be a dart type of multiplicity $k\ge3$.
If its endpoint classes are distinct, apply \cref{lem:simultaneous-splits}.

Suppose both ends lie in class $A$. Then $\bar\alpha$ also has
multiplicity $k$. In the bipartite double cover $H'$ of each
$H\in\mathcal H$, the lifts of the $\alpha$-darts
starting on the left give an edge type between $A_L$ and $A_R$
of multiplicity $k\ge3$ at both ends.

Every component of $H'$ projects onto $H$, so it contains a copy
of a vertex of $A$. The selected edge type leads to the other side,
so both $A_L$ and $A_R$ occur. Following paths of adjacent classes
from $A$ shows that every class occurs on both sides of the component.
The dart counts depend only on the common profile and the side.
Thus all components of all these double covers have the same profile.

Apply \cref{lem:simultaneous-splits} to the family of these components
with the root $u$ in class $A_R$. Forget the side colors of the
resulting common cover $K$ and fix any $H\in\mathcal H$.
Every partial covering projection $f\colon\splitat{K}{u}\to H$
lifts to $H'$ by sending each vertex $v$ on side $i$ to $f(v)_i$
and each dart to its unique lift there. Since the split is connected,
this lift lies in a single component of $H'$. The split property for
that component identifies all leaf images and gives a bijection on
the root star. Projecting to $H$ preserves both conclusions.

Conversely, for any $a\in V_A$, a prescribed type-preserving bijection
$\starof Ku\to\starof Ha$ lifts to one onto $\starof{H'}{a_R}$,
since every neighbor of $u$ is on the left. Local flexibility for
the component of $a_R$ realizes this bijection. Composing with
$H'\covers H$ proves local flexibility at $u$ for $H$.
\end{proof}

%% file: star-hardness.tex
\section{Equality wires and NP-hardness for (U) and (B)}\label{sec:star-hardness}

We prove \cref{thm:ub} by generalizing the reduction for $K_{3,3}$
from \cref{sec:k33}. There, three edges at a vertex must receive
three different colors. Here, parallel edges may force some colors
to repeat. We use equality wires to prescribe the images of all but
three leaves of a star. The remaining leaves will encode either
a proper edge $3$-coloring or an equation $z_p+z_q+z_r=1$ in binary variables.

\subsection{Equality wires}\label{sec:wire}

Fix a dart type $\alpha$ of multiplicity $k\ge3$ and put
$\rho=\{\alpha,\bar\alpha\}$. We generalize the edge gadget of
Kratochv\'il, Proskurowski, and Telle~\cite{regular}. The wire $W_2$
of \cref{sec:k33} synchronizes two edges. We want to synchronize
arbitrarily many edges, possibly incident with the same vertex.

\Needspace{10\baselineskip}
\begin{lemma}[Equality wire]\label{lem:wire}
Let $\alpha$ be a dart type of $H$ of multiplicity $k\ge3$.
For every $s\ge1$ there is a connected simple graph $W_s$ with $2s$ leaves
$\tilde a_i,\tilde b_i$ adjacent to $b_i,a_i$, respectively, for $0\le i<s$.
The darts at $\tilde a_i$ and $\tilde b_i$ have types $\alpha$ and $\bar\alpha$,
respectively. Every internal vertex has full degree.

For every partial covering projection $f\colon W_s\to H$ there is
a pair $(x,y)\in R_\alpha$ such that
\[
 f(a_i)=f(\tilde a_i)=x,\qquad f(b_i)=f(\tilde b_i)=y,\qquad 0\le i<s.
\]
Conversely, every pair $(x,y)\in R_\alpha$ can be realized.
\end{lemma}

The wire synchronizes only the ordered pair of endpoint images.
When $x$ and $y$ are connected by parallel edges of type $\rho$,
different outputs may map to different such edges. If two synchronized edges
share their initial vertex, local injectivity requires their initial
darts to have distinct images.

\begin{proof}[Proof of \cref{lem:wire}]
Let $A,B$ be the starting and terminal classes of $\alpha$, possibly
$A=B$. By \cref{thm:all-splits} applied to $\{H\}$, we can choose
an $A$-split gadget and a $B$-split gadget for $H$ that are both
connected and simple. We use the full stars on both sides.
Choose $t\ge\max\{s,\delta_A-1,\delta_B-1\}$. \Cref{fig:equality-wire}
illustrates the construction for $s=3$ and $t=4$.

\input{equality-wire}

\paragraph{Construction.}
For each $i\in\mathbb Z_t$, take an $A$-split gadget $S_i^A$ and
a $B$-split gadget $S_i^B$, and introduce junctions $a_i$ and $b_i$
of classes $A$ and $B$, respectively. Reserve a leaf of type $\alpha$
in $S_i^A$ and one of type $\bar\alpha$ in $S_i^B$. Delete both
reserved leaves and join their neighbors by a single \emph{reserved
edge} between $S_i^A$ and $S_i^B$, retaining the original dart at
each endpoint.

Number the remaining leaves in the same order in every copy on each
side, starting at zero. Identify leaf $h$ of $S_i^A$ with $a_{i+h}$
for $0\le h\le\delta_A-2$, and leaf $h$ of $S_i^B$ with $b_{i+h}$
for $0\le h\le\delta_B-2$, with addition modulo $t$. Each junction
receives one leaf of each index, leaving precisely the incidence
of the reserved type free.

For $s\le i<t$, join $a_i$ and $b_i$ by an edge of type $\rho$.
For $0\le i<s$, add pendant edges $a_i\tilde b_i$ and $\tilde a_i b_i$
of type $\rho$. In both cases, the dart at the $A$-end has type
$\alpha$. The pair of leaves $(\tilde a_i,\tilde b_i)$ forms the
$i$th output of $W_s$.

Since $t\ge\max\{\delta_A-1,\delta_B-1\}$, the unreserved leaves
of each split gadget go to distinct junctions. Thus $W_s$ inherits
the simplicity of the split gadgets. On each side, leaves $0$ and $1$
of each connected split gadget link
consecutive junctions. The reserved edges connect the two sides,
so $W_s$ is connected.

\paragraph{Synchronization.}
Let $f$ be a partial covering projection from $W_s$ to $H$.
By the split property, leaves $0$ and $1$ of $S_i^A$ force
$f(a_i)=f(a_{i+1})$,
and similarly $S_i^B$ forces $f(b_i)=f(b_{i+1})$. Thus all $a_i$
map to some $x$ and all $b_i$ to some $y$. The reserved edges
give $(x,y)\in R_\alpha$.

By the split property, each $S_i^A$ supplies $N_\alpha(x)$.
Its reserved edge accounts for one occurrence of $y$.
Thus the $t$ split gadgets together supply the junctions
$a_i$ with the multiset
\[
 tN_\alpha(x)-t\ms{y}.
\]
Since the junctions have full degree, they require $tN_\alpha(x)$.
The $t$ remaining incidences must therefore all lead to vertices
mapped to $y$. In particular, $f(\tilde b_i)=y$ for $0\le i<s$.
Symmetrically, $f(\tilde a_i)=x$.

\paragraph{Flexibility.}
Given $(x,y)\in R_\alpha$, choose a dart $d$ of type $\alpha$ from
$x$ to $y$. Prescribe $d$ and $\bar d$ at the two ends of every
reserved edge. On each side extend this prescription to the same
type-preserving star bijection in every copy, using local flexibility.
Each junction receives every remaining position exactly once.
Map the edges between junctions and the two pendant edges at each
output to the edge of $d$, with $d$ at the $A$-end and $\bar d$ at
the $B$-end. This gives the required partial covering projection of $W_s$.
\end{proof}

\input{wire-synchronization}

\subsection{Synchronizing edges and fixing their images}

Order the ends of an edge $uv$ of type $\rho$ so that its dart
at $u$ has type $\alpha$. For a self-reverse type we choose the
order, and for a loop we distinguish its two darts. We call
$(g(u),g(v))$ the \emph{value} of the ordered edge under $g$.

To require that $s$ ordered edges $u_iv_i$ have the same value,
delete them and insert one wire $W_s$. Identify each leaf $\tilde a_i$
with $u_i$ and each leaf $\tilde b_i$ with $v_i$
(\cref{fig:wire-synchronization}). To synchronize several disjoint
groups of edges, use a separate wire for each group. Edges may share endpoints, and
for a loop we identify both leaves of its output with the same vertex.

This replacement preserves exactly the vertex maps admitting a
partial covering projection with the required equalities. Indeed,
by \cref{lem:wire}, restoring each
edge $u_iv_i$ preserves the image of the opposite endpoint at both
incidences. Conversely, given a common value $(x,y)$, realize it
on $W_s$ and identify its leaves with the prescribed endpoints. In both
directions every original vertex sees the same multiset of neighbor
images for each dart type. Thus \cref{lem:darts} lets us assign
dart images afresh.

\input{wire-replacement}

\begin{lemma}[Reference copy]\label{lem:pin}
Using a single additional copy of $H$ and equality wires, we can
prescribe an arbitrary value $(x,y)\in R_\alpha$ for each group of
synchronized edges, up to a common automorphism of $H$.
\end{lemma}
\begin{proof}
Add a disjoint copy $H^{\mathrm{ref}}$ of $H$. For each distinct
prescribed value $(x,y)$, choose a reference edge $xy$ with initial
dart of type $\alpha$. Use one wire to synchronize this edge with
all edges in the groups assigned $(x,y)$ (\cref{fig:wire-replacement}).

If $\alpha=\bar\alpha$ and both $(x,y)$ and $(y,x)$ are prescribed
for $x\ne y$, use a single reference edge $xy$ and one wire for
both values. For each edge $u_iv_i$ assigned $(y,x)$, reverse the
attachment by identifying $\tilde a_i$ with $v_i$ and $\tilde b_i$
with $u_i$.

Any partial covering projection respecting the prescriptions extends
by the identity on $H^{\mathrm{ref}}$ before the wire replacements.
Conversely, restore the synchronized edges as above. Every star in
$H^{\mathrm{ref}}$ is full, so the restriction to this copy is a
covering projection onto $H$. It is an automorphism since $H$ is
connected and the two graphs have the same order. Composing the
entire projection with its inverse realizes all prescriptions
simultaneously.
\end{proof}

\subsection{Hardness from a single star}

Recall that \cref{thm:ub} asserts that $\Cover{H}$ is $\NP$-complete
if some edge type of $H$ satisfies (U) or (B). For a dart type
$\alpha$ of multiplicity $k$, an \emph{$\alpha$-star} consists of a
center and $k$ leaves, with all darts at the center of type $\alpha$.
If the center maps to $x$, the leaf images form the multiset
$N_\alpha(x)$, and every ordering of this multiset is possible.

In both reductions we use three leaves of each star to encode a
constraint (\cref{fig:hardness-stars}). We must also force the center
to map to $x$, up to a common automorphism of $H$. When $k>3$, we
can prescribe the images of both endpoints of any of the $k-3$
remaining edges. When $k=3$, all three leaves participate in the
constraint, so we need another way to fix the center image.

We distinguish two cases according to the number of distinct
vertices in $N_\alpha(x)$.

\input{hardness-stars}

\begin{lemma}[At least three distinct neighbors]\label{lem:star-three}
If $N_\alpha(x)$ contains at least three distinct vertices for some
dart type $\alpha$ of multiplicity $k$ and vertex $x$, then
$\Cover{H}$ is $\NP$-hard.
\end{lemma}
\begin{proof}
As in \cref{sec:k33}, we reduce from edge $3$-coloring of connected
cubic graphs~\cite{holyer,kochol}. Let $X$ be the input graph and
choose three distinct vertices $b_1,b_2,b_3\in N_\alpha(x)$ as colors.

\input{star-edge}

For each $u\in V(X)$, take an $\alpha$-star with center $r_u$ as
the \emph{vertex gadget} for $u$. For each edge $e$ incident with $u$,
label a distinct leaf $s_{u,e}$. Its image encodes the color of the
dart of $e$ at $u$. For each edge $e=uv$ of $X$, synchronize
$r_us_{u,e}$ and $r_vs_{v,e}$ with a fresh $W_2$. Since $X$ is
connected, all centers now have the same image.

If $k>3$, each star has $k-3$ edges left. On these edges, use
\cref{lem:pin} to prescribe $(x,y)$ from center to leaf once for
each occurrence of $y$ in
\[
 N_\alpha(x)-\ms{b_1,b_2,b_3}.
\]

This fixes every center image to $x$ and leaves one occurrence of
each color for the three labeled leaves (\cref{fig:star-edge}).

If $k=3$, there is no edge left to prescribe. The common center
image could have only two distinct neighbors (\cref{fig:star-center}).
We therefore choose one edge $e_0$ of $X$ and replace its $W_2$
by a $W_3$ that also synchronizes the pair with
the reference edge $xb_1$ in $H^{\mathrm{ref}}$ (\cref{lem:pin}).
This fixes the common center image to $x$ and the color of $e_0$ to $b_1$.

\input{star-center}

Let $Q$ be the resulting graph. The stars respect all dart
multiplicities, and wire replacement preserves the dart types at
each original vertex. We therefore apply the Partial Completion
Lemma~\ref{lem:completion} to $Q$ and output $Q^+$.
For fixed $H$, choosing the smallest admissible $t$ in each wire
makes its size and construction time linear in its number of outputs.
The entire reduction, including completion, takes linear time.

We claim that
\[
 X\text{ admits a proper edge $3$-coloring}
 \quad\Longleftrightarrow\quad Q\pcovers H
 \quad\Longleftrightarrow\quad Q^+\covers H.
\]
Suppose $Q\pcovers H$.
After normalization by \cref{lem:pin}, every center maps to $x$ in either case.
Thus the three labeled leaves in each star receive $b_1,b_2,b_3$
in some order. Since $s_{u,e}$ and $s_{v,e}$ have the same image
for each $e=uv$, these images give a proper edge $3$-coloring of $X$.

Conversely, take a proper edge $3$-coloring of $X$. If $k=3$, permute
the colors so that $e_0$ has color $b_1$. Map each $r_u$ to $x$ and
each $s_{u,e}$ to the color of $e$. Together with the prescribed
images, this gives exactly $N_\alpha(x)$ at each star. The two
edges synchronized for each $e$ have the same endpoint images,
so the projection extends through the wires and the reference copy.
\end{proof}

\Needspace{7\baselineskip}
\begin{lemma}[Exactly two distinct neighbors]\label{lem:star-two}
If $N_\alpha(x)$ contains exactly two distinct vertices for some
dart type $\alpha$ of multiplicity $k\ge3$ and vertex $x$, then
$\Cover{H}$ is $\NP$-hard.
\end{lemma}
\begin{proof}
We reduce from positive one-in-three satisfiability~\cite{schaefer}.
Given a system of integer equations of the form $z_p+z_q+z_r=1$,
we ask whether it has a solution in $\{0,1\}$. A variable may occur
more than once in an equation. Name the two neighbors $b_0,b_1$ so
that $b_0$ occurs at least twice. We use $b_0$ and $b_1$ to represent
$0$ and $1$, respectively.

For each equation $E$, take an $\alpha$-star with center $r_E$ as
the \emph{equation gadget} for $E$. Label three distinct leaves
$s_{E,1},s_{E,2},s_{E,3}$ according to the three variable occurrences
in $E$, in order.

For each variable $z$ with $s$ occurrences, take an equality wire $W_s$
as the \emph{variable gadget} for $z$. Use its $s$ outputs to
synchronize all edges $r_Es_{E,j}$ for which the $j$th summand
of $E$ is $z$. These edges may share a center if $z$ occurs more
than once in $E$. Thus all leaves representing $z$ have the same
image, as do the centers of the corresponding equation gadgets.

It remains to force every center $r_E$ to map to $x$.
If $k>3$, we proceed exactly as in the proof of \cref{lem:star-three}.
On the remaining $k-3$ edges of each equation gadget, use \cref{lem:pin}
to prescribe $(x,y)$ once for each occurrence of $y$ in
\[
 N_\alpha(x)-\ms{b_0,b_0,b_1}.
\]

\input{equation-wire}

If $k=3$, replace $W_s$ in the variable gadget for each $z$ by
$W_{s+1}$. Denote the two leaves of its extra output by $r_z$ and
$s_z$, corresponding to the centers and the leaves representing $z$,
respectively (\cref{fig:equation-wire}). Thus $r_z$ has the same
image as every $r_E$ for which $E$ contains $z$.

To fix this common image without fixing the value of $z$, attach
a new leaf $t_z$ to each $r_z$ by an edge whose dart at $r_z$ has
type $\alpha$. Apply \cref{lem:pin} to all edges
$r_z t_z$ as a single group with prescribed value $(x,b_0)$.
For $m$ variables, one wire $W_{m+1}$ synchronizes these $m$ edges
with the reference edge $xb_0$ in $H^{\mathrm{ref}}$.
At each $r_z$, this forces the image $x$ and uses only one of the two
occurrences of $b_0$. Since
\[
 N_\alpha(x)-\ms{b_0}=\ms{b_0,b_1},
\]
$s_z$ can still represent either value of $z$.

Let $Q$ be the resulting graph. As in \cref{lem:star-three}, apply
the Partial Completion Lemma~\ref{lem:completion} to $Q$ and output $Q^+$.

We claim that
\[
 \text{The system has a solution in $\{0,1\}$}
 \quad\Longleftrightarrow\quad Q\pcovers H
 \quad\Longleftrightarrow\quad Q^+\covers H.
\]
Suppose $Q\pcovers H$. After normalization, every $r_E$ maps to $x$.
Set $z=i$ if the leaves representing $z$ have common image $b_i$.
In each equation gadget the three labeled leaves
have images $\ms{b_0,b_0,b_1}$ in some order, so their values sum to $1$.

\Needspace{6\baselineskip}
Conversely, given a solution, map every $r_E$ and, when $k=3$,
every $r_z$ to $x$. Map each leaf representing a variable of value
$i$ to $b_i$. Together with the prescribed images, this gives the
required multiset at each equation gadget and extends through the
wires and the reference copy, giving a partial covering projection
from $Q$ to $H$.
\end{proof}

\begin{proof}[Proof of \cref{thm:ub}]
Under (U), choose $\alpha$ of multiplicity $k=p>q$. At most $q$
of the $k$ darts of type $\alpha$ at any vertex $x$ of its starting class can lead
to one neighbor, so $N_\alpha(x)$ contains at least two distinct
vertices. Under (B), such $\alpha$ and $x$ exist by definition.
In both cases $k\ge3$. Apply \cref{lem:star-two} for exactly two
distinct neighbors and \cref{lem:star-three} for three or more.
Membership in $\NP$ follows by guessing and checking the vertex and
dart maps.
\end{proof}

\paragraph{Why the reduction fails for balanced functional types.}
If $\rho$ is balanced and functional, then for every center image
$x$ there is a unique $y$ with $N_\alpha(x)=k\ms{y}$.
Even if we leave three leaves unrestricted, all three leaves must map
to $y$. Permuting the parallel edges cannot encode a choice either,
since equality wires synchronize only the endpoint images.

Recall the dipole $H$ with three parallel edges in \cref{fig:tests}.
At either vertex all three darts lead to the other vertex.
Its covers are precisely the cubic bipartite graphs, so $\Cover{H}$
is decidable in polynomial time.

%% file: equivalence.tex
\section{Equivalence of covers and CSP}\label{sec:csp}

We prove \cref{thm:csp} by constructing, for each fixed connected
colored multigraph $H$, a finite constraint satisfaction problem
$\CSP(\Gamma_H)$ equivalent to $\Cover{H}$ under linear-time reductions
in both directions. We show that the reverse reduction can produce
simple inputs. Together with the CSP dichotomy this gives \cref{thm:main}.

It is easy to express the conditions on a covering projection as
constraints on the images of vertices and darts. The difficulty is
to go back. We must turn \emph{every} instance of $\CSP(\Gamma_H)$
into a graph, including instances in which a variable occurs in
arbitrarily many constraints. Yet every graph covering $H$ has
maximum degree $\Delta(H)$. If a single vertex represents a variable,
we may run out of incidences at which to attach its constraints.

The key is to choose the variables with both reductions in mind.
For example, one variable can describe how an entire cycle maps
to $H$. In the reverse direction, we can make the cycle as long as
needed, repeating the same sequence of images to supply a separate
vertex for each occurrence. We call a gadget that supplies outputs
in this way a \emph{provider}. Besides cycles, we use trees and the
equality wires of \cref{sec:star-hardness}.

We introduce CSPs and illustrate both reductions on several targets
in \cref{sec:csp-basics,sec:csp-examples}. To find providers in
general, we first examine the edge types of residual targets
(\cref{sec:residual-types}). We then return to arbitrary targets.
By contracting matchings and splitting classes, we arrange that
each class either has a single provider or has its vertex images
determined by a chain of projections from a class with a provider
(\cref{sec:matching-contraction,sec:providers}).

In \cref{sec:representation,sec:template}, we describe how to recover
vertex images from variable values and use these maps to define
$\Gamma_H$. \Cref{sec:graph-to-instance} translates a graph into
constraints on these values. Conversely, \cref{sec:instance-to-graph}
connects providers to realize the constraints and applies the Partial
Completion Lemma~\ref{lem:completion} to obtain a graph.
Finally, \cref{sec:alternative-hardness} revisits the reductions
for (U) and (B) directly in the CSP, where we can synchronize
occurrences simply by reusing a variable.

\input{csp-examples}

\addtolength{\textfloatsep}{-5pt}
\input{residual-types}
\input{normalization}

\input{providers}

\subsection{The CSP template \texorpdfstring{$\Gamma_H$}{Gamma H}}\label{sec:template}

We define $\Gamma_H$ using the providers and representation maps
of the normalized target $H$.
In \cref{sec:graph-to-instance,sec:instance-to-graph} we construct
the two reductions of \cref{thm:csp}. For convenience, we initially allow
relations of higher arity. Only the star relations arising from (U)
and (B) require them. At the end of this subsection,
we explain how to replace these relations by unary and binary ones.

We use the multisorted formulation of \cref{sec:csp-basics}, with
one sort for each distinct provider domain $D_A$.

\paragraph{Unary relations.}
For each phase provider $F$ and each positive divisor $d$
of $M_F$, include the unary relation
\[
 U_{F,d}=\bigl\{z\in P_F:\ell(z)\mid d\bigr\}.
\]
By \cref{lem:dart-type-period}, the orbit of $z$ under $\sigma_F$
has length $\ell(z)/m_F$. Consequently, $U_{F,d}=\emptyset$ if
$m_F\nmid d$, and otherwise
\[
 U_{F,d}=\bigl\{z\in P_F:\sigma_F^{d/m_F}(z)=z\bigr\}.
\]

Since $\ell(z)\mid M_F$ for every phase $z\in P_F$, the condition
$\ell(z)\mid L$ for a cycle $C$ of length $L$ is equivalent to
\[
 U_{F,\gcd(L,M_F)}(x_C).
\]
For example, the target cycles in \cref{fig:phase-lengths} have
lengths four and six, so $M_F=12$. A cycle of length eight imposes
$U_{F,4}(x_C)$ and can therefore map only to the four-cycle.

\paragraph{Star relations.}
Let $\alpha$ be the dart type from $A$ to $B$ chosen for an equality
wire provider in \cref{sec:representation}, and let $k$ be its
multiplicity. The \emph{star relation} at $A$ is
\begin{equation}\label{eq:star}
 T_\alpha=
 \Bigl\{\bigl((x,y_1),\dots,(x,y_k)\bigr) :
 x\in V_A,\ \ms{y_1,\dots,y_k}=N_\alpha(x)\Bigr\}
 \subseteq R_\alpha^k.
\end{equation}
For each $x\in V_A$, the first coordinates all equal $x$ and the
second coordinates run through all distinct orderings of the multiset
$N_\alpha(x)$ of neighbors in $V_B$. For example, the vertex $x$ in
\cref{fig:star-relation} has $N_\alpha(x)=\ms{b,b,c}$ and contributes
exactly three tuples to $T_\alpha$:
\[
 \begin{aligned}
 &\bigl((x,b),(x,b),(x,c)\bigr),\\
 &\bigl((x,b),(x,c),(x,b)\bigr),\\
 &\bigl((x,c),(x,b),(x,b)\bigr).
 \end{aligned}
\]

If $\bar\alpha\ne\alpha$, the star at $B$ uses the same wire domain
$R_\alpha$, but the center now occupies the second coordinate.
Writing $\ell$ for the multiplicity of $\bar\alpha$, we include
\[
 T_{\bar\alpha}=
 \Bigl\{\bigl((x_1,y),\dots,(x_\ell,y)\bigr) :
 y\in V_B,\ \ms{x_1,\dots,x_\ell}=N_{\bar\alpha}(y)\Bigr\}
 \subseteq R_\alpha^\ell.
\]
For $\ell=1$ this relation is the full domain, so we omit it.

If $\bar\alpha=\alpha$, either end of each edge may be the center.
For each subset of the $k$ argument positions, include the relation
obtained from $T_\alpha$ by swapping the two coordinates in exactly
those positions.

\input{star-relation}

\paragraph{Adjacency relation.}
Suppose an edge type $\rho$ of $H$ determines a unique neighbor
$h_\rho(a)\in V_B$ for each $a\in V_A$. Its adjacency relation is
\[
 E_\rho(a,b)\iff b=h_\rho(a).
\]
We use this relation for functional types of multiplicity at least
three, matchings outside the selected $2$-factors and $(2,1)$
projections outside these $2$-factors that are not helpers.
For each matching added by splitting, $E_\rho$ pairs corresponding
copies of the same original vertex. Since the matchings form a tree
on the copies of a class, these relations enforce consistency among
all its copies.

If $\rho$ defines a helper $p_k$, we omit $E_\rho$ since
$\psi_k=p_k\circ\psi_{k-1}$ already enforces the projection
on the chosen preimage.

\paragraph{Sibling relation.}
For every $(2,1)$ projection $p\colon V_A\to V_B$ outside the
selected $2$-factors, including each helper, we use the relation
\[
 S_p(a,a')\iff p(a)=p(a')\ \land\ a\ne a'
            \iff a'=\tau_p(a).
\]

\paragraph{Pullbacks to the provider domains.}
The star relations are already defined on provider domains.
Adjacency and sibling relations are defined on vertex sets, so we
pull them back along representation maps.
For each adjacency relation $E_\rho\subseteq V_A\times V_B$ and
each pair $\psi\in\mathcal R_A$, $\theta\in\mathcal R_B$, include
in $\Gamma_H$ the binary relation
\[
 E_{\rho,\psi,\theta}(x,y)\iff E_\rho\bigl(\psi(x),\theta(y)\bigr)
 \iff \theta(y)=h_\rho(\psi(x)).
\]
For each sibling relation $S_p\subseteq V_A\times V_A$ and each
pair $\psi,\psi'\in\mathcal R_A$, include the binary relation
\[
 S_{p,\psi,\psi'}(x,x')\iff S_p\bigl(\psi(x),\psi'(x')\bigr)
 \iff \psi'(x')=\tau_p(\psi(x)).
\]

\input{binary-star}

\paragraph{Reduction to binary relations.}
For a residual target, $\Gamma_H$ already contains only unary and
binary relations. Otherwise, we apply the hidden variable encoding
of \cref{lem:binary-encoding} to each star relation of arity greater
than two.

Consider $T_\alpha(z_1,z_2,z_3)$ in \cref{fig:star-relation}.
Each $z_i$ ranges over pairs in $R_\alpha$. The new variable $t$
ranges over triples of such pairs in $T_\alpha$. For example, choosing
\[
 t=\bigl((x,b),(x,c),(x,b)\bigr)
\]
simultaneously fixes $z_1=(x,b)$, $z_2=(x,c)$ and $z_3=(x,b)$.
To enforce this correspondence for every choice of $t$, we use
three binary constraints (\cref{fig:binary-star})
\[
 P_1(t,z_1),\qquad P_2(t,z_2),\qquad P_3(t,z_3).
\]
Here $P_i\subseteq T_\alpha\times R_\alpha$ requires $z_i$ to equal
the entire $i$th pair of the triple $t$.

For simplicity, in the following two subsections we work directly
with the original star relations.

\subsection{From a graph to a CSP instance}\label{sec:graph-to-instance}

\paragraph{Degree refinement and normalization.}
Before constructing the instance, we check the profile of the input
against that of the target as in \cref{sec:refinement}. If the profiles
differ, no covering projection exists, so we return the single constraint
$U_\emptyset(x)$.

Otherwise, we normalize the input using the choices made for the
target. We contract the same forest of external matchings, select the
same providers and helper projections, and split corresponding classes
in the same way. By \cref{lem:matching-contraction,lem:splitting-classes},
these operations preserve the answer. As before, $G$ and $H$ denote
the resulting graphs.

\paragraph{Variables.}
For each vertex $u\in V_A^G$, we specify a variable $x_u$ and
a representation map $\psi_u\in\mathcal R_A$ so that the intended
image of $u$ is $f(u)=\psi_u(x_u)$. Several vertices may use the
same variable.
\begin{description}
\item[Tree providers.] Give each vertex $u$ its own variable $x_u$
with domain $D_A=V_A$ and put $\psi_u=\eta_A$.
\item[Phase providers.] For each cycle $C$ of $F^G$, start a
traversal with a dart of the anchor type and write
$C=v_0\dots v_{L-1}v_0$. Introduce one variable $x_C$ with domain
$P_F$ and impose $U_{F,\gcd(L,M_F)}(x_C)$. For $u=v_r$, put
$x_u=x_C$ and $\psi_u=e_r$.
\item[Equality wire providers.] Give each edge $e$ of the provider
a variable $x_e$ with domain $R_\alpha$, ordering its ends as in
\cref{sec:representation}. At each vertex impose one star
constraint as in \cref{sec:template}, with one argument $x_e$ for
each dart of the star belonging to edge $e$. Use the coordinate
corresponding to the center at each incidence. Thus a loop contributes
the same variable twice, once with each coordinate as the center. Omit the trivial constraint on
a star of size one. All incidences at $u$ now give the same image,
so choose any one of them and put $x_u=x_e$ and $\psi_u=\pi_1$
or $\pi_2$ according to the chosen end of $e$.
\item[Hidden classes.] For each vertex $v$ in a hidden class $A_k$,
let $w=g(v)$ be its representative in the provider class $A_0$.
Put $x_v=x_w$ and
$\psi_v=p_k\circ\cdots\circ p_1\circ\psi_w$.
\end{description}

\paragraph{Adjacency constraints.}
For every edge $uv$ of type $\rho$ with an adjacency relation
$E_\rho\subseteq V_A\times V_B$, where $u\in V_A^G$ and
$v\in V_B^G$, impose
\[
 E_{\rho,\psi_u,\psi_v}(x_u,x_v).
\]
For an internal directed edge, take $u$ as its tail and $v$ as its head.
This handles functional types of multiplicity at least three,
matchings outside the selected $2$-factors and projections outside
these $2$-factors that are not helpers. In particular, each matching
added by splitting forces the two copies of a vertex to map to
corresponding copies of the same target vertex.

\paragraph{Sibling constraints.}
For each projection $p\colon V_A\to V_B$ outside the selected
$2$-factors, including each helper, take each $v\in V_B^G$
and its two preimages $u,u'$ under $p^G$. Impose
\[
 S_{p,\psi_u,\psi_{u'}}(x_u,x_{u'}).
\]

\begin{lemma}\label{lem:graph-to-instance}
For a fixed normalized target $H$ and every graph $G$ with the same
profile, the construction produces in linear time an instance $I_G$
of $\Gamma_H$ such that
\[
 G\covers H\quad\Longleftrightarrow\quad I_G\in\CSP(\Gamma_H).
\]
\end{lemma}
\begin{proof}
Given a covering projection
$f\colon G\to H$, assign each tree variable the image of its vertex,
each phase variable the image of the first dart of its traversal,
and each wire variable the ordered pair of endpoint images.
By \cref{sec:representation}, these choices give
$f(u)=\psi_u(x_u)$ at every vertex, including those in hidden classes.
Each cycle closes, and local bijectivity gives the prescribed stars
and maps siblings to siblings. All adjacency constraints hold since
$f$ preserves edges.

Conversely, a solution defines a class-preserving vertex map by
$f(u)=\psi_u(x_u)$. We check that it gives the required neighbor
multiset at every vertex for each dart type. On a selected $2$-factor
the phase follows $W$ and the length constraint ensures that the
traversal closes. For equality wires the star constraints prescribe
the multisets directly. For a star of size one, membership in
$R_\alpha$ suffices. For functional types and matchings, adjacency
fixes the unique neighbor image and the profile gives its multiplicity.

It remains to check a projection $p$ outside the selected $2$-factors.
Let $u,u'$ be the two preimages of $v$ as above. If $p=p_k$ is a helper,
take $u=g_k(v)$. Then $u$ and $v$ have the same representative,
so $x_u=x_v$ and $\psi_v=p_k\circ\psi_u$. Hence $p(f(u))=f(v)$.
Otherwise the same equality follows from the adjacency constraint.
In either case the sibling constraint gives $f(u')=\tau_p(f(u))$,
so the two images exhaust $p^{-1}(f(v))$. By \cref{lem:darts},
$f$ extends to a covering projection.

For fixed $H$, each cycle is traversed once and the helper chains
have bounded length. All remaining work takes constant time per vertex or dart.
\end{proof}

\subsection{\texorpdfstring{From an instance $I$ to a graph $G_I$}{From an instance to a graph}}\label{sec:instance-to-graph}

We encode an instance $I$ of $\Gamma_H$ by a graph $Q$ whose partial
covering projections to $H$ correspond to solutions of $I$.
A variable may occur arbitrarily many times, even with
the same representation map. For each occurrence of $x$ with map $\psi$,
we need a distinct vertex whose image is $\psi(x)$ for the same
value of $x$.

\paragraph{Unary constraints.}
Whenever we reject, we output $K_1$, which cannot cover $H$ since
every vertex of $H$ has positive degree.

Identify variables equated in the input, if the syntax allows equality.
Reject any instance containing a constraint $U_\emptyset(x)$.
For a phase variable $x$ with unary constraints
$U_{F,d_1},\dots,U_{F,d_t}$, use
\[
 \bigcap_{i=1}^t U_{F,d_i}=U_{F,\gcd(d_1,\dots,d_t)}.
\]
If there are no length constraints, use $U_{F,M_F}=P_F$.
Reject if the intersection is empty.
Discard variables with no remaining occurrences outside unary
constraints. If no nonunary constraints remain, return $H$ itself.

\paragraph{Equality wires after splitting.}
Splitting classes may create vertices of degree two. Nevertheless,
the equality wires of \cref{lem:wire} are available for the normalized
target $H$. Construct $W_s$ for the target immediately before splitting,
which has minimum degree at least three by \cref{lem:matching-contraction}.
Apply the same splitting to every internal vertex of $W_s$ as to its
class in the target. For each leaf keep only the copy carrying its
unique dart. For $0\le i<s$, the new junctions $a_i$ and $b_i$ are
the copies incident with the corresponding pendant edges. Replacing
internal vertices by trees preserves connectivity and simplicity,
and each internal copy has its full star in the split target.

Every partial covering projection of the original wire lifts to the
new wire by mapping corresponding copies to corresponding copies.
Conversely, in any partial covering projection of the new wire to $H$,
the added matching edges force all copies of each internal vertex to
map to copies of a single target vertex. Contracting these trees in
both graphs therefore recovers a partial covering projection of the
original wire. Local injectivity is preserved because all darts of
each original type at a vertex were assigned to the same copy.
Thus the new wire has exactly the required output pairs. We continue
to denote it by $W_s$.

\paragraph{Variable gadgets.}
For each remaining variable $x$ let $s$ count its occurrences in
nonunary constraints, counting repeated arguments separately.
Build one gadget for $x$ with a separate output for each occurrence.
For an occurrence with map $\psi_k$ in a hidden class, first realize
$\psi_0$ at the root of the helper chain.
\begin{description}
\item[Tree providers.] Let $x$ have domain $D_A=V_A$ and let $\rho$
be the functional edge type of multiplicity $k\ge3$ used by its provider.
Take a tree $T_x$ of maximum degree at most $k$ with $O(s)$ vertices
and at least $\max\{s,3\}$ leaves. Choose $s$ distinct leaves as outputs.
Subdivide each edge $uv$ once, giving both new edges type $\rho$.
For a directed type, assume up to reversing all arrows of type $\rho$
that the provider uses outgoing darts. Thus both edges point towards
the subdivision vertex $w$, giving $u\to w\leftarrow v$.

In every partial covering projection, $u$ and $v$ have the same
image since $w$ has a unique prescribed neighbor in this direction. Thus all
original vertices of $T_x$ have a common image, which represents the
value of $x$. Conversely, for any $a\in V_A$, map all original vertices
to $a$ and all subdivision vertices to its prescribed neighbor.
Since all degrees are at most $k$, this map extends to a partial
covering projection by \cref{lem:darts}.

\item[Phase providers.] Let the $s$ occurrences of $x$ use the maps
$e_{r_0},\dots,e_{r_{s-1}}$, with $0\le r_j<M_F$, and let $U_{F,d}$
be the combined unary constraint on $x$. Construct a cycle
$C_x=v_0\dots v_{L-1}v_0$ of length
\[
 L=d+3sM_F
\]
following the sequence of dart types of $F$, starting with the anchor
type at $v_0$. This sequence closes since some allowed phase has period
dividing $d$. The cycle admits precisely the phases in $U_{F,d}$,
since $\gcd(L,M_F)=d$.

Reserve a block of $3M_F$ consecutive vertices for each occurrence $j$
and use $v_{3jM_F+r_j}$ as its output. By periodicity, its image is
$e_{r_j}(x)$. Each output lies in the first third of its block, leaving
at least $2M_F$ unused vertices between consecutive outputs, including
across the end of the cycle. Thus distinct outputs are at distance at
least three, as needed in \cref{cor:simple-input}.

\item[Equality wire providers.] Take the wire $W_s$ constructed above.
For occurrence $i$ use
$\tilde a_i$ if the representation map is $\pi_1$ and $\tilde b_i$
if it is $\pi_2$, leaving the other leaf free. The wire guarantees
that the images of all chosen leaves are the corresponding coordinates of
one pair $(a,b)$ and that every pair in $R_\alpha$ is possible.
\end{description}

\input{constraint-paths}

\paragraph{Projection chains.}
For each occurrence with map $\psi_k$ in a hidden class, attach a
fresh path $v_0,\dots,v_k$ starting
at the output $v_0$ of the variable gadget for $x$. Give $v_{i-1}v_i$
the edge type of $p_i$. Since $v_0$ maps to $\psi_0(x)$, each $v_i$
maps to $p_i(\psi_{i-1}(x))=\psi_i(x)$. Thus $v_k$ realizes $\psi_k(x)$.

\input{connected-providers}

\paragraph{Realizing constraints.}
For a star constraint, identify the selected leaves of its wire
outputs with a single fresh vertex. Each argument uses a different
output, even if a variable occurs more than once. The images of the
other endpoints then form the required neighbor multiset by local
bijectivity at the center for this dart type.

For each adjacency constraint $E_{\rho,\psi,\theta}(x,y)$, join the
vertices representing $\psi(x)$ and $\theta(y)$ by an edge of type
$\rho$, respecting its direction. This includes the matchings added
by splitting.

For $S_{p,\psi,\psi'}(x,x')$ with $p\colon V_A\to V_B$,
join the vertices representing $\psi(x)$ and $\psi'(x')$ to a fresh
vertex of class $B$ by edges of the projection type. No helper chain is needed at this vertex.

Thus each adjacency or sibling constraint is realized by a path
between two outputs, with a possibly empty helper chain at either end
(\cref{fig:constraint-paths}). \Cref{fig:connected-providers} shows
how several such paths connect variable gadgets in $Q$.

These operations respect all capacities. A vertex on a phase cycle
uses its two incidences in the $2$-factor, a wire leaf uses one
incidence of its group, and a tree leaf uses at most one. A functional
edge can use a second incidence of the same dart type at the leaf,
since its multiplicity is at least three. If the projection chain
ends with a helper of type $\rho$, no constraint for $E_\rho$ can request another dart
of that type.
All other added incidences use separate dart types. The fresh vertex for $S_{p,\psi,\psi'}$
uses two darts of the same type whose endpoints map to siblings. Thus $Q$ satisfies the
degree bounds of \cref{lem:completion}. Apply it to obtain $G_I=Q^+$.

\begin{lemma}\label{lem:instance-to-graph}
For a fixed normalized target $H$ and every instance $I$ of $\Gamma_H$,
the construction produces in linear time a graph $G_I$ such that
\[
 I\in\CSP(\Gamma_H)\quad\Longleftrightarrow\quad G_I\covers H.
\]
Unless the construction rejects and returns $K_1$, the graph $G_I$
has the same profile as $H$.
\end{lemma}
\begin{proof}
The unary constraints on each variable are equivalent to their
intersection. An empty intersection justifies returning $K_1$.
Otherwise, variables occurring only in unary constraints can be
assigned independently, so returning $H$ is correct if no constraints
remain. In all other cases, \cref{lem:completion} gives $G_I$ the
same profile as $H$ and ensures the second equivalence in
\[
 I\in\CSP(\Gamma_H)\quad\Longleftrightarrow\quad
 Q\pcovers H\quad\Longleftrightarrow\quad G_I\covers H.
\]
It remains to prove the first equivalence.

Given a solution of $I$, realize each variable value in its gadget
and extend the vertex map along the projection chains. Each star
constraint gives the identified leaves a common image and prescribes
the required neighbor multiset at the resulting center. The adjacency
constraints give compatible images to the ends of each added edge.
For a sibling constraint, map the fresh vertex to the common image
under $p$ of the two siblings. The resulting map is weakly degree-obedient and
therefore extends to a partial covering projection by \cref{lem:darts}.

Conversely, a partial covering projection from $Q$ to $H$ determines a value
for each variable by restriction to its gadget. Each occurrence then
has the image specified by its representation map. The added edges
enforce the binary constraints, and the full stars
enforce the star relations. Thus these values solve $I$.

For the running time, identify equated variables by a connected component search as in
\cref{lem:binary-encoding}. A single scan of the constraints suffices
to combine the unary restrictions and list all variable occurrences.
For a variable with $s$ occurrences, its gadget takes $O_H(s+1)$
time to build. In particular, a phase cycle has length at most
$(3s+1)M_F$. Each occurrence requires only a bounded number of
additional vertices and edges. Thus $Q$ has linear size and can be
constructed in linear time. Partial completion also takes linear time
by \cref{lem:completion}.
\end{proof}

\begin{proof}[Proof of \cref{thm:csp}]
For a reduced target, check the profile and normalize both graphs
as in \cref{sec:graph-to-instance}. By
\cref{lem:matching-contraction,lem:splitting-classes}, these steps
take linear time for a fixed target and preserve the answer.
Apply \cref{lem:graph-to-instance} to the normalized graphs.

Conversely, \cref{lem:instance-to-graph} gives an instance $G_I$ of
$\Cover{H}$ for the normalized target $H$. On rejection, return
$K_1$ directly, since it cannot cover the reduced target either.
Otherwise $G_I$ has the same profile as $H$, so the matchings added
by splitting form copies of
the same trees in $G_I$. Contract these trees and then expand the
trees contracted in \cref{sec:matching-contraction}.
By \cref{lem:splitting-classes,lem:matching-contraction}, this gives
an equivalent instance for the reduced target. For the original target, compose both
reductions with those of \cref{sec:preliminaries}.

For completeness, when the core has no branch vertex, use one variable
per source component. For a cyclic core check that each component has a cycle as
its core and that its cyclic sequence of rooted tree types and dart
labels follows the target sequence in some direction from some offset.
Use the phase length predicate for that traversal, imposing
$U_\emptyset(x)$ if the check fails. For a tree target use the
one-element domain and $U_\emptyset$ to record failure of the component isomorphism test. In both
cases unary instances can be decided directly and mapped to fixed
yes- or no-instances.

Both reductions take linear time by
\cref{lem:graph-to-instance,lem:instance-to-graph} and the linear-time
graph reductions. Passing to the binary template preserves this bound
by \cref{lem:binary-encoding}.
\end{proof}

\addtolength{\textfloatsep}{5pt}
\input{simple-input}

\Needspace{13\baselineskip}
\subsection{The hardness reductions in the language of CSP}\label{sec:alternative-hardness}

We now revisit the hardness reductions of \cref{sec:star-hardness}
inside $\CSP(\Gamma_H)$. Each $\alpha$-star becomes a single constraint
of $T_\alpha$. To synchronize edges, we simply use the same variable
for them. For example, the two ends of an edge of the cubic graph in
\cref{lem:star-three} now share one variable for its color. Similarly,
all occurrences of a Boolean variable in \cref{lem:star-two} use the
same CSP variable. Once we have written down the constraints, the
instance is complete, so there is no need to apply the Partial
Completion Lemma.

\begin{proposition}\label{prop:star-csp}
If the normalized target $H$ satisfies (U) or (B), then
$\CSP(\Gamma_H)$ is $\NP$-complete.
\end{proposition}
\begin{proof}
Choose a dart type $\alpha$ of multiplicity $k\ge3$ and a vertex $x$
such that $N_\alpha(x)$ contains at least two distinct neighbors.
Under (U) each neighbor occurs fewer than $k$ times, and under (B)
such a vertex exists by definition.

\paragraph{Fixing values.}
The \emph{canonical instance} $I_H$ plays the role of the reference
copy of $H$ in \cref{lem:pin}. Include one copy of $I_H$ by applying
\cref{lem:graph-to-instance} to $H$ itself. By its proof,
every solution induces a covering projection from $H$ to itself.
Since $H$ is finite and connected, this projection is an automorphism.
For each distinct $b\in N_\alpha(x)$, let $c_b$ be the variable of
one edge from $x$ to $b$, ordering $x$ first when $\alpha=\bar\alpha$.
Thus all $c_b$ take the values $(x,b)$ up to a common automorphism.
Applying its inverse to both coordinates of every pair in the added
star constraints preserves these constraints. We may therefore treat
each $c_b$ as the constant $(x,b)$. Conversely, the identity cover
realizes all these constants simultaneously.

Choose a submultiset $M$ of size three from $N_\alpha(x)$ as specified
below. Write $T_M(u,v,w)$ for a constraint of $T_\alpha$ with first
three arguments $u,v,w$ and one further argument $c_b$ for each
occurrence of $b$ in $N_\alpha(x)-M$. For $k>3$, these fixed arguments
force the common first coordinate to be $x$. For $k=3$, we force it
separately. Once it is fixed, the second coordinates of $u,v,w$
must form exactly the multiset $M$.

\paragraph{At least three distinct neighbors.}
Take $M=\ms{b_1,b_2,b_3}$ with distinct entries. Given a connected
cubic graph $X$, introduce one variable $z_e$ per edge and impose
$T_M(z_e,z_{e'},z_{e''})$ at each vertex with incident edges
$e,e',e''$. If $k=3$, use $c_{b_1}$ as the variable of one chosen
edge. Since adjacent stars share a variable, connectivity forces
the first coordinate to be $x$ throughout. This choice costs no
generality since we can permute the colors of any edge coloring.
Thus the second coordinates give precisely a proper edge $3$-coloring
of $X$, and every such coloring extends to a solution after a possible
permutation of the colors. This proves $\NP$-hardness~\cite{holyer,kochol}.

\paragraph{Exactly two distinct neighbors.}
Take $M=\ms{b_0,b_0,b_1}$, naming the neighbors so that $b_0$ occurs
at least twice. For each Boolean variable $z$ introduce a variable
$u_z$ and encode each equation $z_p+z_q+z_r=1$ by
$T_M(u_{z_p},u_{z_q},u_{z_r})$. If $k=3$, also impose
\[
 T_\alpha(c_{b_0},u_z,w_z)
\]
for each $z$, with a fresh variable $w_z$. This forces the first
coordinate of $u_z$ to be $x$ while leaving both $b_0$ and $b_1$
available as its second coordinate. Interpreting $(x,b_i)$ as $i$,
each equation holds exactly when its constraint is satisfied.
This proves $\NP$-hardness by positive one-in-three
satisfiability~\cite{schaefer}.

Finally, $\CSP(\Gamma_H)$ belongs to $\NP$ since the template is fixed
and finite.
\end{proof}

As a consequence, we obtain an alternative proof of \cref{thm:ub}.
Indeed, matching contraction preserves
(U) and (B) by \cref{lem:matching-contraction}. Splitting classes also
preserves both conditions, since for each original dart type it
preserves the multiplicity and the number of distinct neighbors at
each vertex. Thus \cref{prop:star-csp} applies to the normalized target.
The reduction from CSP to graph covering in \cref{thm:csp} then gives
$\NP$-hardness for the original target. Membership in $\NP$ follows
by guessing and checking a covering projection.

%% file: csp-examples.tex
\subsection{CSP templates and instances}\label{sec:csp-basics}

A finite \emph{template} $\Gamma=(D;R_1,\dots,R_m)$ consists of a
finite domain $D$ and finitely many named relations $R_i\subseteq D^{k_i}$.
An instance of $\CSP(\Gamma)$ consists of variables and constraints
$R_i(x_1,\dots,x_{k_i})$. We ask whether there is an assignment of
values from $D$ to the variables such that every constraint holds.
A variable may occur arbitrarily often, even several times in one
constraint. The template is fixed, and only the instance is given
as input. Bulatov~\cite{bulatov} and Zhuk~\cite{zhuk} independently
proved the CSP dichotomy theorem. For every fixed finite template
$\Gamma$, $\CSP(\Gamma)$ is either in $\PP$ or $\NP$-complete.

\paragraph{Coloring and homomorphisms.}
For the first examples, consider simple uncolored graphs.
The template for vertex $3$-coloring is
\[
 \Gamma_3=\bigl(\{1,2,3\};R_{\ne}\bigr),\qquad
 R_{\ne}=\bigl\{(1,2),(2,1),(1,3),(3,1),(2,3),(3,2)\bigr\}.
\]
Introduce one variable $x_u$ per vertex of $G$ and impose
$R_{\ne}(x_u,x_v)$ for every edge $uv$. Conversely, given any instance,
turn variables into vertices and constraints into edges. A constraint
$R_{\ne}(x_u,x_u)$ immediately rules out a solution.

More generally, let $E_H$ be the symmetric adjacency relation of a
fixed graph $H$. For the template $\Gamma_H^{\mathrm{hom}}=\bigl(V(H);E_H\bigr)$,
the constraints $E_H(x_u,x_v)$ for $uv\in E(G)$ say precisely that
$u\mapsto x_u$ defines a homomorphism from $G$ to $H$. Taking $H=K_3$
recovers $3$-coloring. Hell and Ne\v{s}et\v{r}il~\cite{hell-nesetril}
proved that for every fixed simple graph $H$,
$\CSP(\Gamma_H^{\mathrm{hom}})$ is in $\PP$ if $H$ is bipartite
and $\NP$-complete otherwise.

An arbitrary CSP instance
can be viewed as a relational structure, and a solution is a
homomorphism from this structure to the template.

\paragraph{Why the natural encoding of covers is insufficient.}
Fiala and Kratochv\'il~\cite[Section~2]{fk-csp} extend the homomorphism
encoding to local bijectivity. Let $\Delta=\Delta(H)$ and put
\[
 \Gamma_H^{\mathrm{naive}}=\bigl(V(H);E_H,R_{\ne},D_0,\dots,D_\Delta\bigr),
 \qquad D_i=\bigl\{x\in V(H):\deg_H(x)=i\bigr\},
\]
where $R_{\ne}$ is disequality on $V(H)$. Reject if $\Delta(G)>\Delta$.
In addition to the adjacency constraints, impose $D_{\deg_G(u)}(x_u)$
for every vertex $u$ and $R_{\ne}(x_v,x_w)$ for every pair of
distinct neighbors $v,w$ of $u$. The neighbors of $u$ then map
injectively into a set of the same size, so the resulting assignments
are exactly the covering projections.

The difficulty appears in the reverse direction. Take $H=P_3$, the
path on three vertices. A graph covers $P_3$ precisely when every
component is a copy of $P_3$. Yet an arbitrary instance of
$\CSP(\Gamma_{P_3}^{\mathrm{naive}})$ may impose disequalities on
any pairs of variables and omit all other constraints. These instances
alone encode the $\NP$-complete problem of $3$-coloring~\cite{gjs}. Thus the CSP dichotomy applied
to this template tells us nothing about the complexity of $\Cover{P_3}$.

\paragraph{Multisorted CSP.}
In a \emph{multisorted CSP}, the template has finitely many domains
$D_1,\dots,D_t$, called \emph{sorts}. Each variable ranges over one
specified sort, and each argument of a relation has a prescribed sort.
Thus a constraint $R(x_1,\dots,x_k)$ with
$R\subseteq D_{i_1}\times\cdots\times D_{i_k}$ requires $x_j$ to
range over $D_{i_j}$ for every $j$. For example, one variable may
represent a dart of $H$ and another a vertex of $H$. The binary relation
\[
 I=\bigl\{(d,v)\in D(H)\times V(H):\iota(d)=v\bigr\}
\]
then specifies that the dart is incident with the vertex.

The finite CSP dichotomy also applies to the multisorted templates
used below. To see this, take the disjoint union of the nonempty sorts
as a single domain and interpret each named relation on the same
product of sorts as before. Each occurrence of a variable already
restricts it to the sort prescribed by that argument. Conversely, in
a single-domain instance, assign each variable the sort required by
its occurrences. If two occurrences require different sorts, return
a fixed unsatisfiable instance using the empty unary relation $U_\emptyset$.
Variables without occurrences can be discarded. Both translations
take linear time.

\paragraph{Hidden variable encoding.}
The idea is to represent an entire allowed tuple by a single variable
and link it to each of its coordinates by a binary constraint.
This is the \emph{hidden variable encoding} of Rossi, Petrie and
Dhar~\cite{rossi-petrie-dhar}, also described by Samaras and
Stergiou~\cite[Section~2.2.2]{samaras-stergiou}.

\begin{lemma}[Reduction to binary relations]\label{lem:binary-encoding}
Every finite multisorted CSP template $\Gamma$ is pp-equivalent to a
finite multisorted template with only unary and binary relations.
For fixed $\Gamma$, the two CSPs reduce to each other in linear time.
\end{lemma}
\begin{proof}
Keep all original sorts and all unary and binary relations.
For each nonempty relation $T\subseteq D_1\times\cdots\times D_k$
of arity $k>2$, where the sorts $D_i$ need not be distinct, introduce
a new sort whose elements are the tuples $t=(t_1,\dots,t_k)$ of $T$.
Replace $T$ by the $k$ binary relations
\[
 P_i=\bigl\{(t,z)\in T\times D_i:t_i=z\bigr\},\qquad i=1,\dots,k.
\]
Thus $P_i$ is the graph of the projection onto the $i$th coordinate.
For each constraint $T(z_1,\dots,z_k)$ introduce a fresh variable $t$
of the new sort and use
\[
 T(z_1,\dots,z_k)\iff
 \exists t\in T,\quad\bigwedge_{i=1}^k P_i(t,z_i).
\]
This gives the forward reduction and a pp-definition of $T$.
If $T$ is empty, replace it by the empty unary relation on its first
sort, obtained by existentially quantifying the remaining arguments.
Applying this unary relation to $z_1$ alone defines $T$.

Conversely, an arbitrary instance of the binary template may use
only some coordinates of $t$ or constrain the same coordinate
several times. For each variable $t$ of a tuple sort $T$, introduce
fresh variables $y_1,\dots,y_k$ and impose $T(y_1,\dots,y_k)$ once.
For each constraint $P_i(t,z)$, identify $y_i$ with $z$.
For example, $P_1(t,z)$ and $P_1(t,z')$ force $z=z'$, whereas
a coordinate unused by the instance can take any value compatible
with the other coordinates in $T$. Thus solutions correspond in
both directions. This also gives a pp-interpretation of the binary
template, since $T(y_1,\dots,y_k)$ defines the tuple sort and
$y_i=z$ defines the coordinate relation on it.

For fixed $\Gamma$ the arities are bounded. To perform all identifications
in linear time, form a graph on the variables with an edge for each
required identification and choose one representative per connected
component. All other steps take constant time per variable or constraint.
\end{proof}

\subsection{Examples of equivalent templates}\label{sec:csp-examples}

We start with a target for which each variable gives the image of
a single vertex. The next examples show how one variable can instead
describe the images of several vertices.

\paragraph{The dipole with three parallel edges.}
Let $D_3$ have vertices $a,b$ as in \cref{fig:dipole-provider}. For a cubic
input graph $G$, give each vertex $u$ a variable $x_u$ with domain $\{a,b\}$ and
require $x_u\ne x_v$ for each edge $uv$. Every solution sends all three
neighbors of each vertex, counted with multiplicity, to the opposite
vertex of $D_3$. By \cref{lem:darts} it extends to a covering projection.
Hence $G$ covers $D_3$ if and only if $G$ is cubic and bipartite.
The corresponding template is that of $2$-coloring,
\[
 \Gamma_{D_3}=\bigl(\{a,b\};R_{\ne}\bigr),\qquad R_{\ne}=\bigl\{(a,b),(b,a)\bigr\}.
\]
\input{dipole-provider}
Thus we can solve $\CSP(\Gamma_{D_3})$ in linear time by testing
whether the constraint graph is bipartite.

Conversely, for each variable $x$ of the input CSP instance, take
a tree of maximum degree three with at least as many leaves as
there are occurrences of $x$. Subdivide each edge once to obtain
the \emph{tree provider} $T_x$
(\cref{fig:dipole-provider}). All original tree vertices must map
to the same vertex of $D_3$, either $a$ or $b$.
Assign a distinct leaf of $T_x$ to each occurrence of $x$.
For each constraint $x\ne y$, join the two corresponding leaves
of $T_x$ and $T_y$ by an edge.
From any partial covering projection to $D_3$, we recover the value
of each variable $x$ as the common image of the original tree vertices
of $T_x$. Each added edge joins leaves with distinct images, so the
recovered values satisfy every constraint.

\input{prism-phases}

\Needspace{6\baselineskip}
\paragraph{The colored triangular prism.}
Write the vertices of the prism $P$ in \cref{fig:prism-phases} as
$(a,b)\in\mathbb Z_2\times\mathbb Z_3$, where $a$ selects the blue
triangle and $b$ is the position on it. The orange matching joins
$(0,b)$ to $(1,b)$.
We first check that each vertex of $G$ has two blue edges and one
orange edge. The blue edges form disjoint cycles.

Choose a starting vertex and a direction on each such cycle
$C=v_0v_1\dots v_{L-1}v_0$.
Once we choose the image $(a,b)$ of $v_0$ and which of its two blue
neighbors is the image of $v_1$, local bijectivity determines the
rest of the cycle. At every step we must continue around the same
triangle. Thus $3\mid L$, and one variable $x_C$ describes the
entire cycle. Its value is a \emph{phase}
\[
 x_C=(a,b,\varepsilon)\in D_P=\mathbb Z_2\times\mathbb Z_3\times\{-1,1\},
 \qquad e_r(x_C)=(a,b+\varepsilon r).
\]
The image of $v_r$ is $e_r(x_C)$.

Write $x\sim y$ if $x$ and $y$ are matched in $P$. The orange edge
$v_rv'_s$ between $C$ and $C'$ in \cref{fig:prism-phases} imposes
$R_{r,s}(x_C,x_{C'})$, where for $z=(a,b,\varepsilon)$ and
$z'=(a',b',\varepsilon')$ we have
\[
 R_{r,s}(z,z')\iff e_r(z)\sim e_s(z')
 \iff a\ne a'\quad\text{and}\quad
 b+\varepsilon r\equiv b'+\varepsilon' s\pmod 3.
\]
Since $a\ne a'$, an orange edge within a single blue cycle rules out
a cover. Thus we may assume $C\ne C'$. Fixing the phase of $C$ leaves
exactly two phases of $C'$ compatible with this edge. The image of $v_r$ determines
the image of $v'_s$, but we can traverse the other triangle in
either direction. Thus each relation $R_{r,s}$ contains
$12\cdot 2=24$ ordered pairs of phases.

Taking both offsets modulo three gives the template
\[
 \Gamma_P=\bigl(D_P;R_{0,0},R_{0,1},R_{0,2},
                R_{1,0},R_{1,1},R_{1,2},
                R_{2,0},R_{2,1},R_{2,2}\bigr)
\]
with twelve phases and nine binary relations.
These matching constraints suffice since the phases already ensure
local bijectivity on the blue edges.

\input{prism-provider}

Conversely, we use a blue cycle $C_x$ as a \emph{phase provider} for
each variable $x$ (see \cref{fig:prism-provider}). The vertex images
repeat every three steps. If $x$ occurs $t\ge1$ times, divide
the $3t$ vertices of $C_x$ into $t$ consecutive blocks of three vertices.
Number the blocks from zero. For occurrence $j$, use vertex
$v_{3j+r}$ in block $j$ if the constraint asks for $e_r$, where $0\le r<3$. Join the
two selected vertices of each constraint by an orange edge. Even two
occurrences of the same variable get distinct vertices. Each vertex
uses at most one orange edge, so we can apply partial completion.

The prism already encodes vertex $3$-coloring. For each vertex $u$ of a graph
$X$ introduce a phase variable $x_u$. For each edge $uv$ introduce a fresh
phase variable $x_{uv}$ and impose
\[
 R_{0,0}(x_u,x_{uv}),\qquad R_{0,1}(x_v,x_{uv}).
\]
The second coordinates of $e_0(x_u)$ and $e_0(x_v)$ must differ since
$e_0(x_{uv})$ and $e_1(x_{uv})$ are consecutive on a triangle.
Conversely, start all vertex phases at their prescribed colors on
one triangle. On the other triangle start each edge phase at the
color of $u$ and proceed to the color of $v$. Thus $\CSP(\Gamma_P)$
is $\NP$-complete, and consequently so is $\Cover{P}$.

\input{phase-lengths}

\paragraph{Two cycle lengths.}
Consider a blue $4$-cycle $C_0$ and a blue $6$-cycle $C_1$ joined by an orange
matching, as in \cref{fig:phase-lengths}.
The target $H$ has one refinement class. As for the prism, a phase
$z=(a,b,\varepsilon)$ chooses a target cycle $C_a$, a starting position
$b$ and a direction $\varepsilon$, giving $2\cdot4+2\cdot6=20$ phases.
In general, the index $a$ distinguishes cycles even when they have the same length,
since their vertices may have different matching partners.
The matching constraints are the same as before, with offsets taken
modulo $\operatorname{lcm}(4,6)=12$.

The length $L$ of a blue cycle in $G$ now restricts its phase.
Writing $\ell(z)=|C_a|$ for the length of the chosen cycle, define
\[
 U_d=\bigl\{z:\ell(z)\mid d\bigr\},\qquad d\mid12.
\]
We impose $U_{\gcd(L,12)}(x_C)$, since the traversal closes precisely
when the chosen phase $z$ satisfies $\ell(z)\mid L$. For instance, an $8$-cycle can only wind twice
around the $4$-cycle, whereas a $12$-cycle can wind three times around
the $4$-cycle or twice around the $6$-cycle.
Thus the template is
\[
 \Gamma_H=\bigl(D_H;(U_d)_{d\mid 12},(R_{r,s})_{0\le r,s<12}\bigr),
 \qquad
 D_H=\bigl\{(a,b,\varepsilon):a\in\{0,1\},\
 b\in\mathbb Z_{|C_a|},\ \varepsilon\in\{-1,1\}\bigr\}.
\]

In the reverse direction, intersect unary restrictions by taking
the gcd of their indices.
A cycle of length $d+12t$ realizes $U_d$ and supplies $t$ disjoint
blocks of twelve vertices for the matching constraints.

The reduction from vertex $3$-coloring for the prism also proves
$\NP$-completeness here if we impose $U_6(x_{uv})$ on each edge
variable and replace $R_{0,1}$ by $R_{0,2}$. Indeed, joining positions
at distance two on the $6$-cycle gives two disjoint triangles on
$\{0,2,4\}$ and $\{1,3,5\}$.

\input{projection-example}

\paragraph{An edge variable for $K_{3,3}$.}
Return to the colored $K_{3,3}$ of \cref{sec:k33}. Here the variable
for an edge records both endpoint images, in red--green order.
Its domain is $V_A\times V_B$.
At a red vertex the three incident
edge variables must satisfy the ternary relation
\[
 T_A\bigl((x_1,y_1),(x_2,y_2),(x_3,y_3)\bigr)
 \iff x_1=x_2=x_3\ \text{and}\ \ms{y_1,y_2,y_3}=\ms{b_1,b_2,b_3}.
\]
At a green vertex impose the symmetric relation $T_B$ with the roles
of the coordinates exchanged. Thus the template is
\[
 \Gamma_{K_{3,3}}=\bigl(V_A\times V_B;T_A,T_B\bigr).
\]
Together these constraints say exactly
that the edge variables agree on the image of each vertex and that
its neighbors map bijectively to the neighbors of that image.
Since $\Cover{K_{3,3}}$ is $\NP$-complete by \cref{prop:k33},
this reduction shows that $\CSP(\Gamma_{K_{3,3}})$ is $\NP$-complete as well.

\input{k33-provider}

Conversely, for a variable with $s$ occurrences, use the equality
wire $W_s$ as its provider. Each occurrence gets an ordered pair of
leaves, one red and one green, whose images give the two coordinates
of the variable value, as shown in \cref{fig:k33-provider}.
For each $T_A$ constraint identify the red leaves of the three
corresponding outputs into a single vertex. Its three neighbors
must have distinct green images. For $T_B$ identify the green leaves
instead. Leave the opposite leaf of each output free. By \cref{lem:wire}
every allowed pair can be repeated on all outputs, so this construction
realizes arbitrary instances, including repeated arguments. We will
convert these ternary relations into binary ones at the end of
\cref{sec:template}.

%% file: projection-example.tex
\input{projection-provider}

\paragraph{A $(2,1)$-projection.}
Consider the target $H$ in \cref{fig:projection-provider}.
The red vertices $V_A=\mathbb Z_4$ form a directed blue cycle in
the order $0,1,2,3$, and the green vertices $V_B=\{b_0,b_1\}$ are
joined by an orange matching edge. Each red vertex has one green
neighbor and each green vertex has two red neighbors. Thus the gray
edges define a two-to-one map
\[
 p\colon V_A\to V_B,\qquad p(0)=p(1)=b_0,\qquad p(2)=p(3)=b_1.
\]
The two vertices in each fiber of $p$ are \emph{siblings}.
The \emph{sibling involution} $\tau=(0\;1)(2\;3)$ exchanges them.

Suppose that $u\in V_B^G$ has red neighbors $v,w$. In any cover $f$,
the image of $v$ alone determines $f(u)=p(f(v))$. Local bijectivity
at $u$ then forces $f(w)=\tau(f(v))$. Thus we need
no separate variable for $u$, but we must impose a sibling constraint
on its two red neighbors.

Each blue cycle $C$ in $G$ must have length divisible by four.
Its phase $x_C\in\mathbb Z_4$ is the image of its starting vertex,
since the direction is fixed. Write $e_r(x)=x+r$ modulo four.
Define the sibling and matching relations, respectively, by
\[
 S_{r,s}(x,y)\iff e_s(y)=\tau(e_r(x)),
 \qquad R_{r,s}(x,y)\iff p(e_r(x))\ne p(e_s(y)).
\]
Here disequality suffices because the matching consists of a single edge.
Thus the template is
\[
 \Gamma_H=\bigl(\mathbb Z_4;(S_{r,s})_{0\le r,s<4},
                         (R_{r,s})_{0\le r,s<4}\bigr).
\]
At each green vertex impose $S_{r,s}$ on the phases of the cycles
containing its red neighbors at offsets $r,s$. For each orange edge,
choose one red neighbor of each endpoint and impose $R_{r,s}$ at
their offsets. The sibling constraints make the choice immaterial.

Conversely, for a variable with $t\ge1$ occurrences take a directed
cycle of length $4t$ and use a separate block of four vertices for each
occurrence. To realize $S_{r,s}$, join the two selected vertices to
a common fresh green vertex. To realize $R_{r,s}$, join them to
distinct fresh green vertices connected by an orange edge.
In both cases the green images are forced by $p$, and every resulting partial
cover extends by the Partial Completion Lemma~\ref{lem:completion}.

We can solve $\CSP(\Gamma_H)$ in linear time. Encode each phase by
two Boolean variables $(i,j)$ using the Gray code
\[
 0\mapsto 00,\qquad 1\mapsto 01,\qquad
 2\mapsto 11,\qquad 3\mapsto 10.
\]
One step around the directed cycle sends $(i,j)$ to $(j,\neg i)$,
the sibling involution sends $(i,j)$ to $(i,\neg j)$, and the
projection sends $(i,j)$ to $b_i$. Thus each coordinate of $e_r(x)$
is a Boolean variable or its negation. Each sibling constraint
$S_{r,s}$ gives two Boolean equalities or disequalities, and each
matching constraint $R_{r,s}$ gives one. In each component of the
constraint graph, choose either value for one Boolean variable and
propagate the forced values by graph traversal, rejecting if a
conflict arises. Hence $\Cover{H}$ is also solvable in linear time.

%% file: residual-types.tex
\input{external-types}

\subsection{Edge relations in residual targets}\label{sec:residual-types}

We now examine which edge types of a residual target $H$ supply
providers on their own. Fix $\rho=\{\alpha,\bar\alpha\}$ with
multiplicities $p\ge q$. By \cref{sec:edge-types}, if $p\ge3$, then
$p=q$ and $\rho$ is functional. This leaves four possibilities:
\[
 (1,1),\qquad (2,1),\qquad (2,2),\qquad
 (k,k)\ \text{functional for } k\ge3.
\]
Counting edges from both sides shows that a balanced type joins
classes of equal size. A $(2,1)$ type is always external, with twice
as many vertices on the degree-one side as on the degree-two side.
For internal relations we distinguish undirected and directed
edges. For instance, an internal $(1,1)$ type gives a perfect matching
in the undirected case and a permutation in the directed case.

\paragraph{External relations.}
For $A\ne B$, the subgraph $H_\rho$ is bipartite. If the edges are
directed, they all point from one class to the other. The following
descriptions apply in either direction (\cref{fig:external-types}).

\begin{description}
\item[$(1,1)$ matching.] The matching defines a bijection
$\sigma\colon V_A\to V_B$. The image of either endpoint determines
the other. We will use selected matchings to merge classes in
\cref{sec:matching-contraction}.

\item[$(2,1)$ projection.] As in \cref{fig:projection-provider}, let
$A$ be the class of leaves and $B$ the class of centers of the
two-edge stars. Then $|V_A|=2|V_B|$. Sending each leaf to its unique
neighbor defines a two-to-one map $p\colon V_A\to V_B$. Thus the
images of vertices in $A$ determine those in $B$, and the two leaves
at each center must map to siblings.

\item[$(2,2)$ cycles.] The edges form a $2$-factor on $V_A\cup V_B$,
that is, a union of disjoint cycles covering all these vertices.
Each cycle has even length, possibly two for a pair of parallel
edges. If the edges are directed, their orientations alternate
along each cycle. These cycles give phase providers.

\item[$(k,k)$ functional, $k\ge3$.] Again we have a bijection
$\sigma\colon V_A\to V_B$, now with $k$ parallel edges joining
each $a$ to $\sigma(a)$. This gives a tree provider for either class.
For instance, take a tree of maximum degree three with original vertices
in class $A$ and subdivide each edge once with a vertex in class $B$.
Along each subdivided edge we apply $\sigma$ and then $\sigma^{-1}$,
so all original vertices have the same image.
\end{description}

\paragraph{Internal undirected relations.}
The two dart types coincide. Thus $(k,k)$ means that each vertex of
$V_A$ has degree $k$ in $H_\rho$ (\cref{fig:internal-types}).

\input{internal-types}

\begin{description}
\item[$k=1$.] A perfect matching within $V_A$ defines a fixed-point-free
involution. In particular, $|V_A|$ is even.
\item[$k=2$.] We again have a $2$-factor. Now cycles of any length
are possible, including a loop or a pair of parallel edges.
\item[$k\ge3$.] The unique neighbor map is an involution. Each
transposition gives two vertices joined by $k$ parallel edges.
A fixed point is possible only for even $k$ and gives a vertex
with $k/2$ loops. The same subdivided trees work as in the external
case, since applying the involution twice returns to the starting vertex.
\end{description}

\paragraph{Internal directed relations.}
Each vertex now has $k$ outgoing and $k$ incoming edges
(\cref{fig:directed-types}).
For $k=1$ or $k\ge3$, there is a permutation $\sigma\colon V_A\to V_A$
such that all $k$ outgoing edges of each $a\in V_A$ lead to $\sigma(a)$.
A fixed point gives $k$ directed loops. For $k=1$ the directed cycles
of $\sigma$ give phase providers, as in \cref{fig:projection-provider}.

For $k\ge3$ we construct a tree provider by replacing each edge $uv$
of a tree of maximum degree three by $u\to w\leftarrow v$, where $w$
is a new subdivision vertex. In every partial covering projection $f$,
we have $\sigma(f(u))=f(w)=\sigma(f(v))$. Since $\sigma$ is injective,
$f(u)=f(v)$ regardless of the length of the cycle of $\sigma$ containing
$f(u)$. Thus all original tree vertices have the same image.

\input{directed-types}

For $k=2$, each vertex has two incoming and two outgoing edges.
Fiala, Gardelle, Kratochv\'il and Proskurowski~\cite{fgkp-digraphs}
studied the complexity of covers and partial covers of such digraphs.

Such a digraph may contain many overlapping directed cycles. For example,
the middle graph in \cref{fig:directed-types} has three directed
$2$-cycles and two directed $3$-cycles. Yet the edges of $H_\rho$
decompose uniquely into \emph{alternating cycles} of even length.
Indeed, after traversing an edge forwards, we must traverse the other
incoming edge backwards. We must then traverse the other outgoing
edge forwards. This pairs the two incoming darts and the two outgoing
darts at each vertex, so every edge belongs to exactly one such cycle.
The length is even because the two directions of traversal alternate
around the cycle. An alternating cycle may visit the same vertex twice,
once using both incoming edges and once using both outgoing edges.
For example, the single alternating cycle of the triangle in
\cref{fig:directed-types} visits each vertex twice.

To display these cycles separately, split each $a\in V_A$ into an
outgoing copy $a^+$ and an incoming copy $a^-$
(\cref{fig:alternating-cycles}). Replacing each directed edge $ab$
by $a^+b^-$ turns the alternating cycles into disjoint cycles of an
external $(2,2)$ type. We use one phase variable per alternating cycle
in the input graph. The matching between $a^+$ and $a^-$ records which
two copies must represent the same original vertex of $H$.

\input{alternating-cycles}

%% file: normalization.tex
\subsection{Normalization by contracting matchings}\label{sec:matching-contraction}

An external matching determines the image of either endpoint from
the image of the other. We use this observation to merge classes
before choosing providers. We make all choices in the target $H$
and apply them to any input $G$ with the same profile. The construction also works
for targets satisfying (U) or (B).

Form a multigraph on the classes of $H$ with one edge for each
external $(1,1)$ type. Choose a maximal spanning forest. Consider a tree
of this forest on classes $A_1,\dots,A_r$. Label the vertices of each
$A_i$ as $a_1^i,\dots,a_n^i$ so that each selected matching between
$A_i$ and $A_j$ matches $a_t^i$ with $a_t^j$ for every $t$.
For each $t$, contract the resulting tree copy to a vertex
$x_t=(a_t^1,\dots,a_t^r)$ of a new class $X$
(\cref{fig:matching-contraction}). Give each such class $X$ its own
vertex color, using the same color in both graphs.

\input{matching-contraction}

Assign a distinct new color to each remaining edge type $\rho$ and
give every edge of that type the assigned color. We record this
assignment so that when we expand the contracted graph, we can recover
the original edge relation from the color of each edge. We keep all
existing directions and consider three cases.
\begin{enumerate}
\item \emph{External between $A_i$ and a class $B$ outside the tree.}
The relation remains external. An edge between $a_s^i$ and $b\in V_B$
now joins $x_s$ to the vertex containing $b$ in the contraction of
the tree of $B$. The two endpoint classes still distinguish the two
ends of the edge.
\item \emph{Internal to $A_i$.}
An edge between $a_s^i$ and $a_t^i$ becomes an edge between $x_s$
and $x_t$ internal to $X$. Both ends belong to the same original
class $A_i$, so an undirected edge stays undirected.
\item \emph{External between $A_i$ and $A_j$ in the same tree.}
The relation becomes internal to $X$ and directed. If it was
undirected, take $i<j$ and replace each edge $a_s^i a_t^j$ by
$x_s\to x_t$.
\end{enumerate}

In the third case, both ends now lie in $X$, so their classes no
longer distinguish them. The direction records which end came from
$A_i$ and which from $A_j$, even when $s=t$. Without it, the red
matching in \cref{fig:matching-contraction} would become an undirected
$2$-factor. We must rule out reversing the triangle $x_1x_2x_3$,
which would map the matching edge $a_1b_2$ to the nonedge $a_1b_3$.

With this orientation, an unchosen external matching becomes a permutation
of $V_X$. An external $(2,2)$ relation becomes an internal
$2$-in $2$-out relation, and a functional external $(k,k)$ relation
becomes $k$ parallel copies of a permutation of $V_X$.
A $(2,1)$ type cannot become internal since its classes have different sizes.

\begin{lemma}[Matching contraction]\label{lem:matching-contraction}
Let $H$ be a connected colored multigraph of minimum degree at least
three. Contracting a maximal spanning forest of external matchings
as above yields a graph $H'$ with the following properties:
\begin{enumerate}
\item $H'$ is connected, has minimum degree at least three, and has no
external matchings.
\item Each of (U) and (B) holds for $H'$ if and only if it holds for $H$.
\item For every $G$ with the same profile as $H$, the corresponding
contraction $G'$ has the same profile as $H'$, and
\[
 G\covers H\quad\Longleftrightarrow\quad G'\covers H'.
\]
\end{enumerate}
For fixed $H$, contraction and expansion take linear time.
\end{lemma}
\begin{proof}
Contracting a tree on $r$ vertices removes $r-1$ edges, so
\[
 \deg_{H'}(x_t)=\sum_{i=1}^r\deg_{H}(a_t^i)-2(r-1)\ge r+2\ge3.
\]
By maximality of the forest, every unchosen external matching has
both classes in the same tree and thus becomes internal.

For each surviving dart type, contraction relabels its starting and
terminal classes by bijections. Hence it preserves both the number
of darts of that type at each vertex and the number of distinct
neighbors they reach. Since the contracted matchings satisfy neither
(U) nor (B), both conditions are unchanged.

If $G$ and $H$ have the same profile, the counts of each surviving
dart type agree at corresponding classes. Thus in $G'$ and $H'$ the new
vertex color classes are already stable and have identical degree
refinement matrices.

A covering projection from $G$ to $H$ maps each tree copy
isomorphically to a tree copy and hence induces a covering projection
from $G'$ to $H'$. Conversely, expand each vertex into its tree and
reattach each dart at the vertex specified by its type. A covering
projection from $G'$ to $H'$ then lifts by mapping corresponding
vertices of the trees to one another. For fixed $H$ the trees have
bounded size and each dart takes constant time to process.
\end{proof}

\subsection{Provider classes and projection chains}\label{sec:providers}

By \cref{lem:matching-contraction}, we may now assume that $G$ and $H$
have no external matchings. Our goal is to express the image of every vertex
of $G$ in terms of CSP variables. In the prism example one variable describes
a whole cycle. In \cref{fig:projection-provider} even the images of the
green vertices are determined by variables for the red cycles.
We now show how to find such a representation for every class.

\paragraph{Natural providers.}
Call $A$ a \emph{provider class} if we select a provider that directly
determines the image of each vertex of $V_A^G$. A provider can serve
several classes, and a class may initially have several providers.
At each class we partition the dart types used by providers into
\emph{groups}. A group specifies which darts at each vertex are
used together.
For example, the prism uses the two blue darts at each vertex as
one group, leaving the orange dart for a constraint.

We first take all \emph{natural providers}, each supplied by a single
edge type.
\begin{description}
\item[Tree providers.] For a functional type of multiplicity at least
three, take a separate group for each distinct dart type. Each group
gives a tree provider for its starting class. For an internal edge
type at $A$, the entire tree lies in $A$. An external edge type
between $A$ and $B$ provides trees for both classes. One tree has
its original vertices in $A$ and the other in $B$.
\item[Phase providers.] Take every $(2,2)$ type and every internal
directed $(1,1)$ type. For the former, the two darts of each dart
type form a group. For the latter, the incoming and outgoing darts
form one group. An external $(2,2)$ relation gives a single phase
provider for both $A$ and $B$, since each cycle alternates between
the two classes. In the internal directed $(2,2)$ case the incoming
and outgoing groups give the two copies in \cref{fig:alternating-cycles}.
\item[Equality wires.] For every type satisfying (U) or (B), take
a group for each distinct dart type, including the side of smaller
multiplicity. A variable for an edge records both endpoint images.
At each end the corresponding coordinate gives the vertex image.
\end{description}
Only internal undirected matchings and $(2,1)$ projections do not give
natural providers.

\paragraph{The projection digraph.}
We construct a directed multigraph $D$ on the classes of $H$ with
one arc $A\xrightarrow{p}B$ for each $(2,1)$ projection
$p\colon V_A\to V_B$. For each $b\in V_B$, the two vertices of
$p^{-1}(b)$ are called \emph{siblings}. Let $\tau_p$ denote the
involution on $V_A$ that exchanges siblings.
Since $|V_B|=|V_A|/2$, the digraph is acyclic. Every class is reachable
from a source. Thus it suffices to find a provider for every source,
since the projections along these paths determine the images of
vertices in all other classes.

\paragraph{Sources without a natural provider.}
Let $A$ be such a source. Every incident edge type is either an internal
undirected matching or a $(2,1)$ projection from $A$. Each contributes just
one dart at each vertex of $V_A$. Since $H$ has minimum degree three,
at least three such edge types are incident with $A$. Choose any two
distinct incident edge types and combine them into a single phase
provider. The two darts at
each vertex of $V_A$ form one group. For each chosen projection
$p\colon V_A\to V_B$, the two darts from each $b\in V_B$ to its
preimages under $p$ form another group.

\input{source-providers}

In each case the chosen edges form a $2$-factor on the participating
groups (\cref{fig:source-providers}).
\begin{description}
\item[Two matchings.] The two matchings form even cycles in $A$,
since the edges of each cycle alternate between the two matchings.
\item[One matching and one projection $A\to B$.] The class pattern
$A,A,B$ repeats around each cycle, so its length is divisible by three.
Each visit to $B$ takes us from one sibling to
the other.
\item[Two projections $A\to B$ and $A\to C$.] The class pattern
$A,B,A,C$ repeats around each cycle, so its length is divisible by four.
If $B=C$, the vertices of this class have degree four
in the union. We use separate copies $B_1,B_2$ for the two groups
at $B$ and obtain the pattern $A,B_1,A,B_2$
(\cref{fig:shared-parent}).
\end{description}
The choices of phase providers for different sources in $D$ are
independent. Two sources cannot choose
the same projection, since only its tail can choose it. They may
choose projections into the same class, which then receives a
separate group for each projection.

\input{shared-parent}
\input{projection-chains}

\paragraph{Hidden classes and projection chains.}
All sources now have providers. Call the classes without a provider
\emph{hidden}. Run a breadth-first search in $D$ starting simultaneously
at all provider classes. If we first reach a hidden class $B$ along
the arc $A\xrightarrow{p}B$, we call $p$ the \emph{helper} of $B$.
These projections form a forest rooted at provider classes.

Consider the unique path in this forest to a hidden class $A_k$,
\[
 A_0\xrightarrow{p_1}A_1\xrightarrow{p_2}\cdots
       \xrightarrow{p_k}A_k.
\]
Each corresponding map $p_i^G\colon V_{A_{i-1}}^G\to V_{A_i}^G$
has two preimages per vertex. Choose one of them at each vertex,
giving a right inverse $g_i$ of $p_i^G$. Thus
$g=g_1\circ\cdots\circ g_k$ selects a representative in $V_{A_0}^G$
for each $u\in V_{A_k}^G$ (\cref{fig:projection-chains}).
In every covering projection $f$, the
image $f(u)$ is determined by the image $f(g(u))$ of its representative:
\[
 f(u)=(p_k\circ\cdots\circ p_1\circ f\circ g_1\circ\cdots\circ g_k)(u)
     =(p_k\circ\cdots\circ p_1)\bigl(f(g(u))\bigr).
\]
Indeed, $f(p_i^G(v))=p_i(f(v))$ at each step.

\paragraph{Splitting classes.}
Our goal is for each class to have exactly one provider or to be
hidden and determined by a projection chain from a class with exactly
one provider. A single provider may still serve several classes.
For example, the cycles of an external $(2,2)$ relation give a phase
provider for both endpoint classes.

We split classes because different providers may assign different
images to the same vertex. Splitting is the opposite of matching
contraction in that it replaces one class by a tree of classes joined
by matchings. For a class $A$ with $r\ge1$ groups, the new tree has
classes $A_1,\dots,A_r$, one for each group. We may choose the tree to be
a path. Label the vertices of $A$ as $a_1,\dots,a_n$. Each class
$A_i$ contains copies $a_1^i,\dots,a_n^i$ of these vertices.
For each tree edge $A_iA_j$, introduce a matching of a distinct new
edge type joining $a_t^i$ to $a_t^j$ for every $t$. These matchings enforce
agreement among the providers. Leave hidden classes unchanged.

Reattach each original dart at $a_t$ to $a_t^i$ if its type belongs
to the group assigned to $A_i$. Reattach all remaining darts at $a_t$
to $a_t^1$.
Apply this rule independently at both ends of each edge,
keeping its color and direction. Thus an internal edge of $A$ becomes
external if its two darts are assigned to different copies of $A$
(\cref{fig:alternating-cycles}). The same rule separates the two
projections in \cref{fig:shared-parent}.

Give each class $A_i$ its own vertex color and use the same trees,
colors and assignments of dart types in $G$ and $H$.

\begin{lemma}[Splitting classes]\label{lem:splitting-classes}
Let $H$ be a connected colored multigraph of minimum degree at least
three with no external matchings. The construction above yields a
graph $H'$ with the following properties:
\begin{enumerate}
\item Each class of $H'$ either has exactly one provider or is hidden
and determined by a chain of helper projections from a class with
exactly one provider. A provider may serve several classes.
\item The only edge types outside the selected providers are internal
undirected matchings, $(2,1)$ projections outside the selected
$2$-factors, and the external matchings added by splitting.
\item For every $G$ with the same profile as $H$, the corresponding
split graph $G'$ has the same profile as $H'$, and
\[
 G\covers H\quad\Longleftrightarrow\quad G'\covers H'.
\]
\end{enumerate}
For fixed $H$, splitting and its reversal take linear time.
\end{lemma}
\begin{proof}
Every source of $D$ has a provider, so the search reaches every
hidden class. After splitting, each nonhidden class has exactly one
group and hence exactly one provider.
Each helper chain starting at a class $A$ now starts at $A_1$.

Every original type except an internal undirected matching or a
$(2,1)$ projection gives a natural provider. Some of these matchings
and projections are used in additional $2$-factors. Splitting adds
only the matchings between copies.

Corresponding classes in $G'$ and $H'$ have identical dart counts,
so their profiles agree. Contracting the added matchings recovers
$G$ and $H$, respectively. The covering equivalence and the linear-time
bound therefore follow from the proof of \cref{lem:matching-contraction}.
\end{proof}

From now on, we write $G$ and $H$ for the normalized graphs obtained
after matching contraction and class splitting. We keep track of the
matchings added by splitting so that we can undo this last step in
\cref{sec:instance-to-graph}.

%% file: providers.tex
\subsection{Providers and representation maps}\label{sec:representation}

In the dipole example, the variable $x_u$ gives the image of a vertex
$u\in V(G)$ directly. In the prism example, one variable $x_C$
describes a whole cycle $C$ in $G$, and we recover the image of its
vertex $v_r$ by evaluating $e_r(x_C)$.
In both cases we can write
\[
 f(u)=\psi(x),
\]
where $x$ is a CSP variable and $\psi$ tells us how to recover the
image of $u$ from the value of $x$. We now describe the variables,
their domains and these maps for all providers.

For each class $A$ of $H$ with vertex set $V_A$, we specify
a finite domain $D_A$ and a finite set $\mathcal R_A$ of
\emph{representation maps} $\psi\colon D_A\to V_A$.
Each distinct domain $D_A$ is a sort of the CSP template.
Several classes may share the same sort.

\paragraph{Tree providers.}
For a tree provider in class $A$, put
\[
 D_A=V_A,\qquad \mathcal R_A=\{\eta_A\},\qquad \eta_A(a)=a.
\]
Each $u\in V_A^G$ has its own variable $x_u$, so $f(u)=\eta_A(x_u)=x_u$.
An external functional type between $A$ and $B$ gives separate
domains $D_A=V_A$ and $D_B=V_B$ with identity representation maps
$\eta_A$ and $\eta_B$, respectively.

\paragraph{Phase providers.}
Let $F$ be a selected $2$-factor of $H$ and let $F^G$ denote the
corresponding $2$-factor of $G$. We use one variable $x_C$ for each
cycle $C$ of $F^G$. Once we choose the image of the first dart of a
traversal of $C$, local bijectivity forces every subsequent dart.
To give all these variables the same domain, we first explain how to
choose comparable starting darts on different cycles.

For a dart $d$ of $F$, let $\operatorname{rot}(d)$ be the other dart
of $F$ incident with $\iota(d)$. Both pairing and rotation are
involutions. Their composition
\[
 W(d)=\operatorname{rot}(\bar d)
\]
moves one step along the cycle (\cref{fig:dart-step}, left). This definition
also works for a loop and for a cycle of two parallel edges.

\input{dart-step}

The dart type of $d$ determines the dart type of $W(d)$.
Indeed, pairing takes a dart of type $\alpha$ to one of type
$\bar\alpha$. Rotation exchanges the two darts at a vertex, and the
multiset of their types is the same at every vertex of its class.
Thus both involutions act on dart types, and $W$ induces a permutation
of the dart types of $F$.
For example, with one matching in $A$ and one projection to $B$,
a traversal leaves $A$ along the matching, leaves $A$ along the
projection and then leaves $B$ for the other sibling
(\cref{fig:dart-step}, right).

All cycles of $F$ and $F^G$ follow the same periodic sequence of
dart types up to the choice of starting point and direction.
Indeed, the edge types of $F$ connect its classes, so starting at any
dart we can reach every dart type by pairing and rotating. Both
operations stay on the same cycle and biject the darts of one type
with those of the resulting type. Thus every cycle contains every
dart type, and all dart types occur equally often in $F$.

Choose any dart type $\alpha$ of $F$ as the \emph{anchor} and start
each cycle with a dart of type $\alpha$. The \emph{phase domain} is
$P_F=D_\alpha(F)$. For every class $A$ on $F$, put $D_A=P_F$.
For a phase $z\in P_F$, let $\ell(z)$ be the length of its cycle,
that is, the least positive integer $L$ with $W^L(z)=z$. Put
\[
 M_F=\operatorname{lcm}\bigl\{\ell(z):z\in P_F\bigr\}.
\]

At offset $r$, let $\alpha_r$ be the type of $W^r(z)$ and $A_r$ its
starting class. Both are independent of $z\in P_F$. The \emph{period of
the dart types} is the least positive integer $m_F$ with $\alpha_{m_F}=\alpha$.
The \emph{shift} $\sigma_F=W^{m_F}$ is the permutation of $P_F$ that
advances a phase to the next occurrence of the anchor dart type.

\begin{lemma}\label{lem:dart-type-period}
For every phase provider $F$, we have $m_F\le 4$ and
\[
 m_F\mid\ell(z)\mid M_F,\qquad \forall z\in P_F.
\]
The orbit of each $z\in P_F$ under $\sigma_F$ has length $\ell(z)/m_F$.
\end{lemma}
\begin{proof}
Consider the phase providers of \cref{sec:providers}.
For a single internal undirected $2$-regular edge type, all darts
have the same type. For an internal directed $(1,1)$ relation, a
traversal uses only outgoing darts or only incoming darts. Thus $m_F=1$
in both cases.

For an external $(2,2)$ relation, the two dart types alternate.
This also applies to an internal directed $(2,2)$ relation after
splitting. Two matchings likewise alternate, so all three cases give
$m_F=2$. A matching contributes one step and a projection contributes
two consecutive steps, one in each direction. Thus a matching and a
projection give $m_F=3$, and two distinct projections give $m_F=4$.

Since $W$ permutes the dart types, the traversal returns to the
anchor type exactly at multiples of $m_F$. In particular, $m_F$ divides
$\ell(z)$, which divides $M_F$ by definition. Since
$\sigma_F^j(z)=W^{jm_F}(z)$, the first return to $z$ occurs after
$\ell(z)/m_F$ shifts.
\end{proof}

The representation maps are
\[
 e_r\colon P_F\to V_{A_r},\qquad e_r(z)=\iota(W^r(z)),\qquad
 \mathcal R_A=\bigl\{e_r:0\le r<M_F,\ A_r=A\bigr\}.
\]
Writing $r=jm_F+s$, where $0\le s<m_F$, we have
\[
 e_{jm_F+s}=e_s\circ\sigma_F^j.
\]
Thus every representation map is a composition of a power of the
shift and one of the first $m_F\le 4$ representation maps.
Since $\ell(z)\mid M_F$, we have $W^{M_F}(z)=z$ for every $z\in P_F$.
Hence $e_{r+M_F}=e_r$, so it suffices to consider offsets modulo $M_F$.

For a cycle $C=v_0\dots v_{L-1}v_0$
of $F^G$ traversed from the anchor, the phase $x_C$ is the image
of the first dart, and $f(v_r)=e_r(x_C)$.
A phase $z$ is possible on $C$ precisely when $W^L(z)=z$, or
equivalently $\ell(z)\mid L$.

\input{phase-count}

\paragraph{Sibling phases.}
Fix an arbitrary offset $0\le r<M_F$.
How many phases visit a given vertex $v\in V_{A_r}$ at offset $r$?
There are two ways to traverse the cycle through $v$. Once we choose
a direction, walking back $r$ steps determines the starting dart.
The question is whether both directions give a dart of the anchor type.

Take a phase that visits $v$ at offset $r$. Such a phase exists since
$W^r$ maps $P_F$ onto $D_{\alpha_r}(F)$. Its traversal leaves $v$ along
a dart of type $\alpha_r$. Reflect the traversal about offset $r$,
keeping $v$ fixed and reversing the direction. We now leave $v$ along
the edge by which we arrived, so the new dart has type $\bar\alpha_{r-1}$.
Here we take indices modulo $m_F$.

Since $W$ permutes the dart types, the type at any one offset determines
the entire pattern, both forwards and backwards. Thus the reflected
traversal starts with the anchor type if and only if the pattern is
symmetric about offset $r$, that is, if and only if
\[
 \alpha_r=\bar\alpha_{r-1}.
\]
This test is independent of $v$. Hence $e_r$ is uniformly two-to-one
in the symmetric case and bijective otherwise.

For example, the pattern in \cref{fig:phase-count} repeats
$\alpha,\beta,\bar\beta$. At offset $1$ the two departures from $v$
have types $\beta$ and $\alpha$, so only one direction is possible.
At offset $2$ both departures from $w$ have type $\bar\beta$, so
both directions are possible.

When $e_r$ is two-to-one, we call the two phases related by this
reflection \emph{siblings at offset $r$}.

For a $(2,1)$ projection $p\colon V_A\to V_B$, siblings are vertices
of $A$ with a common neighbor in $B$. Here the two-to-one map
$e_r\colon P_F\to V_{A_r}$ goes from phases to vertices. Such a map
can arise even when all refinement classes have the same size and
$H$ has no $(2,1)$ edge type.

\input{prism-siblings}

For example, the triangular prism $P$ has a single refinement class
of six vertices, but its blue triangles give twelve phases.
In \cref{fig:prism-siblings}, the phase $z=(0,0,+1)$ starts at $(0,0)$
and its sibling at offset $1$ starts at $(0,2)$. Both reach $(0,1)$
after one step. In general, since $e_r(a,b,\varepsilon)=(a,b+\varepsilon r)$,
reversing the direction while keeping the vertex at offset $r$ fixed
gives the sibling involution
\[
 \tau_r(a,b,\varepsilon)=(a,b+2r\varepsilon,-\varepsilon),
\]
where the second coordinate is taken modulo three.

For any phase provider with $e_r$ uniformly two-to-one, we obtain the
sibling of $z$ by advancing $r$ steps, exchanging the two darts at the
vertex reached and walking back $r$ steps. Both darts have type
$\alpha_r$, so we return to an anchor dart. Thus
\[
 \tau_r=W^{-r}\circ\operatorname{rot}\circ W^r.
\]
Every step forward from offset $r$ in one traversal is a step backward
in the other. Hence offset $i$ of $\tau_r(z)$ corresponds to offset
$2r-i$ of $z$. In particular,
with offsets taken modulo $M_F$, we have
\[
 e_0(\tau_r(z))=e_{2r}(z),\qquad e_1(\tau_r(z))=e_{2r-1}(z).
\]

\paragraph{Equality wire providers.}
For each edge type $\rho=\{\alpha,\bar\alpha\}$ satisfying (U) or (B),
choose $\alpha$ such that every vertex of its starting class is
incident with at least three darts of type $\alpha$.
Suppose it goes from $A$ to $B$. As in the $K_{3,3}$ example, one
variable $x_e$ records the ordered pair of endpoint images of each
edge $e$ of this type. Order the ends according to $\alpha$, choosing
an arbitrary order for each edge if $\alpha=\bar\alpha$. The two
classes share the domain
\[
 D_A=D_B=R_\alpha,\qquad
 \pi_1(a,b)=a,\qquad \pi_2(a,b)=b.
\]
For distinct endpoint classes we have $\mathcal R_A=\{\pi_1\}$ and
$\mathcal R_B=\{\pi_2\}$. If both ends belong to the same class,
both maps are available there. The star constraints in
\cref{sec:template} ensure that all incident edges give the same
image at a vertex.

\paragraph{Hidden classes.}
A hidden class $A_k$ needs no new variables. Consider its helper
chain
\[
 A_0\xrightarrow{p_1}A_1\xrightarrow{p_2}\cdots\xrightarrow{p_k}A_k.
\]
For each $\psi\in\mathcal R_{A_0}$, define
\[
 \psi_0=\psi,\qquad \psi_i=p_i\circ\psi_{i-1},\qquad 1\le i\le k.
\]
Then
\[
 D_{A_k}=D_{A_0},\qquad
 \mathcal R_{A_k}=\bigl\{\psi_k:\psi\in\mathcal R_{A_0}\bigr\}.
\]
If $u$ has representative $g(u)$ with image $\psi(x)$, then
$f(u)=\psi_k(x)$ by \cref{sec:providers}.
For instance, if $g(u)$ is at offset $r$ on a cycle $C$, then
$\psi=e_r$ and
\[
 \psi_k=p_k\circ\cdots\circ p_1\circ\psi
       =p_k\circ\cdots\circ p_1\circ e_r.
\]
Thus $f(u)=\psi_k(x_C)$.

\begin{lemma}\label{lem:representation-onto}
Every representation map $\psi\colon D_A\to V_A$ is surjective.
\end{lemma}
\begin{proof}
This is clear for tree providers since their representation maps
are identity functions. Both coordinate maps of $R_\alpha$
are onto since the two dart types have positive multiplicity.
As shown above, every $e_r$ is bijective or uniformly two-to-one.
Finally, each helper projection $p_i$ is onto,
so $\psi_i=p_i\circ\psi_{i-1}$ is onto by induction on $i$.
\end{proof}

%% file: simple-input.tex
\begin{corollary}[Simple inputs]\label{cor:simple-input}
For every fixed connected colored multigraph $H$ without semi-edges,
there is a linear-time reduction from $\Cover{H}$ to $\Cover{H}$
restricted to simple inputs.
\end{corollary}
\begin{proof}
Given $G$, construct the instance $I_G$ as in the proof of
\cref{thm:csp} and apply the reverse reduction with one change.
Contracting the matchings added by splitting can create loops or
parallel edges in a simple graph. We therefore undo splitting on
the partial graph $Q$, \emph{before} applying the Partial Completion
Lemma. At this stage we control which vertices are identified.

For any case decided directly by the reductions, return a fixed
simple cover of $H$ from \cref{lem:simple-cover} for a yes-instance
and a fixed simple noncover for a no-instance. For the latter use
$K_1$ if $H$ has an edge and $K_2$ otherwise. This handles the tree
and unicyclic targets, rejection at any stage and the case where
only unary constraints remain.

Write $H^-$ for the target just before splitting and $H^+$ for the
split target. Contract in $Q$ all edges of the matching types added
by splitting, restoring the original classes and dart types. Denote
the resulting graph by $Q^-$. There are just two kinds of nontrivial
components of these matching edges:
\begin{itemize}
\item Inside an equality wire, each internal vertex of the original
wire was replaced by a tree. Contracting these trees recovers the
original simple wire.
\item Each remaining matching edge realizes one adjacency constraint
between two outputs. Both ends are in provider classes, so neither
has a helper chain. Each occurrence has its own output, used in just
one constraint. Thus these edges are disjoint from one another and
from the trees inside the wires.
\end{itemize}

\paragraph{Partial projections.}
Each contracted component contains at most one copy of each vertex
class in the corresponding splitting tree. In a partial covering
projection to $H^+$ its matching edges force a common original
vertex image. After contraction, local injectivity is preserved
because all darts of any one original type were assigned to the
same copy. The same observation gives the required degree bounds
in $Q^-$. Conversely, given a partial covering projection to $H^-$,
map each vertex of $Q$ to the prescribed copy of its image and lift
its darts to those copies. The contracted edges lift to the unique
corresponding matching edges. They use distinct new dart types at
each vertex. Hence
\[
 Q\pcovers H^+ \quad\Longleftrightarrow\quad Q^-\pcovers H^-.
\]

\paragraph{Simplicity.}
Start with the disjoint variable gadgets, using the original wires.
In each gadget distinct outputs are at distance at least three.
For trees, distinct leaves lie on different edges before subdivision.
For cycles this follows from the spacing of the outputs. For wires
the selected leaves have distinct junctions as neighbors, even when
both ends of the edge type belong to one class.

We may now identify the outputs of each matching constraint and
merge the leaves of each star constraint. These groups are disjoint,
even for repeated arguments. No two outputs are adjacent or have a
common neighbor. Thus no identification creates a loop or parallel
edges. Every other constraint joins two still unused outputs by a
path with fresh internal vertices. Even a path of length one joins
distinct nonadjacent vertices, and no output is used twice. This
proves that $Q^-$ is simple.

Apply \cref{lem:completion} to $Q^-$ and $H^-$ to obtain a simple
graph $F$ with the profile of $H^-$ satisfying
\[
 G\covers H \quad\Longleftrightarrow\quad
 Q\pcovers H^+ \quad\Longleftrightarrow\quad F\covers H^-.
\]
It remains to expand the trees contracted in
\cref{sec:matching-contraction} and restore the paths and attached
trees of \cref{prop:kernel}. Replacing vertices by disjoint trees
keeps the graph simple since at most one edge joins any two such
trees. Expanding edges with fresh internal vertices and attaching
trees also preserve simplicity. The resulting graph therefore gives
a simple input for the original target $H$. All steps take linear
time for fixed $H$.
\end{proof}

\begin{proof}[Proof of \cref{thm:main}]
By \cref{thm:csp} and the finite CSP dichotomy~\cite{bulatov,zhuk},
$\Cover{H}$ is polynomial-time solvable or $\NP$-complete.
In the latter case \cref{cor:simple-input} gives $\NP$-hardness
on simple inputs, and a covering projection is still a polynomial-size
certificate.
\end{proof}

%% file: compact.tex
\section{\texorpdfstring{$\{1,2\}$}{\{1,2\}}-functional templates and residual targets}\label{sec:compact}

Our goal is to characterize the CSP templates arising from
$\Cover{H}$ for residual targets $H$ in purely algebraic terms.
Such a characterization lets us study these problems directly
using the methods of algebraic CSP, without referring back to
covering projections.

We prove that, up to pp-equivalence, the templates $\Gamma_H$ of
connected residual targets are precisely the $\{1,2\}$-functional
templates with connected state graph
(\cref{thm:compact,thm:realization}). Thus the algebraic question
is how bijections, two-to-one maps and their sibling involutions
interact to determine the complexity of the CSP.

To apply this characterization when $H$ is part of the input, we
also want to construct the functional template in polynomial time.
In \cref{sec:csp}, the target was fixed, so we could afford
a separate map $e_r$ for every offset $0\le r<M_F$ of a phase
provider $F$. But $M_F$ is the least common multiple of the cycle
lengths of $F$ and can grow superpolynomially in the size of
$H$~\cite{deleglise-landau}. We construct a polynomial-size template
$\mathcal F_H$ for a connected residual target $H$ in two steps:
\[
 \Gamma_H\equiv_{\mathrm{pp}}\mathcal D_H
 \equiv_{\mathrm{pp}}\mathcal F_H.
\]

First, we recover the vertices of $H$ from the values of the CSP
variables (\cref{sec:state-sets}). This lets us identify phases that
visit the same sequence of vertices. On these compressed phases,
we can express every evaluation using a single shift permutation
and at most four evaluations (\cref{sec:phase-compression}).
This gives $\mathcal D_H$.

Compression has a cost. On a loop, both directions visit the same
sequence of vertices, whereas on a triangle they give different
sequences. If both occur in one provider, the same evaluation now
has a singleton fiber over the loop vertex and a double fiber over
each triangle vertex. The key to the second step is to use the two
choices on the triangle to restore the missing choice on the loop.
\Cref{sec:template-constants} shows why we may use constants to
select a double fiber. In \cref{sec:restored-phases}, we use this
fiber as a direction bit to obtain $\mathcal F_H$, in which each
map is either a bijection or uniformly two-to-one.

Finally, \cref{sec:graph-realization} proves the converse. Starting
from a $\{1,2\}$-functional template with connected state graph, we
encode its maps by colored edges and then realize the resulting
covering problem by a simple uncolored graph.

\paragraph{Constraint gadgets and pp-definability.}
A constraint gadget is a CSP instance in which we distinguish some
variables as \emph{external}. The other variables are \emph{internal}.
The gadget realizes the relation consisting of all assignments to the
external variables that extend to a satisfying assignment of the gadget.

For example, consider the projection $f\colon\mathbb Z_6\to\mathbb Z_3$
of \cref{fig:functional-template}, given by $f(j)=j\bmod 3$.
To test whether $x$ and $x'$ lie in the same fiber, introduce one
internal variable $y$ and join both external variables to $y$ by
constraints using the graph of $f$. The resulting gadget realizes
the relation $R$ shown below.
\[
 \begin{tikzpicture}[baseline=-.6ex,
   variable/.style={circle,draw=#1,fill=#1BG,text=#1,inner sep=0pt,
     text height=1ex,text depth=0pt,minimum size=6.6mm,line width=.9pt}]
   \node[variable=opRed] (x) at (-1.75,0) {$x$};
   \node[variable=opGreen] (y) at (0,0) {$y$};
   \node[variable=opRed] (xp) at (1.75,0) {$x'\mkern-2mu$};
   \foreach \v in {x,xp}
     \draw[opBlueLink,line width=1.1pt,-{Stealth[length=2mm]}]
       (\v) -- node[above,font=\small] {$f$} (y);
   \foreach \v/\role in {x/external,y/internal,xp/external}
     \node[below=1mm,font=\footnotesize,text=opGray] at (\v.south) {\role};
 \end{tikzpicture}
 \qquad
 R(x,x')\iff \exists y\in\mathbb Z_3,\quad f(x)=y\land f(x')=y.
\]
For instance, $(1,4)$ extends by taking $y=1$, whereas $(1,5)$
has no extension. The gadget also accepts $(1,1)$, so it tests
membership in the same fiber without requiring distinct siblings.

Formally, a \emph{primitive-positive} (pp) formula is built from
atomic constraints and equality using conjunction and existential
quantification. A relation is \emph{pp-definable} in a template if
such a formula over the template defines it. The free variables are
the external variables of the gadget, and the existentially quantified
variables are its internal variables. Thus we can replace every
constraint using a pp-definable relation by a copy of its gadget,
using fresh internal variables for each copy.

\subsection{Recovering the state sets}\label{sec:state-sets}

As in \cref{sec:template}, we work with the target $H$ after matching
contraction and splitting. We recover a separate state sort $V_A$ for
each class $A$ of $H$. The matchings added by splitting give bijections
between the corresponding state sorts.

\begin{lemma}\label{lem:representation-agreement}
For every class $A$ and every pair of representation maps
$\psi,\psi'\colon D_A\to V_A$, the relation
\[
 \bigl\{(u,u')\in D_A\times D_A:\psi(u)=\psi'(u')\bigr\}
\]
is pp-definable in $\Gamma_H$.
\end{lemma}

\begin{proof}
We use a common witness to test whether two images in $V_A$ agree.
For some class $B$, there is
an adjacency or sibling relation $R\subseteq V_A\times V_B$ used in
\cref{sec:template}, possibly with its arguments reversed, such that the sets
\[
 R(a)=\bigl\{b\in V_B:(a,b)\in R\bigr\},\qquad a\in V_A,
\]
are nonempty and pairwise disjoint. Consequently,
\[
 a=a'\quad\Longleftrightarrow\quad
 \exists b\in V_B,\quad R(a,b)\land R(a',b).
\]
If $A$ is incident with a matching added by splitting, take its
adjacency relation. If $A$ has a tree provider, we can likewise use
the bijection given by its functional edge type. In either case the
sets $R(a)$ are distinct singletons.

Otherwise, $A$ was not split, so its vertices still have degree at
least three. A phase provider uses two incidences at each vertex of
$A$. If $A$ is hidden, its incoming helper uses two incidences instead.
In either case choose a remaining incidence. By \cref{lem:splitting-classes},
it belongs to a matching or a $(2,1)$ projection outside the selected
$2$-factors. For a matching take its adjacency relation, and for a
projection out of $A$ take its sibling relation. Both give distinct
singletons. For a projection into $A$, take its adjacency relation
with the arguments reversed. This projection is not a helper, so
its adjacency relation is available, and the sets $R(a)$ are its
pairwise disjoint two-element fibers.

Choose any $\theta\in\mathcal R_B$. By \cref{lem:representation-onto},
$\theta$ is onto, so we can write the common witness $b$ as $\theta(v)$.
Thus
\[
 \psi(u)=\psi'(u')\quad\Longleftrightarrow\quad
 \exists v\in D_B,\quad
 R_{\psi,\theta}(u,v)\land R_{\psi',\theta}(u',v),
\]
where $R_{\psi,\theta}(u,v)$ abbreviates $R(\psi(u),\theta(v))$.
These are the pullbacks of \cref{sec:template}, with the arguments
reversed when necessary.
\end{proof}

\paragraph{Representing vertices by equivalence classes.}
In the example above, the three fibers $\{0,3\}$, $\{1,4\}$ and
$\{2,5\}$ can themselves represent the three elements of $\mathbb Z_3$.
We use the same idea to recover $V_A$ from $D_A$.

Fix a representation map $\psi\in\mathcal R_A$.
By \cref{lem:representation-agreement}, the equivalence relation
\[
 u\sim u' \iff \psi(u)=\psi(u')
\]
is pp-definable on $D_A$. Since $\psi$ is onto, the quotient
$D_A/{\sim}$ is naturally identified with $V_A$.
We can also recover every other representation map $\psi'\in\mathcal R_A$.
Indeed, under this identification,
\[
 \psi'(u')=[u]\iff \psi(u)=\psi'(u'),
\]
and the right-hand side is pp-definable by \cref{lem:representation-agreement}.

For example, consider the phase provider of the triangular prism $P$
in \cref{fig:prism-phases}. Choose $\psi=e_0$, so that a phase
$z=(a,b,\varepsilon)$ represents its starting vertex $(a,b)$.
The twelve phases in $D_P$ form six equivalence classes, one per vertex:
\[
 [(a,b,1)]=\bigl\{(a,b,1),(a,b,-1)\bigr\}.
\]
The two phases start at the same vertex and traverse the blue triangle
in opposite directions. We can test whether two phases start at the
same vertex using only the orange matching. Indeed, each vertex has
a unique matching partner, so
\[
 z\sim z'\iff \exists w\in D_P,\quad
 R_{0,0}(z,w)\land R_{0,0}(z',w).
\]
As shown in \cref{fig:prism-quotient}, the vertices represented
by $[z]$ and $[w]$ are matched precisely when $R_{0,0}(z,w)$ holds,
regardless of the directions chosen for the two traversals.

\input{prism-quotient}

This is an example of a \emph{pp-interpretation}. In general, we may
represent elements of a new sort by equivalence classes of tuples over
existing sorts. We require that the following are pp-definable:
\begin{enumerate}
\item Which tuples are valid representatives.
\item When two tuples represent the same element.
\item For each relation of the new template, when the elements
represented by the given tuples satisfy that relation.
\end{enumerate}
For example, to interpret a binary relation $R$, we need a pp-formula
$\varphi$ satisfying
\[
 R([u],[v])\iff\varphi(u,v)
\]
for all valid representatives $u,v$. Thus the truth of $\varphi(u,v)$
must be independent of the choice of representatives.

For each adjacency or sibling relation $R$ used in \cref{sec:template},
the pullback $R_{\psi,\theta}(u,v)$ gives exactly such a formula
when $\psi$ and $\theta$ are the maps chosen to represent the two
state sorts. Even a helper
$p_k\colon V_{A_{k-1}}\to V_{A_k}$ can be recovered. The maps
$\psi_{k-1}$ and $\psi_k=p_k\circ\psi_{k-1}$ have the same domain.
Since $\psi_{k-1}$ is onto, their joint image is the graph of $p_k$.
Thus omitting the adjacency relation of a helper preserves
pp-expressibility.

We have thus interpreted an expansion with state sorts, tree and phase
sorts, the tree identifications, all phase evaluations, the original
unary predicates, and all maps and sibling permutations arising from edge types outside the $2$-factors.
Conversely, we pp-define each original constraint in this expansion
by applying the representation maps and imposing the corresponding
relation on their outputs.

\subsection{Compressing the phases}\label{sec:phase-compression}

We have recovered the vertex sets of $H$ and the maps $e_r$ that
send each phase to the vertex visited at offset $r$. The obstacle
is the size of this description.
A phase provider $F$ has only $|P_F|$ phases, but we have an evaluation
$e_r$ for each of the $M_F$ offsets and a length predicate for each
divisor of $M_F$. We want a polynomial-size description that preserves
pp-equivalence to $\Gamma_H$.

We first prove a weaker version of \cref{thm:compact}. We allow a
single map to have both singleton and double fibers. We call such a
map \emph{mixed}.

\begin{lemma}\label{lem:compressed-template}
For every connected residual target $H$, one can construct in polynomial
time a multisorted template $\mathcal D_H$ pp-equivalent to $\Gamma_H$.
The maps specifying $\mathcal D_H$ are surjective and each fiber has size one or two.
For each such map, $\mathcal D_H$ includes the permutation of its domain
that exchanges the elements of each double fiber and fixes the
element of each singleton fiber.
\end{lemma}

\begin{proof}
We first compress the description of each phase provider using a
shift. We then show how compression can create mixed fibers. Finally,
we recover the sibling permutations even for these mixed maps.

\paragraph{Step 1. Compressing the phases while preserving pp-equivalence.}
Fix a $2$-factor $F$ with anchor dart type $\alpha$ as in
\cref{sec:representation}. If we could pp-define the shift
$\sigma_F$, we could use it to recover all evaluations and length
predicates from the first $m_F\le 4$ evaluations. To specify the
shifted phase, we would like to describe the vertices visited from
the next occurrence of the anchor type onwards.

\input{phase-departures}

The difficulty is that a phase $z\in P_F$ is a starting dart, and
even the entire sequence of visited vertices may fail to determine
that dart. We call two phases \emph{indistinguishable} if
\[
 z\sim z' \iff e_r(z)=e_r(z'),\qquad \forall r\ge 0.
\]
In the prism example we identified phases with the same starting
vertex to recover the vertex set. Here we want to retain the whole
traversal, so agreement at the starting vertex alone does not suffice.

Suppose that $z$ and $z'$ start at the same vertex $a$
(\cref{fig:phase-departures}). On a cycle of length at least three,
the two departures from $a$ lead to different neighbors. On a
two-edge cycle both departures alternate between the same two
vertices, and on a loop both stay at $a$ forever. Thus distinct
indistinguishable phases occur precisely on a two-edge cycle or a
loop when both darts at $a$ have the anchor type $\alpha$.
In particular, it suffices to compare the first two vertices:
\[
 z\sim z' \iff e_0(z)=e_0(z')\ \land\ e_1(z)=e_1(z').
\]

Pass to the quotient $P_F^*=P_F/{\sim}$. Write $q\colon P_F\to P_F^*$
for the quotient map and put $e_r^*(q(z))=e_r(z)$. Now the first two
vertices uniquely determine an element of $P_F^*$.

\smallskip\noindent\emph{Defining the shift on the quotient.}
Recall from \cref{lem:dart-type-period} that the sequence of dart types
$\alpha_i$ of $W^i(z)$ has period $m_F\le 4$.
Shifting two identical vertex sequences by $m_F$ steps gives identical
sequences again. Thus the shift $\sigma_F$ induces a permutation
$\sigma_F^*$ of $P_F^*$ given by $\sigma_F^*(q(z))=q(\sigma_F(z))$.

To specify the shifted phase, we need only say where its traversal
starts and which vertex it visits next. For $u,v\in P_F^*$,
\[
 v=\sigma_F^*(u)\iff
 e_0^*(v)=e_{m_F}^*(u)\ \land\ e_1^*(v)=e_{m_F+1}^*(u).
\]
This pp-defines the shift. On the original phase domain the same
test could admit both departures on the two-edge cycle or the loop
in \cref{fig:phase-departures}.

\smallskip\noindent\emph{Recovering all evaluations.}
Recall that for $r=jm_F+s$ with $0\le s<m_F$, we have
\[
 e_{jm_F+s}=e_s\circ\sigma_F^j.
\]
Since $\sigma_F^*\circ q=q\circ\sigma_F$, the same identity holds
on the quotient:
\[
 e_{jm_F+s}^*=e_s^*\circ(\sigma_F^*)^j.
\]
We can therefore replace all $M_F$ evaluations by the single permutation
$\sigma_F^*$ and the first $m_F$ evaluations $e_0^*,\dots,e_{m_F-1}^*$.
Since $m_F\le 4$, we need at most five tables per provider for these
maps, each with $|P_F^*|\le |P_F|$ entries.

Recall that for $m_F\mid d$ we have
\[
 U_{F,d}=\bigl\{z\in P_F:\sigma_F^{d/m_F}(z)=z\bigr\}.
\]
The vertex sequence of $z$ has least period $\ell(z)$, so passing to
the quotient preserves the length of its orbit under the shift.
The equation $(\sigma_F^*)^{d/m_F}(u)=u$ therefore
pp-defines the induced length predicate. For $m_F\nmid d$, we use
the empty relation $U_\emptyset$.

\smallskip\noindent\emph{Why the quotient preserves pp-equivalence.}
A homomorphism between templates maps each sort into the corresponding
sort and preserves every named relation. Applying it to a satisfying
assignment gives a satisfying assignment of the same instance over
the second template. Thus templates admitting homomorphisms in both
directions have the same satisfiable instances.

Consider first the quotient with all evaluations and length predicates,
before replacing them by the short evaluations and the shift.
Indistinguishable phases agree at every offset and have the same cycle
length. Hence replacing a phase by any other representative of its
class preserves all these constraints. The quotient map $q$ and any
choice of one representative per class therefore give homomorphisms
in opposite directions, acting as the identity on the other sorts.
The two templates are homomorphically equivalent and hence
pp-equivalent, since in each direction we can simply keep all sorts
and relations unchanged in the pp-construction. On the quotient,
the formulas above give pp-definitions in both directions between
the two descriptions.

We have thus replaced the phase domain and its potentially long
list of relations by a quotient domain, a shift and at most four
evaluations, without changing the pp-equivalence class of the template.

\paragraph{Step 2. How mixed fibers arise.}
Fix an offset $s$ with $0\le s<m_F$.
Recall from \cref{sec:representation} that $e_s$ is either bijective
or uniformly two-to-one. Since $e_s=e_s^*\circ q$, each fiber of
$e_s^*$ is the image under $q$ of the corresponding fiber of $e_s$.
A singleton stays a singleton. A pair stays a pair unless its two
phases are indistinguishable, in which case it becomes a singleton.
Thus $e_s^*$ is still onto, but it may be mixed.

For example, take a red loop at $a$, a red triangle on $b,c,d$,
and blue edges $ab$ and $cd$ (\cref{fig:phase-fibers}).
Every vertex has two red incidences
and one blue incidence, so all four vertices lie in one refinement
class. In the red $2$-factor the two departures from $a$ both give
$(a,a)$ at offsets zero and one. The departures from $b$ give
$(b,c)$ and $(b,d)$, and similarly at $c$ and $d$. Thus compression
changes the fiber sizes from $2,2,2,2$ for $e_0$ to $1,2,2,2$ for $e_0^*$.

\input{phase-fibers}

\paragraph{Step 3. Recovering the sibling permutations.}
Knowing a map determines which elements are siblings, but it does not
in general give a pp-definition of the sibling relation. Recall the
Boolean example from \cref{sec:algebraic-description}. Conjunction
preserves the projection and all singleton predicates, but combining
the sibling pairs $(0,1)$ and $(1,0)$ gives $(0,0)$. Every pp-defined
relation would be preserved, since we could also apply conjunction
to the existential witnesses.

For phases we can use the other evaluations to recognize the reverse
traversal. Suppose $e_s$ is uniformly two-to-one. Recall that its sibling
involution $\tau_s$ reverses the traversal about offset $s$, so
\[
 e_0(\tau_s(z))=e_{2s}(z),\qquad e_1(\tau_s(z))=e_{2s-1}(z).
\]
Thus $\tau_s$ sends indistinguishable phases to
indistinguishable phases. It therefore induces a permutation $\tau_s^*$
on $P_F^*$ that exchanges the two elements of each double fiber of
$e_s^*$ and fixes each singleton fiber. Since the first two evaluations
determine a phase in $P_F^*$, the same identities pp-define $\tau_s^*$:
\[
 v=\tau_s^*(u)\iff
 e_0^*(v)=e_{2s}^*(u)\ \land\ e_1^*(v)=e_{2s-1}^*(u).
\]
All evaluations on the right are available by Step~1, with offsets
taken modulo $M_F$. Thus we can add $\tau_s^*$ without changing
pp-equivalence. The two-to-one projections outside the $2$-factors
already have their sibling involutions. For a bijection the required
permutation is the identity, defined by equality. This gives
$\mathcal D_H$ with all the stated properties.

Each of the at most four evaluations requires at most one sibling
permutation. Since the phases are anchor darts, we can construct all
these tables in polynomial time by traversing the $2$-factors.
The remaining tables come directly from the vertices and incidences
of $H$. We never need to enumerate the divisors of $M_F$ or all
$M_F$ offsets.
\end{proof}

To obtain the maps required by \cref{thm:compact}, it remains to
eliminate the mixed fibers allowed by \cref{lem:compressed-template}.

\subsection{Why constants are allowed}\label{sec:template-constants}

Return to the loop and triangle in \cref{fig:phase-fibers}. Compression
identified the two departures from $a$ on the loop, but kept the two
departures from $b$ on the triangle distinct. Our idea is to use the
two choices at $b$ to restore the missing choice at $a$.

Suppose we can prescribe the value $b$ by a unary constraint. We can
then select the double fiber
\[
 B=(e_0^*)^{-1}(b)=\bigl\{(b,c),(b,d)\bigr\}
\]
by imposing $e_0^*(u)=b$. Think of the two elements of $B$ as zero
and one. The sibling permutation $\tau_0^*$ exchanges them, so its
restriction to $B$ acts as Boolean negation. This gives us both a
\emph{direction bit} and a way to flip it when we reverse a traversal.

In \cref{sec:restored-phases} we will attach such a bit to every
compressed phase. On the loop, the bit distinguishes the two original
darts. On the triangle, the phase already determines the direction,
so the extra bit can be ignored. The same idea works for any mixed
evaluation, since it has at least one double fiber.

The first step, selecting $B$, used a constant. In CSP terminology,
\emph{pinning} a variable to $b$ means imposing the unary relation
$\{b\}$ on it. The template $\mathcal D_H$ need not contain this relation.
We show that we can add all singleton predicates to $\mathcal D_H$
without changing its pp-equivalence class.

An \emph{endomorphism} is a homomorphism from a template to itself.
A template is a \emph{core} if every endomorphism is an automorphism.

\begin{lemma}\label{lem:compressed-core}
The template $\mathcal D_H$ of \cref{lem:compressed-template} is a core.
\end{lemma}
\begin{proof}
Let $h$ be an endomorphism of $\mathcal D_H$. We write $h$ for its
action on each sort. Since $h$ preserves the graph of every map $f$
of $\mathcal D_H$, we have
\[
 h(f(x))=f(h(x)).
\]
Thus $h$ commutes also with compositions of these maps, in particular
with every evaluation $e_r^*$.

\paragraph{The image contains every vertex.}
Let $S=\{h(x):x\in V(H)\}$ be the image of the state sorts.
We show that whenever $v=h(x)$ belongs to $S$, every neighbor of $v$
in $H$ also belongs to $S$. We consider how each edge is represented
in $\mathcal D_H$.

\begin{itemize}
\item For a bijection $f$, the neighbor $f(v)=h(f(x))$ belongs to $S$.
The same argument works in the other direction since $h$ also
commutes with $f^{-1}$.

\item For a $(2,1)$ projection $p$ outside the selected $2$-factors,
the forward direction again follows from $p(v)=h(p(x))$.
In the reverse direction, let $a$ and $\tau_p(a)$ be the two
preimages of $x$. Both $h(a)$ and $h(\tau_p(a))=\tau_p(h(a))$
map to $v$ under $p$. They are distinct because $\tau_p$ has no
fixed point, so they exhaust the fiber over $v$.

\item For a selected $2$-factor $F$, choose an offset $s$ at which
the traversal visits the class of $x$. Since $e_s^*$ is onto,
there is a phase $u$ with $e_s^*(u)=x$. The phase $h(u)$ therefore
visits $v$ at offset $s$. Its preceding and following vertices are
\[
 e_{s-1}^*(h(u))=h(e_{s-1}^*(u)),\qquad
 e_{s+1}^*(h(u))=h(e_{s+1}^*(u)),
\]
with offsets taken modulo $M_F$. Both belong to $S$, and together
they account for both incidences at $v$ in $F$, even if the two
vertices coincide.
\end{itemize}

Since $S$ is nonempty and $H$ is connected, $S=V(H)$. Thus $h$ is
surjective, and hence bijective, on each finite state sort.

\paragraph{Bijectivity on the other sorts.}
Each tree sort is identified with its state sort by a bijection,
so $h$ is bijective there as well. On a compressed phase sort $P_F^*$,
suppose $h(u)=h(u')$. For $i=0,1$ we have
\[
 h(e_i^*(u))=e_i^*(h(u))=e_i^*(h(u'))=h(e_i^*(u')).
\]
Injectivity on the state sorts gives $e_i^*(u)=e_i^*(u')$ for both
offsets. The first two evaluations determine a compressed phase, so
$u=u'$. Thus $h$ is injective on each finite phase sort and hence
bijective. It follows that $h$ is an automorphism.
\end{proof}

\paragraph{Adding constants to a core.}
A \emph{pp-construction} of $\mathcal B$ from $\mathcal A$ defines
relations by pp formulas on tuple sorts over $\mathcal A$ so that
the resulting template is homomorphically equivalent to $\mathcal B$.
Such constructions include pp-interpretations and compose.

By Barto, Opr\v{s}al and Pinsker~\cite[Lemma~3.9]{barto-oprsal-pinsker},
adding a singleton predicate to a finite core preserves pp-equivalence.
Their construction applies equally to multisorted templates.
The expansion remains a core, so we can repeat this for every element.
By \cref{lem:compressed-core}, we may therefore use constants in
$\mathcal D_H$ to select any double fiber.

\subsection{Restoring the direction of traversal}\label{sec:restored-phases}

We call $F$ a \emph{mixed phase provider} if at least one of its
compressed evaluations is mixed. We can recognize these providers
directly from their cycles (\cref{fig:phase-fibers}).

\begin{lemma}\label{lem:mixed-provider}
A phase provider $F$ is mixed if and only if it arises from a
$(2,2)$ edge type and contains both a cycle of length at most two
and a cycle of length at least three. In this case every compressed
evaluation of $F$ is mixed.
\end{lemma}
\begin{proof}
For a $(2,2)$ type the two darts at each vertex of $F$ have
the same type. Thus every $e_s$ is uniformly two-to-one. The two
traversals through a vertex at offset $s$ become indistinguishable
precisely on loops and two-edge cycles (\cref{fig:phase-departures}).
Consequently, the fiber of $e_s^*$ over that vertex has size one
on these cycles and size two on all longer cycles. Since every cycle
visits every participating class equally often, the numbers of
singleton and double fibers are independent of $s$. In particular,
if one compressed evaluation is mixed, then all of them are.

For all other phase providers, compression identifies no darts.
For a directed $(1,1)$ type or two distinct matchings, the two
departures at each vertex have different types. For a matching and
a projection or two projections, every cycle has length divisible by
three or four, respectively, by \cref{lem:dart-type-period}.
Thus no evaluation becomes mixed.
\end{proof}

\begin{lemma}\label{lem:restored-template}
For every connected residual target $H$, one can construct in polynomial
time a $\{1,2\}$-functional template $\mathcal F_H$ such that
$\mathcal D_H\equiv_{\mathrm{pp}}\mathcal F_H$.
\end{lemma}
\begin{proof}
For each mixed phase provider $F$, replace $P_F^*$ by the
original sort $P_F$ of anchor darts, with the short evaluations $e_s$,
the shift $\sigma_F$ and the sibling involutions $\tau_s$. By
\cref{lem:mixed-provider}, each such $F$ arises from a $(2,2)$ type,
so every restored evaluation is uniformly
two-to-one. Leaving all other providers unchanged gives a
$\{1,2\}$-functional template $\mathcal F_H$.
Since each fiber of $q$ has at most two elements, restoring the anchor
darts at most doubles the size of the short tables. We can therefore
construct $\mathcal F_H$ in polynomial time.

To recover $\mathcal D_H$ from $\mathcal F_H$, apply the pp-definable
quotient of \cref{sec:phase-compression} to each mixed phase provider.

\paragraph{Obtaining a direction bit.}
For the converse, consider a mixed phase provider $F$. Since $e_0^*$
is mixed, we can choose a double fiber $B=(e_0^*)^{-1}(v)$.
By \cref{sec:template-constants}, we can pin $v$, so $e_0^*(u)=v$
defines $B$. Label the two elements of $B$ by $0$ and $1$. Since
$\tau_0^*$ exchanges them, $\tau_0^*(b)=1-b$ for every $b\in B$.

\paragraph{Supplying a bit to every phase.}
Only a compressed phase representing two darts needs a direction bit.
To use the same pp-formulas for all phases, we give every phase a bit.
Over $\mathcal D_H$ with constants, we pp-define an auxiliary template
$\widehat{\mathcal F}_H$ with the same relation symbols as $\mathcal F_H$.
For each mixed phase provider $F$, we replace $P_F$ by $P_F^*\times B$.
A phase variable is now a pair $(u,b)$ of variables of sort $P_F^*$,
with the constraint $e_0^*(b)=v$ restricting $b$ to $B$.

The binary relations involving this sort are the graphs of
evaluation, shift and sibling involution. We define them on pairs by
\[
 \begin{aligned}
 \widehat e_s(u,b)=x &\iff e_s^*(u)=x,\\
 \widehat\sigma_F(u,b)=(u',b') &\iff \sigma_F^*(u)=u' \land b=b',\\
 \widehat\tau_s(u,b)=(u',b') &\iff \tau_s^*(u)=u' \land b'=1-b.
 \end{aligned}
\]
Evaluation ignores the bit, the shift preserves it, and the sibling
involution flips it. For example, if $u$ is the
loop phase in \cref{fig:phase-fibers}, then $\tau_0^*(u)=u$, while
$\widehat\tau_0$ exchanges $(u,0)$ and $(u,1)$.
We leave all other sorts and relations unchanged.

Over a double fiber of $e_s^*$, the extra bit gives $\widehat e_s$
a fiber of size four. It remains to show that $\widehat{\mathcal F}_H$
is homomorphically equivalent to $\mathcal F_H$.

\paragraph{Removing redundant bits.}
The embedding $i\colon\mathcal F_H\to\widehat{\mathcal F}_H$ records each
anchor dart of a mixed phase provider by its compressed phase and its
direction bit. The retraction $r\colon\widehat{\mathcal F}_H\to\mathcal F_H$
recovers the dart from the phase alone whenever possible and uses the bit
to distinguish the two darts otherwise. \Cref{fig:direction-bit} illustrates
both maps for the loop and the triangle. Both maps act as the identity on
unchanged sorts. We want to show that $i$ and $r$ are homomorphisms
satisfying $r\circ i=\mathrm{id}_{\mathcal F_H}$.

\input{direction-bit}

Consider a mixed phase provider $F$.
Choose a reference direction on each cycle, including loops and
two-edge cycles. Let $c(z)\in B$ indicate whether the traversal starting
at $z$ follows or opposes that direction. Advancing along the cycle
preserves the bit. Swapping the two departures at offset $s$ reverses it.
Thus
\[
 c(\sigma_F z)=c(z),\qquad c(\tau_s z)=1-c(z).
\]
In each double fiber of $q$ the two bits are different. On this sort, set
\[
 i(z)=(q(z),c(z)),\qquad
 r(u,b)=
 \begin{cases}
  \text{the unique dart in }q^{-1}(u),& |q^{-1}(u)|=1,\\
  \text{the dart of bit }b\text{ in }q^{-1}(u),& |q^{-1}(u)|=2.
 \end{cases}
\]
The two bit identities show that $i$ is a homomorphism, and the
definition of $r$ gives $r\circ i=\mathrm{id}_{\mathcal F_H}$.

To see that $r$ is a homomorphism, let $z=r(u,b)$. Since $q(z)=u$,
we have $e_s(z)=e_s^*(u)=\widehat e_s(u,b)$, so $r$ preserves
evaluations. For the shift and the sibling involution, we must show
\[
 \sigma_F z=r(\sigma_F^*(u),b),\qquad
 \tau_s z=r(\tau_s^*(u),1-b).
\]
In each equality, both sides lie in the same $q$-fiber since
$q(\sigma_F z)=\sigma_F^*(u)$ and $q(\tau_s z)=\tau_s^*(u)$.
Both the shift and the sibling involution stay on the same cycle,
so the size of the $q$-fiber remains unchanged. It is two on loops
and two-edge cycles and one on all longer cycles.

If the fiber over $u$ is a singleton, so are both resulting fibers,
and the equalities follow regardless of $b$. If it is a double fiber,
then $c(z)=b$. Thus $\sigma_F z$ has bit $b$ and $\tau_s z$ has bit
$1-b$, so in each case $r$ selects precisely the dart on the left.
This proves that $r$ is a homomorphism.
Thus the auxiliary structure gives a pp-construction of $\mathcal F_H$
from $\mathcal D_H$, completing the converse direction.
\end{proof}

\begin{proof}[Proof of \cref{thm:compact}]
By \cref{lem:compressed-template,lem:restored-template}, we can construct
$\mathcal F_H$ in polynomial time and have
$\Gamma_H\equiv_{\mathrm{pp}}\mathcal D_H\equiv_{\mathrm{pp}}\mathcal F_H$.
The state graph is connected. Indeed, the endpoints
of each edge of $H$ are linked by a map or through
consecutive evaluations of a phase, using the shift when necessary.
Each tree sort is linked to its state sort by the identity map, and
every phase is attached to a vertex state by an evaluation.

Finally, every $\{1,2\}$-functional template with connected state graph is a core. The image of an
endomorphism is closed under bijections and their inverses. For a
two-to-one projection, the image contains the projection of each
of its elements and both preimages of each image element in the
target sort, since siblings must map to distinct siblings. Connectedness
therefore gives surjectivity. By \cref{sec:template-constants}, adding
singleton predicates to $\mathcal F_H$ preserves pp-equivalence.
\end{proof}

Restoring all phases can destroy pp-equivalence. Consider a single
vertex with two undirected loops of different colors. Splitting gives
two vertices joined by a matching, each with one loop. All sorts of
$\mathcal D_H$ are singletons, so every pp-defined tuple sort has at
most one element. Restoring the two darts of a loop requires a sibling
involution that exchanges them. No binary relation on at most one
element is homomorphically equivalent to this transposition.

Call a functional template \emph{$\{1\}$-functional} if all its maps
are bijections.

\begin{corollary}\label{cor:bijective-template}
Let $H$ be a connected residual target. The template $\mathcal F_H$
constructed above is $\{1\}$-functional if and only if every edge
type of $H$ is functional. In this case all degree refinement classes
of $H$ have the same size, and $\Cover{H}$ is solvable in linear time
for fixed $H$.
\end{corollary}
\begin{proof}
Matching contraction and splitting preserve functionality of each
surviving edge type, since they relabel its endpoints bijectively
within their classes. The deleted and added matchings are functional.
Thus we may check functionality on the normalized target.

By \cref{sec:residual-types}, the only possible obstructions are
$(2,1)$ projections and nonfunctional $(2,2)$ types. A $(2,1)$
projection joins classes of different sizes. Their state sorts cannot
be connected by bijections alone, since bijections preserve size.
Conversely, in the absence of $(2,1)$ projections every edge type is
balanced, so all classes have the same size by connectedness.

It remains to consider the phase providers when there are no
$(2,1)$ projections. For a directed $(1,1)$ type or two matchings,
the evaluations are already bijective. For a $(2,2)$ type, the two
departures at a vertex become indistinguishable precisely when they
lead to the same neighbor, as in \cref{fig:phase-departures}.
Thus a functional type gives only bijective compressed evaluations.
A nonfunctional type leaves a double fiber, so the corresponding
evaluation in $\mathcal F_H$ is two-to-one even if we restore the
original darts. All remaining maps are bijections.

For the algorithm, suppose every edge type of $H$ is functional.
Check the profile of $G$ as in \cref{sec:refinement}.
In each component of $G$, choose a vertex and try each possible image
in its class. Propagate this choice along the darts of the component.
For a dart of type $\alpha$ from $u$ to $v$, the image $f(u)$ forces
$f(v)$ to be the unique neighbor of $f(u)$ in $R_\alpha$.
Discard the choice if two requirements conflict.

If propagation succeeds, the profile supplies the correct multiplicity
of each forced neighbor. Thus the vertex map is degree-obedient and
extends to a covering projection by \cref{lem:darts}. Conversely, every
covering projection agrees with the propagation from its starting
image. Accept if some choice succeeds in each component. Each trial
scans its component once, and the number of trials per component is
bounded by $|V(H)|$.
\end{proof}

For residual targets, the only ambiguity in propagating a value along
a map of $\mathcal F_H$ arises when we follow a $(2,1)$ projection
backwards and must choose between two siblings. Such projections can
be \emph{explicit}, given by an edge type between two refinement
classes, or \emph{implicit}, given by a phase evaluation. For example,
the triangular prism has just one refinement class, yet each vertex
can be reached at a prescribed offset in two distinguishable directions
(\cref{fig:prism-siblings}). Thus equal class sizes alone do not suffice.

By \cref{cor:bijective-template}, some such choice is necessary for
$\NP$-completeness unless $\PP=\NP$. But when do these choices
make the problem hard?

\input{projection-comparison}

\paragraph{Two templates with the same fiber sizes.}
Let the sorts be $\mathbb Z_6$ and $\mathbb Z_3$, each with its
successor permutation. \Cref{fig:projection-comparison} compares two
uniformly two-to-one projections $p,q\colon\mathbb Z_6\to\mathbb Z_3$.

For $p(j)=j\bmod 3$ as in \cref{fig:functional-template}, write each element of $\mathbb Z_6$ as a pair
of residues modulo two and three. Then $p$ selects the second
coordinate, the sibling involution flips the first, and the successor
adds one to both. Thus the constraints reduce to two systems of
linear equations, one over $\mathbb Z_2$ and one over $\mathbb Z_3$.

For $q(j)=\lfloor j/2\rfloor$, the following formula defines
disequality on $\mathbb Z_3$.
\[
 \exists j\in\mathbb Z_6,\quad
      q(j)=x\ \land\ q(j+3)=y
\]
Here $j+3$ abbreviates three successor steps. The six choices of $j$
give the six ordered unequal pairs. Thus the second template expresses vertex three-coloring and
its CSP is $\NP$-complete.

\paragraph{An algebraic criterion.}
The two projections have identical fiber sizes. In the first template,
the successor sends every sibling pair to another sibling pair. In the
second, it sends the siblings $0,1$ to $1,2$, which are no longer
siblings. In general, which interactions between the sibling
involutions and the other maps allow a polynomial-time algorithm?

In a companion paper, we answer this question using a
\emph{$3$-edge polymorphism}. This is a family of four-argument
operations $e$, one on each sort, commuting with every map of the
template, including the sibling involutions, and satisfying
\[
 e(y,y,x,x)=e(y,x,y,x)=e(x,x,x,y)=x.
\]
For example, in the first template, $e(a,b,c,d)=b-a+c$ on both sorts
commutes with the successors, $\tau_p$ and $p$.

The template with $q$ admits no $3$-edge polymorphism. Indeed, its
operation $e$ on $\mathbb Z_3$ would have to preserve disequality,
which we pp-defined above. The $3$-edge identities give
\[
 e(1,1,0,0)=0,\qquad e(2,1,2,1)=1,\qquad e(2,2,2,0)=2.
\]
The tuple $(0,0,1,2)$ differs from each of these three input tuples
in every coordinate. Thus $e(0,0,1,2)$ would have to differ from
all three elements of $\mathbb Z_3$, a contradiction.

For a connected residual target $H$, we show in the companion paper
that $\Cover{H}$ is in $\PP$ if $\mathcal F_H$ admits a $3$-edge
polymorphism and is $\NP$-complete otherwise. We also solve the
\emph{meta-problem} in polynomial time. Given $H$ as input, we
determine which branch of the dichotomy applies and, for a residual
target on the tractable branch, construct such a polymorphism.

\subsection{Realizing a \texorpdfstring{$\{1,2\}$}{\{1,2\}}-functional template by a graph}\label{sec:graph-realization}

\begin{proof}[Proof of \cref{thm:realization}]
We construct the reduced target $H'$ first. Give each sort its own
vertex color, with one vertex per element. Use a fresh edge color
for each map. For each bijection $f\colon A\to B$, including any sibling
involution, put three parallel arcs from $x$ to $f(x)$ for every
$x\in A$. For a uniformly two-to-one map $p\colon A\to B$, put just one
arc from each $x$ to $p(x)$.

Finally, add the identity map on every sort. Represent it by three
directed loops at each vertex, using a fresh color for each sort
(\cref{fig:template-realization}). These loops give every class a tree
provider and ensure that $H'$ has minimum degree at least six.

\input{template-realization}

The state graph is connected, so $H'$ is connected. Within each class, all vertices have
the same number of darts of each type. Every triple has multiplicities $(3,3)$ and is
functional, and every projection has multiplicities $(1,2)$. Thus
neither hardness condition applies. Using three copies of each
bijection ensures that the matching contractions of
\cref{sec:matching-contraction} leave the sorts intact.

Before splitting, every class already has a tree provider, so there
are no phase providers or helpers. Splitting gives one class for each
tree provider, with the original sort as its domain. The added matchings
give equality constraints between adjacent copies in each splitting
tree. The other constraints are the graphs of the bijections and
projections and the sibling relations of the projections. The latter
are precisely the graphs of the stipulated sibling involutions.
The identity loops contribute only equality.

Interpreting each copy by its original sort defines all these relations
in $\mathcal F$. In the other direction, choose one copy per sort.
The matching constraints along the unique path from this copy to any
other copy of the same sort pp-define equality between them. We can
therefore transfer each map to the chosen copies. These are
pp-interpretations in both directions.

Each dart label of $H'$ determines both endpoint colors, so reducing
$H'$ only renames colors and labels. By \cref{lem:simple-realization},
we can therefore realize $H'$ as the reduction of a connected simple
uncolored graph $H$. Thus the template just
described is $\Gamma_H$ up to renaming. Since the reverse reduction
also produces simple uncolored inputs, \cref{thm:csp} gives
$\Cover{H}\equiv_{\mathrm m}^{\mathrm p}\CSP(\mathcal F)$ with
simple uncolored inputs.
\end{proof}

The same realization works up to pp-equivalence after adding all
singleton predicates to $\mathcal F$, by the core argument in the
proof of \cref{thm:compact}.